\PassOptionsToPackage{colorlinks=true,linkcolor=blue}{hyperref}
\documentclass[sigconf,nonacm]{acmart}
\usepackage{booktabs}
\usepackage{enumitem}
\usepackage{algpseudocode}
\usepackage{algorithm}
\usepackage{graphicx}
\usepackage{balance}  
\usepackage{tikz}
\usepackage{amsmath}
\usepackage{amsfonts}
\usepackage{dsfont}
\usepackage{mathtools}
\usepackage{tikz-qtree}
\usepackage{listings}
\usepackage{xcolor}
\usepackage{colortbl}
\usepackage{multirow}
\usepackage{wrapfig}
\usepackage{cutwin}
\usepackage{hhline}
\usepackage{float}
\usepackage{textcomp}
\usepackage{adjustbox}
\usepackage{subcaption}
\usepackage{comment}
\usepackage{import}
\usepackage{mdframed}
\usepackage{transparent}
\usepackage{arydshln} 
\usepackage[acronym]{glossaries}
\usepackage{glossaries-extra}
\usepackage{xspace}
\usepackage{bm}
\usepackage{fontawesome5}
\usepackage{pifont}
\usepackage{cleveref}
\usepackage{cprotect} 
\usepackage{xfrac}

\usepackage[disable]{todonotes}
\DeclareRobustCommand{\revdel}[1]{}

\DeclareRobustCommand{\BG}[1]{{\todo[inline,color=red!40,size=\footnotesize,fancyline]{\textbf{Boris says: }{#1}}}}
\DeclareRobustCommand{\BGDel}[2]{{\todo[inline,color=red!40,size=\footnotesize,fancyline]{\textbf{Boris deleted:}{#1}\textbf{because {#2}}}}}

\DeclareRobustCommand{\PL}[1]{{\todo[inline, color=red!40,size=\footnotesize,fancyline]{\textbf{Pengyuan
        says: }{#1}}}}
\DeclareRobustCommand{\PLDel}[2]{{\todo[inline,color=red!40,size=\footnotesize]{\textbf{Pengyuan deleted:}{#1}\textbf{because {#2}}}}}

\DeclareRobustCommand{\PLCmt}[1]{{\todo[inline, color=orange!40,size=\footnotesize,fancyline]{\textbf{Pengyuan
        says: }{#1}}}}

\newcommand\vldbdoi{XX.XX/XXX.XX}
\newcommand\vldbpages{XXX-XXX}
\newcommand\vldbvolume{14}
\newcommand\vldbissue{1}
\newcommand\vldbyear{2020}
\newcommand\vldbauthors{\authors}
\newcommand\vldbtitle{\shorttitle}
\newcommand\vldbavailabilityurl{URL_TO_YOUR_ARTIFACTS}
\newcommand\vldbpagestyle{plain}

\newbool{Fullversion}
\newrobustcmd{\ifnotfullversion}[1]{\ifbool{Fullversion}{}{#1}}
\newrobustcmd{\iffullversion}[1]{\ifbool{Fullversion}{#1}{}}
\booltrue{Fullversion} 

\newbool{Techreport}
\newrobustcmd{\ifnottechreport}[1]{\ifbool{Techreport}{}{#1}}
\newrobustcmd{\iftechreport}[1]{\ifbool{Techreport}{#1}{}}
\newrobustcmd{\withlongversion}[2]{\ifbool{Techreport}{#2}{#1}}
\booltrue{Techreport}

\newrobustcmd{\reva}[1]{#1}
\newrobustcmd{\revb}[1]{#1}
\newrobustcmd{\revc}[1]{#1}
\newrobustcmd{\revd}[1]{#1}
\newrobustcmd{\revm}[1]{#1}

\numberwithin{theo}{section}

\newtheorem{exam}{Example}
\numberwithin{exam}{section}

\numberwithin{defi}{section}

\crefname{exam}{ex.}{ex.}
\Crefname{exam}{Ex.}{Ex.}
\Crefname{figure}{Fig.}{Fig.}
\Crefname{section}{Sec.}{Sec.}
\Crefname{defi}{Def.}{Def.}
\Crefname{theo}{Thm.}{Thm.}

\newcommand{\parttitle}[1]{\smallskip\noindent\textbf{#1.}}

\newcommand{\card}[1]{\ensuremath{|{#1}|}\xspace}

\definecolor{white}{rgb}{1,1,1}
\definecolor{black}{rgb}{0,0,0}
\definecolor{lgrey}{rgb}{0.9,0.9,0.9}
\definecolor{llgrey}{rgb}{0.93,0.93,0.93}
\definecolor{lllgrey}{rgb}{0.96,0.96,0.96}
\definecolor{grey}{rgb}{0.7,0.7,0.7}
\definecolor{dgrey}{rgb}{0.5,0.5,0.5}
\definecolor{red}{rgb}{1,0,0}
\definecolor{green}{rgb}{0,1,0}
\definecolor{yellow}{rgb}{1.0, 1.0, 0.0}
\definecolor{darkgreen}{rgb}{0,0.5,0}
\definecolor{darkblue}{rgb}{0,0,0.5}
\definecolor{darkpurple}{rgb}{0.5,0,0.5}
\definecolor{darkdarkpurple}{rgb}{0.3,0,0.3}
\definecolor{blue}{rgb}{0,0,1}
\definecolor{shadegreen}{rgb}{0.95,1,0.95}
\definecolor{shadeblue}{rgb}{0.95,0.95,1}
\definecolor{shadered}{rgb}{1,0.85,0.85}
\definecolor{oddRowGrey}{rgb}{0.95,0.95,0.95}
\definecolor{evenRowGrey}{rgb}{0.85,0.85,0.85}
\definecolor{tableHeadGray}{rgb}{0.85,0.85,0.85}
\definecolor{lightgrey}{rgb}{0.88,0.88,0.88}
\definecolor{lightyellow}{rgb}{1.0, 1.0, 0.88}
\definecolor{selectiveyellow}{rgb}{1.0, 0.73, 0.0}
\definecolor{shadepurple}{rgb}{0.95,0.8,0.95}
\definecolor{plcomments}{RGB}{198,224,180}

\definecolor{WhiteSmoke}{RGB}{245,245,245}
\definecolor{Ivory}{RGB}{255,255,240}
\definecolor{Honeydew}{RGB}{240,255,240}
\definecolor{LavenderBlush}{RGB}{255,240,245}
\definecolor{AliceBlue}{RGB}{240,248,255}
\definecolor{Seashell}{RGB}{255,245,238}
\definecolor{MintCream}{RGB}{245,255,250}
\definecolor{LightYellow}{RGB}{255,255,224}
\definecolor{Linen}{RGB}{250,240,230}
\definecolor{MistyRose}{RGB}{255,228,225}
\definecolor{PeachPuff}{RGB}{255,218,185}
\definecolor{PaleTurquoise}{RGB}{175,238,238}
\definecolor{Lavender}{RGB}{230,230,250}
\definecolor{PapayaWhip}{RGB}{255,239,213}
\definecolor{BlanchedAlmond}{RGB}{255,235,205}
\definecolor{LightCyan}{RGB}{224,255,255}
\definecolor{PaleGreen}{RGB}{152,251,152}
\definecolor{PowderBlue}{RGB}{176,224,230}
\definecolor{Thistle}{RGB}{216,191,216}
\definecolor{LightPink}{RGB}{255,182,193}
\definecolor{Beige}{RGB}{245,245,220}
\definecolor{LavenderBlue}{RGB}{204,204,255}
\definecolor{Honeydew1}{RGB}{240,255,240} 
\definecolor{Seashell2}{RGB}{255,245,238} 
\definecolor{MintCream2}{RGB}{245,255,250} 

\newcommand{\thead}[1]{\cellcolor{black}\textcolor{white}{#1}}

\colorlet{LightBlue}{blue!30!}
\colorlet{LightRed}{red!20!}
\colorlet{LightGreen}{green!30!}

\colorlet{LRed}{red!60!}
\colorlet{LGreen}{green!70!}
\colorlet{LBlue}{blue!70!}

\newcommand{\db}{\ensuremath{D}\xspace}

\newcommand{\query}{\ensuremath{Q}\xspace}

\newcommand{\tup}{\ensuremath{t}\xspace}

\newcommand{\lbbar}{\{\kern-0.5ex|}
\newcommand{\rbbar}{|\kern-0.5ex\}}

\newcommand{\mwhyprov}[3]{\ensuremath{MWhy({#1},{#2},{#3})}\xspace}
\newcommand{\Amwhyprov}[3]{\ensuremath{\mwhyprov{\query}{\db}{\tup}}\xspace}
\newcommand{\witness}{\ensuremath{w}\xspace}

\newcommand{\semimul}{\ensuremath{\cdot}\xspace}

\newcommand{\bagsemiring}{\ensuremath{\mathbb{N}}\xspace}
\newcommand{\provpoly}[1]{\ensuremath{\bagsemiring[{#1}]}\xspace}
\newcommand{\semNX}{\ensuremath{\provpoly{X}}\xspace}
\newcommand{\posbool}{\ensuremath{PosBool(X)}\xspace}

\newcommand{\qEmp}{\ensuremath{Q_{emp}}\xspace}

\newcommand{\qregion}{\ensuremath{Q_{region}}\xspace}
\newcommand{\tblEmp}{\textbf{Emp}\xspace}
\newcommand{\tblDept}{\textbf{Dept}\xspace}

\newcommand{\syscan}{\ding{51}}
\newcommand{\syscant}{\textcolor{red}{\ding{55}}}

\newcommand{\benchTPCH}{\emph{TPC-\-H}\xspace}

\newcommand{\qMLAgg}{\ensuremath{Q_{MLAgg}}\xspace}

\newcommand{\makequery}[1]{\ensuremath{\mathrm{Q}_{\mathrm{#1}}}\xspace}

\newcommand{\qTopK}{\makequery{TopK}}
\newcommand{\qFPAgg}{\makequery{FPAgg}}
\newcommand{\qFPDist}{\makequery{FPDist}}
\newcommand{\qVPGN}{\makequery{VPGN}}
\newcommand{\qVPGS}{\makequery{VPGS}}
\newcommand{\qDistJoin}{\makequery{DJ}}
\newcommand{\qJoinDist}{\makequery{JD}}
\newcommand{\qAggJoin}{\makequery{AJ}}
\newcommand{\qJoinAgg}{\makequery{JA}}
\newcommand{\qLin}{\makequery{Lin}}
\newcommand{\qWit}{\makequery{Wit}}
\newcommand{\qBDebug}{\makequery{BDebug}}
\newcommand{\qFDebug}{\makequery{FD1}}
\newcommand{\qFDebugJ}{\makequery{FD2}}
\newcommand{\qFDQuery}{\makequery{FDQ}}

\newcommand{\qComplexJoin}{\makequery{CplxJ}}
\newcommand{\qRcr}{\makequery{RCR}}
\newcommand{\qArgMin}{\makequery{AMin}}
\newcommand{\qWindow}{\makequery{Win}}
\newcommand{\qPPJA}{\makequery{joinagg}}
\newcommand{\qPPJn}[1]{\makequery{join[n]}}
\newcommand{\qPPJa}{\makequery{join[1]}}
\newcommand{\qPPJb}{\makequery{join[2]}}
\newcommand{\qPPJc}{\makequery{join[3]}}
\newcommand{\qAP}{\makequery{AP}}
\newcommand{\qLMT}{\makequery{Lmt}}
\newcommand{\qSet}{\makequery{Set}}
\newcommand{\qWSUB}{\makequery{WSub}}
\newcommand{\qWhat}{\makequery{What}}

\newcommand{\JRSelFmt}[2]{\ensuremath{\bm{#1} \bm{(#2)}}\xspace}

\makeatletter
\newcounter{task}
\renewcommand{\thetask}{\arabic{task}}

\newcommand{\task}[2]{%
  \refstepcounter{task}
  \begingroup
    \def\@currentlabelname{#1}
    \label{task:#2}%
  \endgroup
  \noindent\textbf{T\thetask:\,#1}%
}

\newcommand{\hiddentask}[2]{%
  \refstepcounter{task}
  \begingroup
    \def\@currentlabelname{#1}
    \label{task:#2}%
  \endgroup
}

\newcommand{\taskref}[1]{T\ref{task:#1}}
\newcommand{\taskname}[1]{T\ref{task:#1}: \nameref{task:#1}}
\makeatother

\newcommand{\param}[1]{\ensuremath{P_{\mathrm{#1}}}\xspace}
\newcommand{\paramSF}{\ensuremath{\param{SF}}\xspace}
\newcommand{\paramResultFrac}{\param{\%\card{Q(D)}}}
\newcommand{\paramInputFrac}{\param{\%\card{D}}}

\newcommand{\sop}[1]{\ensuremath{\text{\textsc{SOP}}(#1)}\xspace}
\newcommand{\provSize}[1]{\#{#1}\xspace}

\newcommand{\sizeTotProv}{\param{tot}}
\newcommand{\sizePerResProv}{\param{res}}
\newcommand{\sizeSpuriousProv}{\param{surviving}}
\newcommand{\sizeFactorFrac}{\param{fact}}
\newcommand{\sizeWitnessFullFrac}{\param{wit/lin}}
\newcommand{\numFrags}{\param{\#frag}}

\newcommand{\maketimemeasure}[1]{\ensuremath{T_{\mathrm{#1}}}\xspace}
\newcommand{\costEtoE}{\maketimemeasure{e2e}}
\newcommand{\costCap}{\maketimemeasure{cap}}
\newcommand{\costCapOne}{\maketimemeasure{log}}
\newcommand{\costCapTwo}{\maketimemeasure{trace}}
\newcommand{\costQueryProv}{\maketimemeasure{query}}

\newcommand{\costTask}{\maketimemeasure{task}}
\newcommand{\costPrepareDB}{\maketimemeasure{prep}}

\newcommand{\makespacemeasure}[1]{\ensuremath{S_{\mathrm{#1}}}\xspace}
\newcommand{\sizeStorage}{\makespacemeasure{cap}}
\newcommand{\sizeBaseStorage}{\makespacemeasure{db}}

\newcommand{\qparam}[1]{\ensuremath{\textcolor{blue}{#1}}\xspace}

\newcommand{\Tfp}[1]{\ensuremath{R_{\mathrm{fp}}^{#1}}\xspace}
\newcommand{\Tjoin}[1]{\ensuremath{R_{\mathrm{join}}^{#1}}\xspace}
\newcommand{\Tgrpnum}[1]{\ensuremath{R_{\mathrm{\#grp}}^{#1}}\xspace}
\newcommand{\Tgrpsize}[1]{\ensuremath{R_{\mathrm{grpsize}}^{#1}}\xspace}
\newcommand{\Tfac}[1]{\ensuremath{R_{\mathrm{fac}}^{#1}}\xspace}
\newcommand{\Tgraph}{\ensuremath{R_{\mathrm{graph}}}\xspace}

\newcommand{\sysmissprov}{\textcolor{red}{P}}
\newcommand{\sysmisssql}{\textcolor{red}{S}}
\newcommand{\sysincorrect}{\textcolor{red}{I}}
\newcommand{\syscrash}{\textcolor{red}{X}}

\newacronym{pbench}{PBench}{ProvenanceBenchmark}
\newacronym{mwhyprov}{MWhy-provenance}{Minimal Why-provenance}
\newacronym{whyprov}{Why-provenance}{Why-provenance}
\newacronym{whereprov}{Where-provenance}{Where-provenance}
\newacronym{lineage}{Lineage}{Lineage}
\newacronym{provpoly}{Provenance Polynomials}{Provenance Polynomials}

\newacronym{smokedduck}{SmokedDuck}{SmokedDuck}
\newacronym{provsql}{ProvSQL}{ProvSQL}
\newacronym{gprom}{GProM}{GProM}
\newacronym{muller}{SQLProv}{SQLProv}

\newacronym{postgres}{PostgreSQL}{PostgreSQL}
\newacronym{duckdb}{DuckDB}{DuckDB}
\newacronym{sqlite}{SQLite}{SQLite}
\newacronym{monetdb}{MonetDB}{MonetDB}
\newacronym{oracle}{Oracle}{Oracle}

\newacronym{propagation}{propagation}{propagation}

\newacronym{mmap}{mmap}{memory-mapped}

\begin{document}

\definecolor{lstpurple}{rgb}{0.5,0,0.5}
\definecolor{lstred}{rgb}{1,0,0}
\definecolor{lstreddark}{rgb}{0.7,0,0}
\definecolor{lstredl}{rgb}{0.64,0.08,0.08}
\definecolor{lstmildblue}{rgb}{0.66,0.72,0.78}
\definecolor{lstblue}{rgb}{0,0,1}
\definecolor{lstmildgreen}{rgb}{0.42,0.53,0.39}
\definecolor{lstgreen}{rgb}{0,0.5,0}
\definecolor{lstorangedark}{rgb}{0.6,0.3,0}
\definecolor{lstorange}{rgb}{0.75,0.52,0.005}
\definecolor{lstorangelight}{rgb}{0.89,0.81,0.67}
\definecolor{lstbeige}{rgb}{0.90,0.86,0.45}

\lstdefinestyle{psqlcolor}
{
tabsize=2,
basicstyle=\footnotesize\upshape\ttfamily,
language=SQL,
morekeywords={AGGREGATION,USE,PROVENANCE,BASERELATION,INFLUENCE,COPY,ON,TRANSPROV,TRANSSQL,TRANSXML,CONTRIBUTION,COMPLETE,TRANSITIVE,NONTRANSITIVE,EXPLAIN,SQLTEXT,GRAPH,IS,ANNOT,THIS,XSLT,MAPPROV,cxpath,OF,TRANSACTION,SERIALIZABLE,COMMITTED,INSERT,INTO,WITH,SCN,UPDATED,FOLLOWING,RANGE,UNBOUNDED,PRECEDING,OVER,PARTITION,WINDOW,SUM,SET,SEMIRING,COMBINER,NX},
extendedchars=false,
keywordstyle=\bfseries\color{lstpurple},
deletekeywords={count,min,max,avg,sum,lag,first_value,last_value},
keywords=[2]{count,min,max,avg,sum,lag,first_value,last_value,lead,row_number},
keywordstyle=[2]\color{lstblue},
stringstyle=\color{lstreddark},
commentstyle=\color{lstgreen},
mathescape=true,
escapechar=@,
sensitive=true
}


\lstset{style=psqlcolor}

\title{PBench - Benchmarking Relational Provenance Systems}

\author{Pengyuan Li}
\orcid{0009-0008-1440-6833}
\affiliation{%
  \institution{Illinois Institute of Technology}
  \country{USA}
}
\email{pli26@hawk.illinoistech.edu}

\author{Davood Rafiei}
\orcid{}
\affiliation{%
  \institution{University of Alberta}
  \country{Canada}
}
\email{drafiei@ualberta.ca}

\author{Boris Glavic}
\orcid{0000-0003-2887-2452}
\affiliation{%
  \institution{University of Illinois, Chicago}
  \country{USA}
}
\email{bglavic@uic.edu}

\begin{abstract}
    Data provenance is fundamental to establishing trust in data, debugging complex computations, explaining query outcomes, and supporting auditing and compliance. Over the past two decades, several relational provenance systems have been proposed, but comparing them remains difficult because they differ not only in runtime, but also in the provenance models they support, the SQL features they handle, the representation they produce, and the extent to which captured provenance can support downstream tasks. Existing evaluations typically focus on a subset of these dimensions, making it difficult to understand the practical trade-offs among competing designs. We present \emph{PBench}, the first benchmark for relational provenance systems that evaluates these dimensions jointly. \revdel{PBench combines three complementary workload families: (1) \emph{SQL-centric workloads} that stress core relational operators and query structures, (2) \emph{provenance-centric workloads} that vary provenance size and representation characteristics, and (3) \emph{use-case-driven workloads} that evaluate end-to-end tasks such as reproducibility and debugging.} Using PBench, we compare four representative provenance systems---GProM, ProvSQL, SQLProv, and SmokedDuck. Our results reveal clear trade-offs between capture cost, storage overhead, provenance expressiveness, and downstream utility. 



\end{abstract}

\maketitle

\pagestyle{\vldbpagestyle}
\begingroup\small\noindent\raggedright\textbf{PVLDB Reference Format:}\\
\vldbauthors. \vldbtitle. PVLDB, \vldbvolume(\vldbissue): \vldbpages, \vldbyear.\\
\href{https://doi.org/\vldbdoi}{doi:\vldbdoi}
\endgroup
\begingroup
\renewcommand\thefootnote{}\footnote{\noindent
This work is licensed under the Creative Commons BY-NC-ND 4.0 International License. Visit \url{https://creativecommons.org/licenses/by-nc-nd/4.0/} to view a copy of this license. For any use beyond those covered by this license, obtain permission by emailing \href{mailto:info@vldb.org}{info@vldb.org}. Copyright is held by the owner/author(s). Publication rights licensed to the VLDB Endowment. \\
\raggedright Proceedings of the VLDB Endowment, Vol. \vldbvolume, No. \vldbissue\ %
ISSN 2150-8097. \\
\href{https://doi.org/\vldbdoi}{doi:\vldbdoi} \\
}\addtocounter{footnote}{-1}\endgroup

\ifdefempty{\vldbavailabilityurl}{}{
\vspace{.3cm}
\begingroup\small\noindent\raggedright\textbf{PVLDB Artifact Availability:}\\
The source code, data, and/or other artifacts have been made available at \url{https://github.com/pli26/PBench\_2027.git}
\endgroup
}

\section{Introduction}
\label{sec:intro}

\revm{Relational data provenance models how the outputs of a query are derived from its inputs}~\cite{HD17, CC09, G21, GT17}.
Provenance has become a core component of modern data management, supporting tasks such as debugging query results, explaining analytical outcomes, maintaining derived data products, reproducing computations, and auditing data-intensive workflows. The database community has proposed a rich collection of provenance models, representations, and systems. Yet despite this substantial progress, \revm{the field is lacking a standardized benchmark that enables principled comparisons of relational provenance systems.} \revdel{As a result, it remains unclear how different design choices affect performance, storage overhead, expressiveness, and the ability to support downstream applications.}

A key challenge in comparing provenance systems lies in the diversity of their underlying models and architectures. At the tuple level, systems may capture lineage~\cite{CW00b, CW01}
, which records the input tuples contributing to each output tuple, or more expressive forms such as provenance polynomials~\cite{SenellartJMR18,AF18} that \revdel{additionally} encode how input tuples are combined to derive a result.
Systems also differ in how provenance is captured and stored, ranging from query rewriting approaches to database extensions and specialized execution engines. These choices affect SQL feature support, runtime overhead, storage requirements, and supported tasks.  

\begin{figure*}[h]
\centering
  \begin{minipage}{0.65\linewidth}
    \begin{minipage}{0.49\linewidth}
      \begin{tabular}{|cccc|c}
        \cline{1-4}
  \thead{eId} & \thead{name}     & \thead{deptId} & \thead{salary} & \underline{\semNX}      \\
        \cline{1-4}
        \rowcolor{shadepurple}
  1           & Alice            & 101            & 110,000        & \textcolor{blue}{$t_1$} \\
        \rowcolor{shadepurple}
  2           & Peter            & 101            & 110,000        & \textcolor{blue}{$t_2$} \\
        \rowcolor{shadepurple}
  3           & Bob              & 102            & 80             & \textcolor{blue}{$t_3$} \\
  4           & John             & 103            & 95,000         & \textcolor{blue}{$t_4$} \\
  5           & George           & 104            & 155,000        & \textcolor{blue}{$t_5$} \\
        \cline{1-4}
      \end{tabular}
      \vspace{-4mm}
      \caption*{\tblEmp}
    \end{minipage} %
   \hfill %
    \begin{minipage}{0.49\linewidth}
      \begin{tabular}{|ccc|c}
        \cline{1-3}
  \thead{dId} & \thead{deptName} & \thead{region} & \underline{\semNX}                       \\
        \cline{1-3}
        \rowcolor{shadepurple}
  101         & Sales            & North          & \textcolor{blue}{$s_1$}                  \\
        \rowcolor{shadepurple}
  102         & IT               & North          & \textcolor{blue}{$s_2$}                  \\
  103         & Marketing        & South          & \textcolor{blue}{$s_3$}                  \\
  104         & HR               & East           & \textcolor{blue}{$s_4$}                  \\
  105         & Finance          & North          & \textcolor{blue}{$s_5$}                  \\
        \cline{1-3}
      \end{tabular}
      \vspace{-4mm}
      \caption*{\tblDept}
    \end{minipage} %
  \vspace{-4mm}
  \caption{Example employee database with relations \tblEmp and \tblDept}
  \label{fig:ex_intro_dbs}
  \end{minipage}
  \hfill %
   \begin{minipage}{0.33\linewidth}
     \begin{minipage}{1.0\linewidth}
       \begin{tabular}{c|cc|cc}
                                       & \thead{name} & \thead{salary} & \underline{Lineage}                   & \underline{\semNX}                \\
           \cline{2-3}
          \textcolor{darkgreen}{$r_1$} & Alice        & 110,000        & \textcolor{red}{\{$t_{1}$, $s_{1}$\}} & \textcolor{blue}{$t_1 \cdot s_1$} \\
          \textcolor{darkgreen}{$r_2$} & Peter        & 110,000        & \textcolor{red}{\{$t_{2}$, $s_{1}$\}} & \textcolor{blue}{$t_2 \cdot s_1$} \\
          \textcolor{darkgreen}{$r_3$} & Bob          & 80             & \textcolor{red}{\{$t_{3}$, $s_{2}$\}} & \textcolor{blue}{$t_3 \cdot s_2$} \\
           \cline{2-3}
         \end{tabular}
       \vspace{-2mm}
       \caption{Result of $\qEmp$ with lineage and provenance polynomials}
       \label{fig:resQEmp}
     \end{minipage}
   \end{minipage}
\end{figure*}


\begin{exam}\label{ex:intro_example}
  Consider the database shown in \Cref{fig:ex_intro_dbs} and the
  following query $\qEmp$ that returns employees from
  region ``North''.

  \begin{lstlisting}
SELECT name, salary
FROM  Dept JOIN Emp ON (did = deptid)
WHERE region = 'North';
  \end{lstlisting}
  \Cref{fig:resQEmp} shows the provenance of each result of $\qEmp$ according to
  the lineage~\cite{CW00b} and provenance polynomials~\cite{GK07} models.
  Lineage captures which input tuples were used to derive a result, e.g., Alice
  ($r_1$) is based on the \emph{Emp} tuple $t_1$ and the department tuple $s_1$.
  Provenance polynomials make explicit how input tuples are combined. In this example, $r_1$ is the result of joining $t_1$ with $s_1$,  represented as multiplication.
\end{exam}



 Provenance is used to support a variety of tasks, including tracing erroneous results back to their sources (backward tracing), identifying outputs affected by input errors (forward tracing), and explaining complex query behavior. 
Beyond these user-facing applications, provenance also  enables 
probabilistic query processing~\cite{van2017query,suciu2020probabilistic}, hypothetical reasoning (e.g., what-if and how-to queries)~\cite{MS12,cui2001run,BK02b,cong2012complexity}, reproducibility of computational experiments~\cite{chirigati2016reprozip,that2017sciunits}, and efficient maintenance of derived data products under updates~\cite{hoekstra2014prov}.
As \Cref{ex:intro_example} illustrates, 
 different provenance models vary in expressiveness.  
These differences have important practical implications as applications differ in the minimal expressiveness required to support them: less expressive models are insufficient while too expressive provenance will potentially incur unnecessary overhead. 

Despite the maturity of the field, relational provenance lacks a standardized benchmark.  Existing systems are typically evaluated in isolation, often using workloads tailored to their particular provenance model, implementation strategy, or target application. Thus, results are often difficult to compare, and fundamental questions remain unanswered: How does provenance overhead vary across SQL features? When is a more expressive provenance representation worth its additional cost? Do compact representations remain advantageous once downstream tasks such as debugging or reproducibility are considered? Without a common benchmark, these trade-offs remain poorly understood.
\noindent\textbf{Contributions.}
We introduce \gls{pbench}, a benchmark for systematic evaluation of relational provenance systems. \gls{pbench} evaluates systems along three complementary dimensions: (i) SQL-centric workloads that stress relational operators, query structures, and feature coverage; (ii) provenance-centric workloads  that vary provenance size, complexity, and representation characteristics; and (iii) use-case-driven workloads that evaluate end-to-end tasks such as debugging, tracing, and reproducibility.
By jointly considering these dimensions, PBench enables evaluation beyond provenance-capture performance alone, exposing trade-offs among provenance expressiveness, runtime overhead, storage cost, and downstream usability. \reva{The benchmark aids practitioners in selecting the right provenance system for their workload as well as provides researchers with a tool to systematically evaluate provenance systems and algorithms.}
Using \gls{pbench}, we conduct the first comprehensive experimental comparison of representative provenance systems, including \gls{smokedduck}, \gls{provsql}, \gls{muller}, and \gls{gprom}, on both \gls{postgres} and \gls{duckdb}.
Systems tightly integrated with the query execution engine achieve the lowest capture overhead, while systems optimized for provenance consumption can outperform lower-overhead alternatives when complete debugging or tracing workflows are considered. For certain query constructs such as nested subqueries, the ability to factorize provenance is critical for performance. We further show that highly expressive provenance models may incur substantial storage and runtime costs that are unnecessary for many applications, and that provenance-capture strategies, representation choices, and implementation choices often have a substantial impact on end-to-end efficiency. These findings suggest that provenance systems should be designed and evaluated with their target use cases in mind rather than optimized for a single performance metric. and provide practical guidance for the design of future provenance-aware database systems.

The remainder of this paper is organized as follows. We introduce common provenance models in
\Cref{sec:provenance-models},
discuss motivating use cases for database provenance and identify their
requirements in \Cref{sec:use-cases}, and give an overview of the evaluated systems and their design decisions in
\Cref{sec:system-overview}. 
We present our benchmark \gls{pbench} in \Cref{sec:benchmarks} and use this
benchmark to evaluate the systems in \Cref{sec:exp}. Related work is discussed in \Cref{sec:related_work}. We present
conclusions and discuss future work in \Cref{sec:concl-future-work}.

\section{Provenance Models}
\label{sec:provenance-models}

A key challenge in evaluating provenance systems is that they support different provenance models~\cite{CC09, G21, HD17, BK01}.
These models differ in at which granularity they track provenance (e.g., tuples or attribute values) and in whether they only track data dependencies (e.g., which input tuple does a query result tuple depend on) or also model how input tuples are combined to produce a result. 
These differences have important implications for the functionality, performance, and storage requirements of provenance systems.
This section introduces the provenance models considered in this benchmark and highlights their 
trade-offs. \revdel{of these models.}
We refer the reader to~\cite{CC09, G21, HD17, KG12} 
for detailed treatments. 



\subsection{Witnesses}
\label{sec:reduced_lineage}

The notion of a witness for a query result $\tup \in \query(\db)$ was first introduced by Buneman et al.~\cite{BK01} to denote a subset $\witness \subseteq \db$ of the input database $\db$ that is \emph{sufficient} for producing $\tup$:
\[
 \tup \in \query(\witness)
  \]
  As already observed in~\cite{BK01}, a witness may contain redundant tuples that are not needed to produce the result. To avoid such redundancy, we can require witnesses to be \emph{minimal}:
  \[
    \not\exists \witness' \subset \witness: \tup \in \query(\witness')
    \]
If the goal of provenance is to merely reproduce query results, then using a single witness as provenance is sufficient. In fact, in this case we can also use a witness for the complete query result as in~\cite{hu-24-fswcq} where $\witness \subseteq \db$ is a witness if $\query(\witness) = \query(\db)$. We will call such witnesses ``holistic'' to distinguish them from witnesses for individual query results. 
  Determining minimal holistic  witnesses \revdel{for full query results} is NP-complete in data complexity~\cite{hu-24-fswcq}. \revdel{, even for some subclasses of conjunctive queries.}

\begin{figure}[t]
  \centering
      \begin{tabular}{c|c|ccc}
                                       & \thead{region} & \underline{Witness}                 & \underline{Lineage}                       & \underline{Polynomials (\semNX)}                          \\
          \cline{2-2}
          \textcolor{darkgreen}{$r_1$} & North          & \textcolor{orange}{$\{t_{1},s_1\}$} & \textcolor{red}{\{$t_1$, $t_2$,$s_{1}$\}} & \textcolor{blue}{$\delta(t_1 \cdot s_1 + t_2 \cdot s_1)$} \\
          \cline{2-2}
          \textcolor{darkgreen}{$r_2$} & East           & \textcolor{orange}{$\{t_{5},s_4\}$} & \textcolor{red}{\{$t_5$, $s_{4}$\}}       & \textcolor{blue}{$\delta(t_5 \cdot s_4)$}                 \\
          \cline{2-2}
      \end{tabular}
      \vspace{-3mm}
  \caption{Result and provenance for \qregion}\label{fig:result-and-provenance-for}
\end{figure}

\begin{exam} \label{ex:provmodel_reduced_lineage} %
  Consider query \qregion that returns regions which have departments with employees that earn more than \$100k:
\begin{lstlisting}
SELECT DISTINCT region
FROM Dept d, Emp e
WHERE d.dId = e.deptId AND salary > 100,000;
\end{lstlisting}
  On the database from \Cref{fig:ex_intro_dbs} this query returns two results as shown in \Cref{fig:result-and-provenance-for}. Consider the first result tuple $r_1$. The witness $\{t_1, s_1\}$ shown on the right of the tuple is sufficient for producing $r_1$. 

\end{exam}
\subsection{Lineage}
\label{sec:lineage}

When it is important to identify \emph{all} inputs that contributed to a result as part of some derivation, a single witness is insufficient; a more expressive provenance model is needed.
\emph{Lineage}~\footnote{The term lineage is also used in the probabilistic database literature to refer to a different type of provenance, namely Boolean lineage formulas over input tuples. In the K-relational model, this corresponds to semiring $\posbool$. \revdel{To avoid confusion, we do not use the term lineage for $\posbool$ in this work.}} captures the set of all input tuples that participate in at least one derivation of a result. This concept was first coined in~\cite{WS97} and later formalized based on sufficiency and necessity~\cite{CW00b}.\footnote{For some approaches, Lineage is used in a looser sense and may not contain tuples from all possible derivations of a result under some operations, e.g., nested subqueries.}
For instance, for the query from \Cref{ex:provmodel_reduced_lineage}, the lineage of row $r_1$ is $\{t_1, t_2, s_1\}$ as there are two witnesses (alternative ways to derive $r_1$): $\{t_1, s_1\}$ and $\{t_2, s_1\}$.

\subsection{K-relations and Provenance Polynomials}%
\label{sec:semiring_annotations_prov_polynomial} %
Lineage identifies which tuples contributed to a result, but does not explain \emph{how} they contributed. Provenance polynomials address this limitation by explicitly encoding the derivation structure of query results.
Green et al.~\cite{GK07} introduced K-relations, a generalization of relations where tuples are annotated with elements from a commutative semiring $K$. A semiring consists of a set $K$ and two binary operations (addition and multiplication) over $K$. \revdel{ that have to fulfill a set of algebraic laws.} \revdel{: (i) both operations are commutative and associative, (ii) multiplication distributes over addition, and (iii) $K$ contains neutral elements $0_K$ and $1_K$ for addition and multiplication, respectively.} For an appropriate choice of semiring, K-relations can model \revdel{set semantics, bag semantics, and} several provenance models including Lineage and \gls{mwhyprov}~\cite{BK01} (the set of all minimal witnesses for a query). Furthermore, the semiring $\semNX$ of \emph{provenance polynomials}, whose elements are polynomials over variables $X$ representing input tuples, subsumes all provenance models expressible in the K-relational model.
Using \revdel{the provenance polynomial} semiring \semNX, each input tuple is annotated with a distinct variable. These annotations are propagated during query evaluation such that the annotation of a result tuple $\tup$ encodes both which input tuples contributed to it and how these tuples were combined. Addition represents alternative derivation (e.g., union), while multiplication represents joint use of tuples (e.g., join).

\begin{exam}[Provenance Polynomials]\label{ex:provenance-polynomials}
  Consider again query \qregion and its result shown in \Cref{fig:result-and-provenance-for}. The provenance polynomial for tuple $r_1=\texttt{(North)}$ encodes two alternative derivations:  joining $t_1$ with $s_1$ or joining $t_2$ with $s_1$. Furthermore, the result was subjected to duplicate elimination (\lstinline!DISTINCT!, represented as $\delta$ in the polynomial).\footnote{The $\delta$ operator is part of an extension \revdel{of semirings} that models duplicate elimination~\cite{AD11d}.}
\end{exam}

Provenance polynomials provide a strong guarantee: given the polynomial for a query result, we can determine how the result would change if the multiplicities of input tuple were modified. 
\revdel{Importantly, the polynomials remain valid even when input tuples are deleted or their multiplicity is changed.}\footnote{Handling insertions of new tuples requires more expressive provenance models extending the K-relational framework.~\cite{gradel2020provenance, XZ18, GT17a,LS16}}


\iftechreport{
\begin{exam}[Maintaining Results]\label{ex:prov-maintainance}
  Continuing with \Cref{ex:provenance-polynomials},
  consider the polynomial for tuple $r_1$:
  \[
    \delta(t_1 \cdot s_1 + t_2 \cdot s_1)
    \]
    Let us assume that we deleted the input tuple $t_1$ (setting its multiplicity to zero) and increased the multiplicity of the input tuple $s_1$ to $2$ (there are two copies in the input). Will $r_1=$\texttt{(North)} still be in the result? To answer this question, we  evaluate the polynomial (function $\delta$ returns $1$ for any non-zero input) by substituting each  variable with the multiplicity of the corresponding input tuple:
    \[
      \delta(0 \cdot 2 + 1 \cdot 2) = \delta(0 + 2) = \delta(2) = 1
    \]
Sine the result is non-zero, tuple $r_1$ is still in the query result. 
\end{exam}
}

\iftechreport{
\subsection{Coarse-grained Over-Approximations}
\label{sec:approx_prov}

\revdel{Tracking provenance at the granularity of rows provides detailed information about how query results are derived. However, for some use cases this is overkill, e.g., when it is enough to have a subset of the input database (witness) on which a query produces the same result as on the full database.} For some applications, it is sufficient to capture provenance at a coarser granularity than individual rows, trading precision for smaller provenance size. For instance,  Niu et al.~\cite{NiuGLLGKLP21} propose \emph{provenance sketches}, which track provenance at the granularity of fragments induced by a horizontal partitioning of a relation. This is also related to summarization of provenance polynomials~\cite{ainy-16-p, AB15a}. 
}



\iftechreport{
\begin{exam} \label{ex:provmodel_approx_prov} %
  For instance, consider a range-based horizontal partition of table \texttt{Dept} on attribute \texttt{region}. The coarse-grained provenance of \qregion using the partition would contain the two fragments $f_{North} = \{s_1, s_2, s_5\}$ and $f_{East} = \{s_4\}$ as only these fragments contain provenance. This is an over-approximation of lineage, because the tuple $s_5$ does not belong to the lineage of result tuple $r_1$ or $r_2$.
\end{exam}
}
\section{Use Cases}
\label{sec:use-cases}

The usefulness of a provenance system ultimately depends on the tasks it enables. \revdel{Different applications require different forms of provenance and place different demands on provenance-capture, storage, and querying.}
This section reviews use cases for relational provenance and identifies their requirements in terms of  provenance models and system functionality.  
\revm{One major insight is} that evaluating provenance systems solely based on capture performance is insufficient:
a provenance representation that is efficient to capture may incur additional overhead for downstream tasks.

\subsection{Debugging Query Results}
\label{sec:use_case_debugging}

By tracking which outputs of a query depend on which inputs, database provenance is a useful tool for debugging.
\emph{Backward debugging} starts from an unexpected result and seeks the input tuples responsible for it.
For instance, assume that in our running example we  consider result tuple $r_3$ (result of $\qEmp$) suspicious, because its salary value is unreasonably low. The provenance of this tuple unveils that this 
is due to the low salary of $t_3$.
\emph{Forward debugging} starts from known problematic data and determines which query results may be affected.
For instance, if some data is imported from an unreliable source, then we would like to understand which query results are affected by this data. 
In both cases of debugging, provenance narrows the search space by identifying relevant data dependencies.

\revdel{In terms of provenance models,} Debugging requires provenance that captures all contributing tuples across all derivations such as polynomials or Lineage. Single witnesses are insufficient because they do not identify all problematic data dependencies,
\iftechreport{Note that we assume that the query itself is correct. 
Fixing issues with the query requires orthogonal techniques which are beyond the scope of this benchmark~\cite{TC10, bidoit-15-efcpexwnq, BH14, CJ09, DL21,AG25, li-23-qrdcs, li-23-er, MK09}.} 

\subsection{Reproducing Results}
\label{sec:use_case_reproducibility}
Reproducibility of computational experiments requires, at a minimum, that rerunning an experiment in a different environment should produce the same result. Provenance enables the creation of \emph{``reproducibility packages''}~\cite{chirigati2016reprozip, that2017sciunits} which contain sufficient data and instructions to ensure this. For computations that involve a relational database, 
a reproducibility package should only include subsets of the database(s) accessed by the experiment that are sufficient for guaranteeing that all executed statements  return the same result as in the original execution~\cite{PM15, PW15}.
%
%
%
Because a witness is by definition sufficient to regenerate a query result, witnesses are the least expressive provenance model required for reproducibility. More expressive models \revm{are overkill for this task.} \revdel{such as lineage and provenance polynomials are also sufficient, but generally capture information that is unnecessary for this task.}
\begin{exam} \label{ex:use_case_reproducibility}
  Assume that query \qregion (\Cref{ex:intro_example}) is part of a computational experiment. A reproducibility package for this experiment only needs to include a single \revm{holistic} witness for this query. For \qregion such a witness can be generated by computing the union of a witness for each result tuple (\Cref{fig:result-and-provenance-for}):
  \[
\witness = \{t_{1},t_5,s_1,s_4\}
    \]
  \end{exam}

\subsection{Probabilistic Databases}
\label{sec:probablistic_databases}
Probabilistic databases~\cite{van2017query} model data uncertainty through a probability distribution over possible worlds. \revdel{A commonly used model is tuple-independent databases~\cite{van2017query}, where each tuple is associated
with a marginal probability of existence.}
Evaluating queries over such databases requires computing the marginal probability for each possible result tuple to appear in the query's output.
\revdel{Provenance plays an essential role in this computation~\cite{van2017query, suciu2020probabilistic}.} Provenance polynomials
provide a symbolic representation of the derivations  of a result tuple and can be used to
compute marginal probabilities under bag semantics~\cite{van2017query, suciu2020probabilistic}. Under set semantics, Boolean formulas over variables representing input tuples (semiring $\posbool$) are sufficient. 
\revdel{Unlike debugging or reproducibility,} Probabilistic query evaluation requires knowing the exact derivation structure of query results. Consequently, witnesses and lineage are insufficient. \revdel{, and provenance polynomials (or Boolean provenance formulas under set semantics) are required.}

\begin{exam}[Probabilistic Databases] \label{ex:use_case_prob_dbs}
Consider the polynomial for result tuple $r_1$ of query $\qregion$. By substituting addition with ``or'' and multiplication with ``and'', we get the ``Lineage'' formula:
  \[
 (t_1 \land s_1) \lor (t_2 \land s_1) = s_1 \land (t_1 \lor t_2)
  \]
  Assuming input tuple probabilities $p(t_{1}) = 0.8$, $p(t_2) = 0.9$, $p(s_1) = 0.5$, the marginal probability of $r_1$ is the same as the probability of its Lineage formula evaluating to true~\cite{van2017query}:
  \[
    p(r_1) = p(s_1) \cdot (1 - ((1 - p(t_1)) \cdot (1 - p(t_2)))) = 0.5 \cdot (1 - 0.2 \cdot 0.1) = 0.49
    \]
\end{exam}


\subsection{View Maintenance \& View Update}
\label{sec:use_case_whatif_howto}
View maintenance and view-update problems require reasoning about how changes to input data affect query results. 
In view maintenance~\cite{GM93a} and what-if analysis~\cite{mohammed-24-f, AK16a} the output of a query should be updated to reflect an update to the database. 
For any deletion of a subset of inputs, the provenance polynomial of a query result can be used to evaluate the impact of this deletion 
by replacing the variables for deleted tuples with zero and reevaluating the polynomials.
\iftechreport{\footnote{With the extensions from~\cite{AD11d}, aggregate queries are also supported. Furthermore, there are provenance models that also deal with negation and can support insertions~\cite{GT17a, LL18}}}
In view update (\textit{How-to} analysis~\cite{MS12}), a desired change to the output of a view should be translated into an update to the database such that running the view's query over the updated database yields the requested update to the view's result.
If we limit updates to deletions, then this is referred to as \emph{delete propagation}~\cite{BK02b, kimelfeld-12-mcvdp}.
Using provenance polynomials, this boils down to constraint-solving~\cite{MG11c, MS12}: find an assignment of input variables that determines which tuples to delete. \revdel{ such that the result tuple polynomials evaluate to a desired multiplicity.} 
Lineage and, thus, also a single witness, are insufficient for view maintenance and update, as it does not track how input tuples were combined, necessary for determining how deletions affect  results.

\begin{exam}[What-If and How-to] %
\label{ex:use_case_vm_whatifhowto} %
Suppose Alice does not work for the company anymore (tuple $t_1$ is deleted). To determine the impact of this update on \qregion, we can replace $t_1$ with $0$ in the polynomial for every result tuple. Any tuples whose polynomial now evaluates to zero will no longer be in the result, e.g., for $r_1$:
\[
\delta(0 \cdot s_1 + t_2 \cdot s_1) =\delta(t_2 \cdot s_1)
  \]
  Thus, $r_1$ is still in the result. 
  Now consider a How-to query. To delete result tuple $r_1$ but keep $r_2$, 
  we have to solve the following constraints:
  \begin{align*}
    t_1 \cdot s_1 + t_2 \cdot s_1 &= 0
        &t_5 \cdot s_4 &> 0
  \end{align*}
  For example, one possible solution is to delete $s_1$ (setting $s_1=0$).
\end{exam}

\subsection{Optimizing Data Management}
\label{sec:prov_optimization}

Provenance also enables new optimizations in relational databases. Since the provenance of a query is sufficient to reproduce its result, it acts as a compact summary of the data relevant to that query.
For example, the provenance of a query $\query_1$ can be materialized and reused to accelerate the evaluation of a related query $\query_2$ by executing $\query_2$ over $\query_1$'s provenance rather than the full database~\cite{NiuGLLGKLP21,wu-17-cdpdvms}. Provenance can also guide physical design decisions: data that frequently appears in query provenance can be prioritized for placement in faster storage or caches~\cite{G24}.
These applications typically only require identifying data that may influence a result, not how it contributes to the result. Consequently, lightweight provenance models such as holistic witnesses or coarse-grained approximations thereof (e.g., provenance sketches~\cite{NiuGLLGKLP21}) are typically sufficient. 

\begin{table*}[t]
\centering
{\footnotesize
\begin{tabular}{|l|l||c|c|c|c|}
\hline
\rowcolor{WhiteSmoke}
  \textbf{Category} & \textbf{Property}
& \textbf{ProvSQL}
& \textbf{GProM}
& \textbf{SmokedDuck}
& \textbf{SQLProv} \\
\hline

\multirow{2}{*}{Architecture}
& Type
& Extension
& Middleware
& Modified Execution Engine
& Extension \\
& Backend
& PostgreSQL
& Multiple
& DuckDB
& PostgreSQL \\
\hline

\multirow{2}{*}{Capture}
& Workflow
& Single-phase
& Single-phase
& Two-phase
& Two-phase \\
& Strategy
& Circuit propagation
& Annotation propagation
& I. Mapping + II. Backtrace
& I. Mapping + II. Replay \\
\hline

\multirow{4}{*}{Provenance}
& Lineage
& \syscan\, \revm{(via polynomials)}
& \syscan
& \syscan
& \syscan \\
& Witnesses
& \syscan\, \revm{(via polynomials)}
& \syscan\, \revm{(via lineage)}
& \syscan\, \revm{(via lineage)}
& \syscan\, \revm{(via lineage)}\\
& Provenance Polynomials
& \syscan
& \syscan (SPJ)
& \syscan
& \syscant \\
& Coarse-grained
& \syscant
& \syscan
& \syscant
& \syscant \\
\hline

\multirow{5}{*}{SQL Support}
& SPJ (+DISTINCT)
& \syscan
& \syscan
& \syscan
& \syscan \\
& Aggregation
& Partial
& \syscan
& \syscan
& \syscan \\
& Set Operations
& Set only
& \syscan
& \syscan
& \syscant \\
& Nested Queries
& \syscant
& \syscan
& \syscan
& \syscan \\
& Additional Features
& --
& Top-K
& Top-K
& Window, Recursive, Top-K \\
\hline

Storage
& Additional Storage
& Circuits in \gls{mmap}'ed files
& None
& In-memory Maps
& Logging Tables \\
\hline

\end{tabular}
}
\caption{Comparison of evaluated provenance systems. \revm{``via X'' means that this type of provenance requires first generating provenance of type X and then translating it into the desired type of provenance.}}
\label{fig:tbl_systems_capbility}
\end{table*}

\iftechreport{

\begin{exam}[Optimization]\label{ex:use_case_optimization}
  Assume we have captured coarse-grained provenance for \qregion as explained in \Cref{ex:provmodel_approx_prov} containing the fragments $f_{North}$ and $f_{East}$ for regions ``North'' and ``East''.
  The
  \begin{minipage}{0.54\linewidth}
  following query differs from \qregion 
  only in using a stricter \lstinline!WHERE! condition. This query can be evaluated on
  $\{f_{North},$ $f_{East}\}$ as its provenance
  \end{minipage}
  \begin{minipage}{0.45\linewidth}
  \begin{lstlisting}
    SELECT DISTINCT region
    FROM Dept d, Emp e
    WHERE d.dId = e.deptId
    and salary > 115,000;
  \end{lstlisting}
\end{minipage}
  is  contained in \qregion's provenance.  
\end{exam}

}

\section{System Overview}
\label{sec:system-overview}



For the benchmark evaluation we only consider  
reasonably complete systems. 
We selected a representative set of systems regarding the architectural / algorithmic decisions.
\Cref{fig:tbl_systems_capbility} compares these systems \gls{gprom}~\cite{AF18}, \gls{provsql}~\cite{SenellartJMR18}, \gls{smokedduck}~\cite{MohammedSK023} and \gls{muller}~\cite{MD18a} on their system architecture \& how provenance is captured,  supported provenance models, supported SQL features, and provenance representation and query capabilities. We show how these systems capture provenance for an example query in \withlongversion{\cite{techreport}}{\Cref{sec:app-evaluated-systems}}.




\subsection{GProM}
\label{sec:gprom}

\gls{gprom}~\cite{AF18} 
compiles provenance requests into pure SQL, supporting \gls{postgres}, \gls{sqlite}, \gls{duckdb}, \gls{monetdb}, and \gls{oracle} as backends. For positive relational algebra, \gls{gprom}
computes a flat-relational encoding of \gls{provpoly} while for more general queries its model encodes at least \gls{lineage}.
\iftechreport{In addition, \gls{gprom} supports coarse-grained provenance.} 
\gls{gprom}
uses a \gls{propagation} approach: the user selects which attributes of input tables to treat as provenance and \gls{gprom} instruments the input query $\query$ to construct a SQL query $\query_{rewr}$ that propagates these annotations such that each result tuple of $\query_{rewr}$ pairs a result tuple of $\query$ with the selected attributes of tuples from its provenance. \gls{gprom} exposes provenance capture as a new SQL query feature and, thus, full SQL can be used to combine capture and querying of provenance 
in a single query.


\subsection{ProvSQL}
\label{sec:provsql}

\gls{provsql} ~\cite{SenellartJMR18} is a \gls{postgres} extension that supports
provenance polynomials encoded as circuits. Each circuit node is identified through an automatically generated UUID. To enable provenance tracking, users invoke the UDF \texttt{add\_provenance}, which augments each table with a new \gls{provsql} \revm{column associating each row with a variable (encoded as a UUID).}
During provenance capture, queries are instrumented with UDF calls that create  circuits.  Circuit nodes and edges are created by sending IPC  messages to a background worker, which stores the circuits in memory-mapped files. Each result tuple of the instrumented query contains an additional \texttt{provsql} \revm{attribute that stores the UUID of the root node of its polynomial circuit.} \gls{provsql} provides UDFs for constructing a string representation of a circuit and for evaluating it 
\revm{using a user-provided \emph{``provenance mapping''} that assigns semiring elements to variables.}


\subsection{SmokedDuck}
\label{sec:smoked-duck}
\gls{smokedduck} ~\cite{MohammedSK023} extends the execution engine of \gls{duckdb} with native 
provenance support. Capture is performed in two phases. During query execution, instrumented physical operators record in-memory tables  that map each output tuple to the input tuple identifiers  that contributed to it. Provenance is reconstructed on demand \revm{for a single or all result tuples of a query} by recursively joining these mapping tables to trace dependencies back to the base tables. This top-down reconstruction during the 2nd phase avoids materializing provenance for intermediate results that do not eventually contribute to the final query result. 
\gls{smokedduck} also supports provenance polynomials.



\subsection{SQLProv}
\label{sec:sqlprov}

\gls{muller}~\cite{MD18a} captures fine-grained provenance for
SQL through query instrumentation. Implemented on top of \gls{postgres}, the approach supports both tuple- and attribute-level provenance. 
Provenance is captured in two phases. In the first phase, the input query is instrumented to create tuple identifiers and log input-output mapping for each  operator, similar to \gls{smokedduck}. These mappings are recorded in logging tables through injected UDF calls. 
In the second phase, the input query is instrumented to operate on provenance identifiers instead of data values. Additional UDFs retrieve the logged mappings,  while computations on values are replaced with set-union operations over provenance identifiers. The resulting tuples (or attribute values) store sets of input tuple (or attribute value) identifiers that constitute their Lineage.



\subsection{System Comparison}
\label{sec:sys_comp}
The evaluated systems differ along three primary dimensions: pro\-ve\-nance-\-capture strategy, provenance representation, and storage architecture.
\gls{gprom} and
\gls{provsql} construct provenance during query execution and expose it immediately to the user, whereas \gls{muller} and
\gls{smokedduck} use a two-phase workflow in which data dependencies for parts of the query are first recorded and provenance is reconstructed later. This design can be advantageous when provenance is captured once but queried multiple times, as the capture cost is incurred only once.
The systems also differ in how provenance is represented. \gls{gprom} encodes provenance as a mapping table that associates each result tuple with contributing tuples, potentially duplicating the result tuple if necessary. \revm{This ``normalized'' representation can lead to redundancy when tuples from different inputs independently contribute to a result, e.g., for queries with multiple nested subqueries.} 
For each result tuple,
\gls{provsql} uses an additional attribute to store the UUID of the root gate of a circuit for the row's provenance polynomial, the circuits themselves are stored in \glsfmtlong{mmap} files. 
\gls{muller} represents provenance of a result tuple as a set of tuple ids encoded as a Postgres array value. 
\gls{smokedduck} displays the row ids of provenance
tuples. Finally, the systems differ in their storage requirements. \gls{gprom} captures provenance by running rewritten queries and
requires no extra storage, whereas extra storage is needed
for \gls{provsql} (the \gls{mmap} files storing circuits), \gls{muller} (the logging tables) and \gls{smokedduck} (in memory mapping tables). 
\section{PBench}%
\label{sec:benchmarks} %

We now introduce \gls{pbench}, our benchmark for evaluating relational provenance systems. \gls{pbench} evaluates the entire provenance lifecycle, including capture, storage, querying, and downstream use. The benchmark consists of three complementary workload families that stress different aspects of provenance systems: (i) application-oriented tasks derived from common provenance use cases, (ii) workloads that vary provenance size and structural properties, and (iii) workloads that exercise increasingly complex SQL constructs. Together, these workloads expose trade-offs among provenance expressiveness, capture overhead, storage requirements, and downstream usability.
We first discuss the benchmark design, evaluation metrics, and the data generation process before presenting the individual benchmark tasks. As in TPC-H and other benchmarks, a \emph{scale factor} \paramSF controls the size of the input database \revm{and can be used to evaluate scalability of systems in data size.}

\iftechreport{
\subsection{Design Considerations}
\label{sec:bench_design}
\gls{pbench} organizes benchmark tasks into three 
workload families.

\parttitle{Use-case-driven workloads}
These workloads evaluate complete provenance workflows derived from practical applications such as debugging, reproducibility, and probabilistic query processing. They measure not only provenance capture but also the cost of consuming provenance in a task-specific manner.

\parttitle{Provenance-centric workloads}
These workloads isolate the effect of provenance characteristics such as total provenance size, provenance size per result, intermediate provenance volume relative to final provenance size, and factorization. They reveal how provenance representation affects scalability.


\parttitle{Query-centric workloads}
These workloads evaluate how query structure and SQL features influence provenance capture and storage. They stress systems with increasingly complex relational operators and language constructs.
}

\iftechreport{
\begin{figure}[t]
\vspace{-5mm}
{\footnotesize
  \begingroup
  \centering
  \begin{tabular}{|l|p{7cm}|}
    \hline
    \thead{Notation}       & \thead{Description} \\
    $\paramSF$             & Scale factor for the benchmark                                                                                                                                 \\
    $\paramResultFrac$     & Fraction of query result tuples for which provenance is requested                                                                                              \\
    $\paramInputFrac$      & Fraction of input tuples which should be traced to a query's result                                                                                            \\
    $\sizeTotProv$         & Total provenance size for all result tuples of a query                                                                                                         \\
    $\sizePerResProv$      & Average size of the provenance of a single result tuple                                                                                                        \\
    $\sizeFactorFrac$      & Ratio between the size of the factorized provenance polynomial and the size of its equivalent sum-of-product (SOP) representation\\
    $\sizeWitnessFullFrac$ & Ratio between the size of a single witness and the size of the full lineage of a query                                                                         \\
    \hline
    $\costEtoE$            & End-to-end task runtime (provenance capture + querying + additional task-specific steps)                                                                                                                       \\
    $\costCap$             & Runtime for capturing provenance                                                                                                                               \\
    $\costQueryProv$       & Runtime of querying provenance data                                                                                                                            \\
    $\costTask$            & Runtime of a task that uses queried  provenance                                                                                                                         \\
    $\costPrepareDB$       & Runtime for preparing a database to be able to capture provenance                                                                                              \\
    \hline
    $\sizeStorage$         & Storage overhead incurred by a system to run a task                                                                                                 \\
    $\sizeBaseStorage$     & Storage overhead for preparing a database for provenance capture                                                                                    \\
    \hline
  \end{tabular}
  \vspace{-3mm}
  \caption{Parameters and metrics of the benchmark}
  \label{fig:notations}
  \endgroup
}
\end{figure}


~\Cref{fig:notations} shows notation we use for parameters (that are varied in individual tasks) and metrics used in \gls{pbench}.}

\subsection{Metrics}
\label{sec:bench_metrics}

\ifnottechreport{
\begin{figure}[t]
\vspace{-5mm}
{\footnotesize
  \begingroup
  \centering
  \begin{tabular}{|l|p{7cm}|}
    \hline
    \thead{Notation}       & \thead{Description} \\
    $\costEtoE$            & End-to-end task runtime (provenance capture + querying + additional task-specific steps)                                                                                                                       \\
    $\costCap$             & Runtime for capturing provenance                                                                                                                               \\
    $\costQueryProv$       & Runtime of querying provenance data                                                                                                                            \\
    $\costTask$            & Runtime of a task that uses queried  provenance                                                                                                                         \\
    $\costPrepareDB$       & Runtime for preparing a database to be able to capture provenance                                                                                              \\
    \hline
    $\sizeStorage$         & Storage overhead incurred by a system to run a task                                                                                                 \\
    $\sizeBaseStorage$     & Storage overhead for preparing a database for provenance capture                                                                                    \\
    \hline
  \end{tabular}
  \vspace{-3mm}
  \caption{Metrics used in the benchmark}
  \label{fig:notations}
  \endgroup
}
\end{figure}


 \revm{ ~\Cref{fig:notations} shows the metrics used in \gls{pbench}.}}
For each task, \gls{pbench} requires reporting
\emph{runtime} and \emph{storage overhead}. Depending on the workload, end-to-end time $\costEtoE$ is  decomposed into  capture (\costCap),  provenance querying (\costQueryProv), and task execution (\costTask):
\begin{equation}
\revm{   \costEtoE = \costCap + \costQueryProv + \costTask} \tag{Task execution time breakdown}
 \label{eq:eteMeasure}
\end{equation}
For systems that separate provenance capture into logging and reconstruction phases (e.g., \gls{smokedduck} and \gls{muller}), capture time is further decomposed into \costCapOne and \costCapTwo.
%
Storage overhead (\sizeStorage) includes all additional data generated for
provenance tracking, whether written to disk
(e.g., \gls{provsql} stores provenance
circuits as external files) or stored as database tables (e.g., \gls{muller} logs provenance in relational tables). Furthermore, some systems require augmenting the input database to enable provenance tracking. For these
systems, we also report the one time storage overhead of augmenting the base data (\sizeBaseStorage)
and the time (\costPrepareDB) needed to prepare the input database.



\subsection{Data Generation}
\label{sec:bench_data_gen}

\iftechreport{
\begin{table}[t]
  \centering
{\footnotesize
  \begin{minipage}[t]{0.50\linewidth}
\begin{tabular}{|c|c|c|}
  \thead{Table}        & \thead{\#Col.} & \thead{\#Rows}                   \\ 
  \hline
  \Tfp{n}              & 8              & $n \cdot \paramSF$               \\
  \Tjoin{c}            & 4              & $5 \cdot \paramSF \cdot 10^{4}$  \\
  \Tjoin{s}            & 4              & $25 \cdot \paramSF \cdot 10^{3}$ \\
  \Tjoin{1}, \Tjoin{2} & 5              & $\paramSF \cdot 10^{4}$          \\
  \hline
\end{tabular}
  \end{minipage}\hfill
  \begin{minipage}[t]{0.48\linewidth}
\begin{tabular}{|c|c|c|}
  \thead{Table}        & \thead{\#Col.} & \thead{\#Rows}                   \\ 
  \hline
  \Tgrpnum{n}          & 4              & $n \cdot \paramSF \cdot 10^{3}$  \\
  \Tgrpsize{n}         & 4              & $n \cdot \paramSF \cdot 10^{3}$  \\
  \Tfac{1}, \Tfac{2}   & 5              & $\paramSF \cdot 10^{4}$          \\
  \Tgraph              & 2              & $\paramSF \cdot 10^{5}$          \\
  \hline
\end{tabular}
  \end{minipage}
}
  \caption{Synthetic tables used in the benchmark}\label{tab:tables-used-in-the-benchm}
\end{table}
}

\gls{pbench} combines standard decision-support data with synthetic datasets specifically designed to control provenance characteristics. We use the \benchTPCH dataset scaled by the benchmark scale factor \paramSF, together with  17 synthetically generated tables that allow us to independently vary provenance size, provenance factorization, query selectivity, and query structure. \ifnottechreport{\revm{We will state details about the synthetic datasets where needed to understand the tasks or experimental results. For additional details see \cite{techreport}.}}  
  \iftechreport{
\Cref{tab:tables-used-in-the-benchm} summarizes the characteristics of all synthetic tables
used in the benchmark. All attributes in synthetic tables are uniformly distributed.}
\iftechreport{
Table \Tfp{n}, for $n \in \{1k \cdot \paramSF,100k \cdot \paramSF,2M \cdot \paramSF,10M \cdot \paramSF\}$, varies the number of distinct attribute values, allowing control over the provenance size per output tuple.
Tables \emph{$\Tjoin{c}$, $\Tjoin{s}$, $\Tjoin{j}$}  and
\emph{$\Tjoin{jj}$} contain attributes with at most $1\text{K} \cdot \paramSF$ distinct values and are used in join
conditions to control join selectivity and result cardinality.
Tables $\Tgrpnum{n}$ and $\Tgrpsize{n}$ are designed for aggregation queries, where $n$ controls the number of groups and the number of tuples per group,  respectively.
Tables \Tfac{1} and \Tfac{2}
are used to control
the degree of provenance factorization.  
Finally, \Tgraph represents an edge relation of a graph with $1\text{K} \cdot \paramSF$ nodes and $10^{5} \cdot \paramSF$ edges, and is used to evaluate recursive queries such as reachability. We show the SQL code for every benchmark query and provide additional details about these queries such as intermediate result sizes in~\withlongversion{\cite{techreport}}{\Cref{sec:appendix_query_template}}.
}

\subsection{Use-case-driven Workloads}
\label{sec:use-case-specific}


Use-case-driven workloads evaluate complete provenance workflows rather than provenance capture alone. 
\iftechreport{In particular, tasks that require full input or output rows may impose additional work on systems that return only tuple identifiers, since these identifiers must be joined back with the base tables or query result  to retrieve attribute values.}
  Unless stated otherwise, we decompose the end-to-end execution time \revm{as shown above} into:
  (1) capture provenance, (2) query captured provenance to retrieve relevant rows when needed, and (3) perform the task-specific computation over the retrieved data.
 \revm{Systems may combine these steps unless explicitly disallowed.}
 We present additional details about the system-specific implementations  in \withlongversion{\cite{techreport}}{\Cref{sec:prov-syst-setup}}. 

%
\noindent\task{Backward Debugging}{backward-debug}
traces a fraction $\paramResultFrac \in \{1\%, 10\%, 50\%\}$ of erroneous  result tuples back to the input tuples responsible for producing them.
The number of provenance tuples per  $\paramResultFrac=1 \%$
is $\sim 10 \text{K} \cdot \paramSF$. 
We evaluate backward debugging using a query $\qBDebug$, a join followed by group-by aggregation that produces $1\text{K}$ result tuples.
\iftechreport{This workload evaluates whether a system can efficiently
compute  provenance for a selected subset of query results.} The workflow follows the standard protocol, where the last step filters provenance to return explicit data for the selected result tuples. Systems may push the selection into the capture phase.
We evaluate backward debugging using query $\qBDebug$, a join followed by group-by aggregation that produces $1\text{K}$ result tuples.



\newcommand{\taskinfobox}[3]{ %
\begin{mdframed}[linewidth=1pt,roundcorner=4pt,backgroundcolor=black!10,skipabove=3pt,innertopmargin=2pt,innerbottommargin=2pt]
\footnotesize{
  \textbf{Minimum viable provenance model:} #1\\
  \textbf{Task:} #2\\
  \textbf{Evaluates:} #3
}
\end{mdframed}
}

\task{Forward debug}{forward-debug-rows}
starts from a fraction $\paramInputFrac \in [1\%,5\%]$ of problematic input tuples and identifies query results that may be affected by them. \revm{This workload evaluates the ability of a provenance system 
return all result rows whose provenance  contains at least one erroneous input tuple.}
We use query templates: $\qFDebug$, a join followed by aggregation, and $\qFDebugJ$, a join query. \iftechreport{See ~\Cref{sec:appd-templ-forward-debug}.}
\iftechreport{We use table \emph{$\Tgrpnum{1k}$}.}
Additional forward debugging variants are described in \withlongversion{\cite{techreport}}{\Cref{sec:appd-forward-debuggin}}, including determining which queries in a workload are affected by erroneous inputs 
and  mapping each erroneous input to the result tuples it affects.

%
\task{Reprod.}{reproducibility}
 evaluates whether a system can compute a subset of the input data sufficient to reproduce a query result. 
The workflow therefore consists of (i) capturing and materializing provenance
($\costCap + \costQueryProv$), and (ii) re-executing the query on the
materialized provenance ($\costTask$). We separate these steps to
reflect the creation and subsequent use of a reproducibility package.
%
\revm{We use two workloads: query $\qLin$ is a join followed by a group-by \lstinline!min! aggregation. \iftechreport{This query joins $\Tfp{10M}$ with
\Tjoin{c}.}
The total size of a holistic witness (which is equal to the size of the lineage) for this query is $\sim10M \cdot \paramSF$ \iftechreport{\big($(10M$ + $10K) \cdot \paramSF$\big)} tuples.
}
\revm{The other is a query template $\qWit$, a group-by aggregation on top of a join. We vary join selectivity through parameter
$\qparam{n} \in \{1k \cdot \paramSF, 100k \cdot \paramSF, 2M \cdot \paramSF\}$ which affects the left input of the join \iftechreport{(table $\Tfp{\qparam{n}}$)}, resulting in witness sizes of $\sizeWitnessFullFrac \in \{0.01\%, 1\%, 20\%\}$ relative to the full lineage ($\sim 10 M \cdot \paramSF$).}

\noindent\revb{\task{What-If}{what-if-ana} evaluates the ability of systems to incrementally maintain the result a query using materialized provenance
under
hypothetical deletions of input tuples. We consider the query template \qWhat, a
SPJ query, and investigate a scenario in which a subset
 $\qparam{r} \in \{1\%, 10\%, 50\%\}$  of input  tuples in the provenance is
deleted ($\{10^{4} \cdot \paramSF, 10^{5} \cdot \paramSF, 5 \cdot 10^{5}
\cdot \paramSF\}$). We measure the capture time ($\costCap$) and cost of computing a delta for the query result based on the materialized provenance and a delta for the input ($\costQueryProv$).} 


\subsection{Provenance-centric Workloads}
\label{sec:bench_prov_specific}

These workloads isolate the impact of provenance characteristics on system performance. \reva{For two-phase systems such as \gls{muller} and \gls{smokedduck}, the over-all runtime and the runtime of the first phase ($\costCapOne$) should be reported.}


%
\noindent\task{Prov. per Result}{per-result-provenance}
\revm{fixes total lineage size $\sizeTotProv=10M\cdot\paramSF$ and varies average provenance per result \sizePerResProv from $10$ to $10^6$. Query \qFPAgg computes a group-by average query \iftechreport{(table $\Tfp{10M}$)} and computes averages; \qFPDist computes the \texttt{DISTINCT} values of a grouping attribute.} 

\task{Ttl. Prov. Size}{totalprovsize} 
 varies \sizeTotProv from $100K
\cdot \paramSF$ 
to $10M \cdot \paramSF$.  Query $\qVPGN$ is a group-by aggregation. We fix $\sizePerResProv$, the provenance size per result while vary the number of result tuples. Query $\qVPGS$ fixes the number of results and varies $\sizePerResProv$.

\noindent\task{Interm. Prov. Size}{inter-prov-size}
\revm{evaluates how systems deal with large provenance for intermediate results when the provenance of the final query result is small.}
\iftechreport{Many provenance systems generate substantially more provenance for intermediate query results than is ultimately needed for the final query output. When only a small fraction of this provenance contributes to the final result, top-down construction (as in \gls{smokedduck}) can avoid reconstructing unnecessary provenance, whereas bottom-up approaches (as in \gls{muller}) and single-phase bottom-up capture (as in \gls{gprom}) cannot.}
\revm{We use
query $\qTopK$ which is a top-k query over a sorted group-by result.  We vary \sizeSpuriousProv, the fraction of intermediate results provenance that contributes to the final query result  from $\frac{1}{2 \cdot \paramSF}$ to $\frac{1}{1,000 \cdot \paramSF}$ by varying $k$.} \iftechreport{The distinct values of $\sizeSpuriousProv$ we consider are $\{\frac{1}{2 \cdot \paramSF}, \frac{1}{10 \cdot \paramSF}, \frac{1}{100 \cdot \paramSF}, \frac{1}{1,000 \cdot \paramSF}\}$.}

\iftechreport{Several use cases, including probabilistic query processing and hypothetical reasoning (e.g., what-if and how-to queries), require provenance polynomials because they depend on the derivation structure of query results.
While provenance capture provides the foundation for these use cases, they require additional functionality beyond basic capture and querying, which is only supported by some systems (e.g., FADE~\cite{mohammed-24-f} built on \gls{smokedduck} for what-if queries, and \gls{provsql} for probabilistic query evaluation). We therefore focus in this workload on the common prerequisite: capturing provenance polynomials.}
\noindent\task{Provenance Polynomials}{prov-poly-T}  computes provenance polynomials for SPJ queries
$\qPPJa, \qPPJb$, and
$\qPPJc$, which vary the number of joins, and query $\qPPJA$, which is a group-by aggregation over a join. 
\iftechreport{We measure capture time ($\costCap$ with the breakdown into $\costCapOne$ and $\costCapTwo$ for 2-phase systems) and storage overhead ($\sizeStorage$).}
For SPJ queries, the size of generated polynomials is constant in the data size and linear in the number of joins. For \qPPJA, each  polynomial contains $\sim 10 K \cdot \paramSF$ operations (gates).  

%
\noindent\task{Factorization}{factorize} evaluates a system's ability to
exploit factorization of provenance \reva{which is critical when there is significant redundancy in enumerating all combinations of input tuples that contribute to a result. Important examples include queries with multiple nested subqueries or aggregation / \lstinline!DISTINCT! before joins. Note that this issues is not limited provenance polynomials, but also arises for lineage for systems like \gls{gprom} that use flat representations.}
\revm{We compare runtime on pairs of queries which share the same provenance, but produce different factorization structure:}
joining before duplicate elimination (\qJoinDist) with duplicate elimination before joining (\qDistJoin), and joining before aggregation (\qJoinAgg) with preaggregation before join (\qAggJoin).
Factorization potential $\sizeFactorFrac$ is measured as the size of factorized versus flat provenance.
\iftechreport{For provenance polynomials $\sizeFactorFrac$ is computed as shown below
\[
\sizeFactorFrac=\frac{\provSize{p}}{\provSize{\sop{p}}},
\]
where $\provSize{p}$ is the size of a factorized polynomial for a query counted as the number of variable occurrences and $\sop{p}$ is the same measure for the corresponding unfactorized sum-of-products representation of the polynomial. We allow shared subexpressions (circuits).} Smaller ratios mean more compression. For the two DISTINCT settings, ratios are about $1/(200\paramSF)$ and $1/(20\paramSF)$; for preaggregation the ratio is about $1/10$.

\iftechreport{Note that for factorized provenance polynomials, we consider DAGs (circuits) rather than expression trees, i.e., identical sub-expressions do not have to be repeated.
Query $\qJoinDist$ produces a flat SOP polynomial, whereas $\qDistJoin$ pushes duplicate elimination below the join to produce a
factorized polynomial of the form $\delta(\delta(\sum_i r_i)\semimul\delta(\sum_j s_j))$ where $\sum_i r_i$ is from the left input of the join and $\sum_j s_j$ is from the right input. We consider two variants with different number of distinct values by using different attributes to project on, yielding
 $\sizeFactorFrac \approx \frac{1}{200 \cdot \paramSF}$ and $\sizeFactorFrac=\frac{1}{20 \cdot \paramSF}$ for \qDistJoin.
We also consider factorization with aggregation using queries $\qJoinAgg$ and $\qAggJoin$. $\qAggJoin$ with $\sizeFactorFrac=\sim\frac{1}{10}$ pre-aggregates the left input before the join, yielding a factorization structure  of $\delta (\sum_j \delta(\sum r_i) \semimul s_j)$.}  
%

\subsection{Query-centric Workloads}

These workloads evaluate how the structure of SQL queries \revm{and the language features they utilize} affect the performance of provenance capture (\costCap) and storage overhead (\sizeStorage). \iftechreport{Unlike the use-case-driven workloads, they focus solely on  provenance capture rather than downstream provenance consumption. As for provenance-centric workloads, for two-phase systems we report total execution time and the cost of the first phase.}

%
\task{TPC-H}{tpch} measures provenance capture for all 22 queries of the TPC-H benchmark for scale factor equal to \paramSF.
We include TPC-H because it is a widely used decision-support benchmark containing diverse SQL constructs, including complex joins, aggregations, and nested subqueries.


\noindent\task{Sub-Q}{subQ} evaluates provenance capture for queries containing
\lstinline!WHERE! subqueries. \revm{It is required for systems to  record provenance for tables accessed inside a nested subquery as otherwise the provenance may not even be sufficient for reproducing results.}
\iftechreport{Different systems adopt different strategies for handling subqueries. For example, \gls{gprom} rewrites them into lateral joins, whereas \gls{muller} does not capture  provenance
for tables appearing exclusively inside  \lstinline!WHERE! subqueries.} 
We use
query template $\qWSUB$, a group-by aggregation with  \lstinline!EXISTS! subqueries in the \lstinline!WHERE! clause (\iffullversion{see ~\Cref{sec:appd-templ-subq}}
  \ifnotfullversion{see ~\cite{techreport}}),
and vary the number of
subqueries from one to three. \iftechreport{The capability to factorize provenance is critical here, as the size of unfactorized provenance representations as used by \gls{gprom} grows exponentially in the number of nested subqueries.}
\task{Additional SQL language features}{sqlfeatures} covers
  additional SQL language features such as argmin,
window functions, recursive queries, and set operations. This task is described in \withlongversion{\cite{techreport}}{\Cref{sec:appd_bench_query_specific}}.


\begin{table*}[t]
  \centering
\resizebox{1\linewidth}{!}{
\revm{\begin{tabular}{|ll|c|c|c|c|}
  \hline
  \rowcolor{WhiteSmoke}
\textbf{Task / configuration}                                                                               & \textbf{Required output and provenance model}                     & \textbf{GProM}                                          & \textbf{SQLProv}                                    & \textbf{ProvSQL}                                                & \textbf{SmokedDuck}                                     \\
\hline
\taskref{backward-debug}: Backward debugging                                                                & All input rows for selected outputs (\textit{lineage})       & \syscan                                                 & \syscan                                             & \syscan                                                         & \syscan                                                 \\
\taskref{forward-debug-rows}: Forward debugging                                                             & All outputs depending on erroneous inputs (\textit{lineage}) & \syscan                                                 & \syscan                                             & \syscan                                                         & \syscan                                                 \\
\taskref{reproducibility}: Reproducibility                                                                  & Sufficient input rows (\textit{witness})                     & \syscan                                                 & \syscan                                             & \syscan                                                         & \syscan                                                 \\
\taskref{what-if-ana}: What-if deletion                                                                     & Output membership after deletions (\textit{polynomials})     & \syscan                                                 & \sysmissprov                                        & \syscan                                                         & \syscan                                                 \\
  \hline
\taskref{per-result-provenance}: Per-result size (agg./dist.)                                               & \textit{lineage}                                             & \syscan                                                 & \syscan                                             & \syscan                                                         & \syscan                                  \\
\taskref{totalprovsize}: Total size                                                                         & \textit{lineage}                                             & \syscan                                                 & \syscan                                             & \syscan                                                         & \syscan                                                 \\
\taskref{inter-prov-size}: Intermediate size / top-k                                                        & \textit{lineage}                                             & \syscan                                                 & \syscan                                             & \sysmisssql                                                     & \syscan                                                 \\
  \taskref{prov-poly-T}: Polynomial construction                                                            & \textit{polynomials}                                         & \syscan                                                 & \sysmissprov                                        & \syscan                                                         & \syscan                                                 \\
  \taskref{factorize}: Factorization (agg./dist.)                                                           & \textit{lineage}                                             & \syscan                                                 & \syscan                                             & \syscan                                                         & \syscan / \sysincorrect                                 \\
\hline
  \taskref{tpch}: TPC-H                                                                                     & \textit{lineage} (incl. tracing into nested subqueries)      & \syscan                                                 & \syscan / \sysincorrect                             & \syscan / \sysmisssql                                           & \syscan                                                 \\
\taskref{subQ}: Nested subqueries                                                                           & \textit{lineage} (incl. tracing into nested subqueries)      & \syscan                                                 & \sysincorrect                                       & \sysmisssql                                                     & \syscan                                                 \\
  \taskref{sqlfeatures} \ifnottechreport{\cite{techreport}}: Multi-agg / argmin / recurs. / wind. / set op. & \textit{lineage}                                             & \syscan / \syscan / \sysmisssql / \sysmisssql / \syscan & \syscan / \syscan / \syscan / \syscan / \sysmisssql & \sysmisssql / \sysmisssql / \sysmisssql / \sysmisssql / \syscan & \syscan / \syscan / \sysmisssql / \sysmisssql / \syscan \\
  \hline
\end{tabular}}
}
\caption{\revm{Task output and provenance model requirements and compliance of the evaluated systems.}}
\label{tbl:systems_supports_for_microbench}
\end{table*}

\section{\revm{Benchmark Compliance}}
\label{sec:benchmark-support}

\revm{\Cref{tbl:systems_supports_for_microbench} shows for each system under consideration for which \gls{pbench} tasks it can generate compliant outputs. When a system is not compliant, we indicate the cause of the failure. \sysmissprov: the system does not support the required provenance model; \sysmisssql: the query structure / SQL feature is unsupported; \sysincorrect: the system produces incomplete provenance. Running out of resources (time / memory / disk space) in the experimental evaluation is machine dependent and is not considered non-compliance. The listed provenance model is the least expressive model required for the task. Systems are allowed to use more expressive models as long as the required type of output is produced.
  Correctness of generated provenance is validated by (i) evaluating the query over the captured provenance to test that it produces the correct result and by comparing provenance across systems to detect potential non-compliance. Each detected compliance failure was then manually verified. \gls{gprom} does not support provenance tracking for recursive queries and window functions. \gls{muller} does not support provenance polynomials, misses provenance dependencies in nested subqueries, and does not support capture for set operations. \gls{provsql} does not support capture for order-based operations (top-k), nested subqueries, window functions, recursive queries, and joins or additional operations on top of an aggregation result. \gls{smokedduck} produces incomplete provenance for queries with \lstinline!DISTINCT! over joins and does not support capture for window functions and recursive queries.}


\newcommand{\tpchtimeout}{\textcolor{red}{TO}\xspace}
\newcommand{\tpchoutofmem}{\textcolor{red}{OM}\xspace}
\newcommand{\tpcherror}{\textcolor{red}{Err.}\xspace}

\section{Experimental Evaluation}
\label{sec:exp}

We use \gls{pbench} $\paramSF = 1$ \revc{and $\paramSF = 10$} to compare four representative relational provenance systems:
\gls{smokedduck}~\cite{MohammedSK023}, \gls{provsql}~\cite{SenellartJMR18}, \gls{muller}~\cite{MD18a}, and \gls{gprom}~\cite{AF18}.
Among these, \gls{provsql}, \gls{muller}, and \gls{gprom} run on \gls{postgres}, while  \gls{gprom} and \gls{smokedduck} support \gls{duckdb}. The evaluated systems differ substantially in their provenance models, capture strategies, and provenance representations, allowing us to study the trade-offs exposed by \gls{pbench}.
For systems that split capture into two phases, namely \gls{muller} and \gls{smokedduck}, we report the cost of the first phase (\costCapOne) and the cost of reconstructing provenance in the second phase (\costCapTwo). Unless stated otherwise, blue percentages above bars in plots indicate the fraction of total capture time spent in phase one. For tasks that require returning full  rows, systems that represent provenance as row ids must additionally join these identifiers with the base tables or query results to retrieve attribute values; \gls{gprom} can avoid this step by directly producing provenance as relational data.
All experiments
were run on a machine with an Apple M2 Max CPU (12 cores) with 64GB of RAM, running macOS with Darwin
Kernel 23.6.0. We use \gls{postgres} 16.3 and \gls{duckdb} 1.0.0. We use \gls{duckdb} 1.0.0 because this is the version on which  \gls{smokedduck} is based. For evaluation on \gls{postgres}, we use its default parallel settings and configure \gls{duckdb} to use a single thread for our experiment as \gls{smokedduck} does not support parallel execution.
\revc{Due to the fact that only one system (\gls{gprom}) supports both \gls{postgres} and \gls{duckdb} and that these two systems differ in many aspects beyond their storage model, comparing results across these databases is potentially problematic. For a meaningful comparison between \gls{gprom} and \gls{smokedduck} we did evaluate both systems on \gls{duckdb} 1.0.0 supported by \gls{smokedduck} and without parallel execution. However, note that \gls{gprom} does support parallel execution and performs better on newer \gls{duckdb} versions that feature a more powerful optimizer. Thus, its runtime should be treated as a lower bound.}
Experiments are repeated at least 10 times. We report median runtimes. For most experiments ($97\%$) the relative variance (median-based) is below $1\%$ ($98.5\%$ below $5\%$, and $99.8\%$ below $10\%$). ProvSQL exhibited higher variance than the other systems, but even for the highest variance this did not impact the outcome because of the large runtime difference between systems.

\subsection{Preparing the Database For Capture}
\label{sec:exp_pre}

\begin{table}[t]
{\footnotesize
  \begin{tabular}{|>{\columncolor{WhiteSmoke}}c|>{\columncolor{WhiteSmoke}}c|rr|rr|}
			\hline
			                            &                          & \multicolumn{2}{c|}{\cellcolor{WhiteSmoke}{\textbf{SF1}}} & \multicolumn{2}{c|}{\cellcolor{WhiteSmoke}{\textbf{\revm{SF10}}}}                                \\
			\multirow{-2}{*}{Dataset}   & \multirow{-2}{*}{System} & \cellcolor{WhiteSmoke}{Time}                              & \cellcolor{WhiteSmoke}{Storage} & \cellcolor{WhiteSmoke}{Time} & \cellcolor{WhiteSmoke}{Storage} \\
			\hline
			                            & \gls{muller}             & 39 s                                                      & 5.1 GB                          & \revm{388 s}                 & \revm{49.2 GB}                  \\
			\multirow{-2}{*}{TPCH}      & \gls{provsql}            & 37 s                                                      & 0.4 GB                          & \revm{795 s}                 & \revm{20.3 GB}                  \\
			\hline
			                            & \gls{muller}             & 105  s                                                    & 10.1 GB                         & \revm{939  s}                & \revm{85.2 GB}                  \\
			\multirow{-2}{*}{Synthetic} & \gls{provsql}            & 122 s                                                     & 2.2 GB                          & \revm{5051 s}                & \revm{49.4 GB}                  \\
			\hline
  \end{tabular}
  }
	\caption{Time and storage cost of constructing provenance related data for \gls{muller} and \gls{provsql} at SF1 \revm{and SF10}.}
	\label{tbl:time-storage-SFs}
\end{table}


We first evaluate the one-time cost of preparing the input database for
provenance capture. This step is required only by \gls{provsql} and \gls{muller}.
\gls{provsql} augments each input table with provenance tokens that map tuples to variables used in provenance polynomials.
\gls{muller} creates provenance-specific versions of each table whose values are
identifiers propagated during the second phase of provenance computation.
%
For the synthetic \gls{pbench} tables at $\paramSF = 1$, the original database
size is roughly $3.2$GB (\revm{$31.8$ GB for $\paramSF =
10$}). \Cref{tbl:time-storage-SFs} shows the runtime and storage overhead of preparing tables for provenance capture
for the synthetic and \benchTPCH datasets at $\paramSF = 1$ \revm{and $\paramSF=10$.}
\PLDel{
\gls{provsql} requires about $122$ seconds to add provenance-token
columns to all relations in the database, increasing storage by approximately $\sim 2.2$GB (\gls{provsql} takes seconds to build provenance related data, increasing database by approximately  GB). 
\gls{muller} requires about $105$ seconds
to build its provenance-specific tables, increasing the database size to approximately $13.3$GB (For $\paramSF$ = 10, \gls{muller} requires 939 seconds to build provenance-related tables, increasing database size to $\sim$ 117 GB).
On \benchTPCH with scale factor 1, \gls{provsql} requires about $37$ seconds and adds $0.4$GB of storage, whereas \gls{muller} requires about
$39$ seconds and increases storage from $2.27$GB to $7.33$GB.
}{now using table}
Systems that have to  modify the input database to support provenance introduce substantial one-time preparation and storage overhead.

\begin{figure*}[tp]
\centering
  \begin{minipage}{1.0\linewidth}
    \centering
    \begin{subfigure}{0.7\linewidth}
      \centering
      \includegraphics[width=0.8\linewidth]{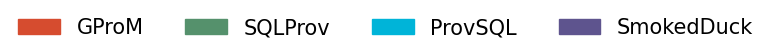}
    \end{subfigure}
  \end{minipage}
  \begin{minipage}{1.0\linewidth}
    \begin{subfigure}{0.49\linewidth}
      \includegraphics[width=\linewidth]{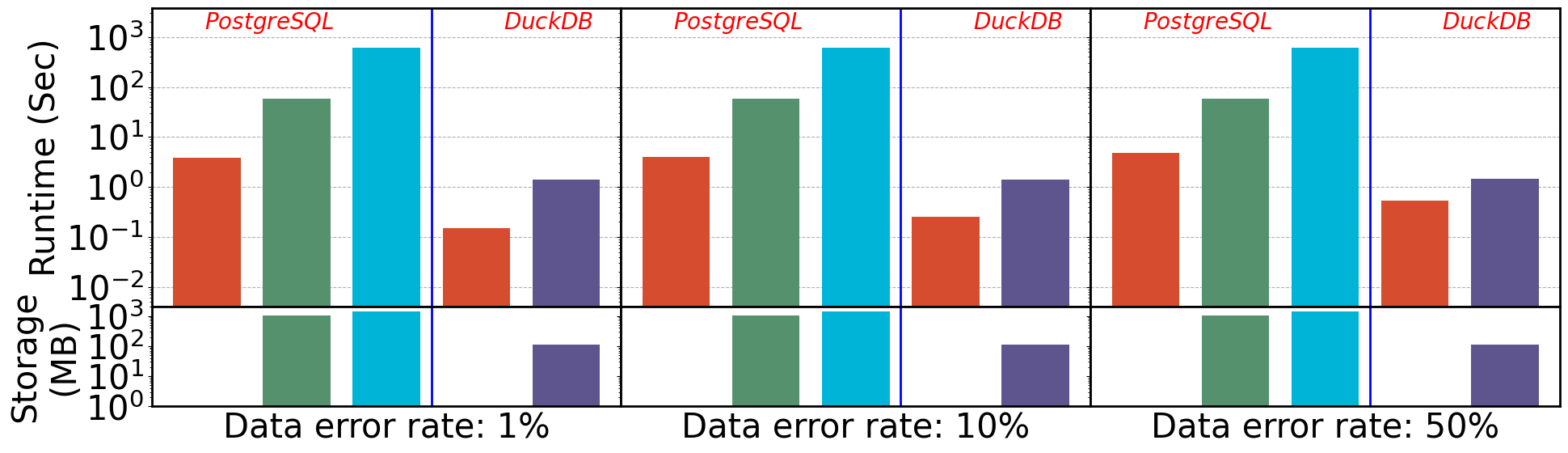}
      \vspace{-6mm}
      \caption{\taskname{backward-debug} - end-to-end $\costEtoE$ - varying \paramResultFrac (SF1)}
      \label{fig:provBackDebug}
    \end{subfigure}
    \begin{subfigure}{0.49\linewidth}
      \includegraphics[width=\linewidth]{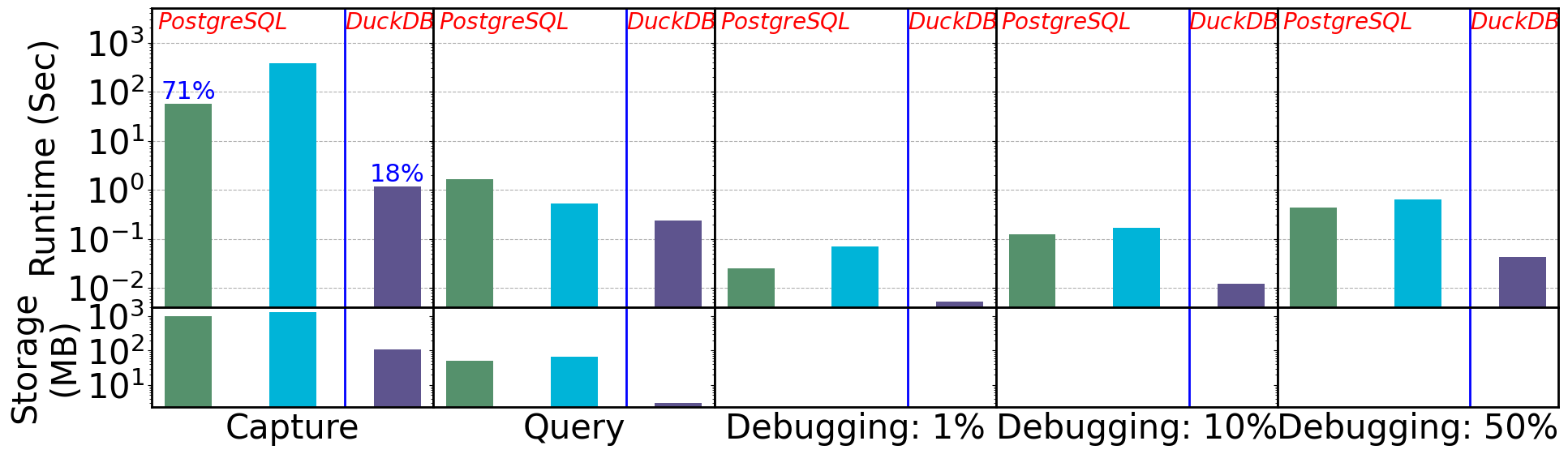}
      \vspace{-6mm}
      \caption{\taskname{backward-debug} - breakdown: \costCap, \costQueryProv, \costTask (SF1)}
      \label{fig:provBackDebugBreakdowns}
    \end{subfigure}
  \end{minipage}
  \begin{minipage}{1.0\linewidth}
    \begin{subfigure}{0.49\linewidth}
      \includegraphics[width=\linewidth]{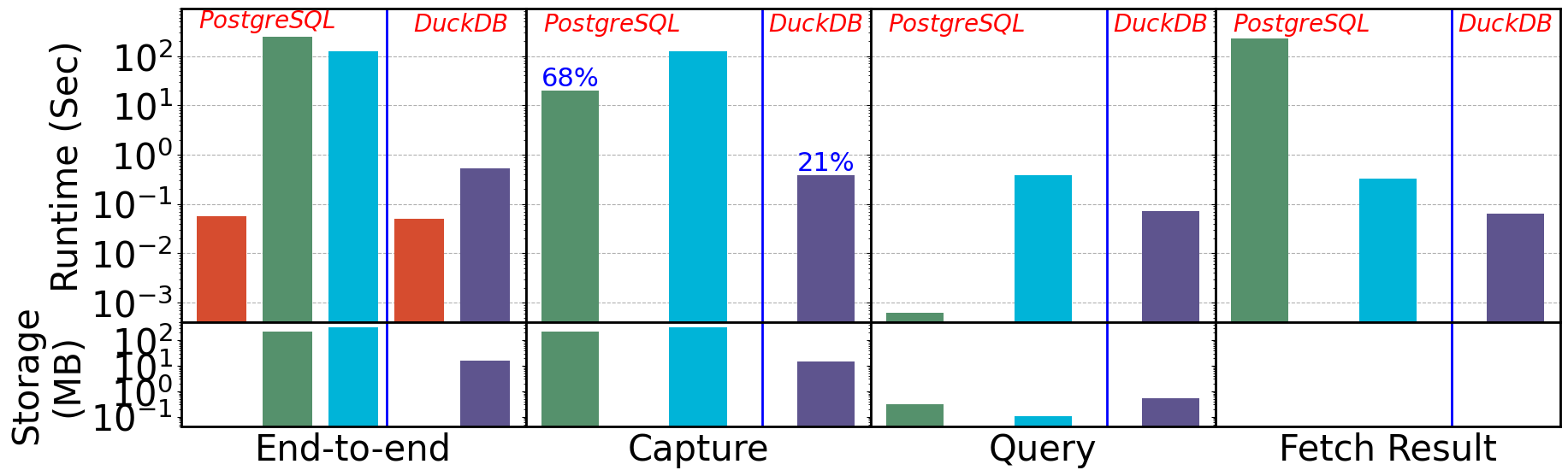}
      \vspace{-6mm}
      \caption{\taskname{forward-debug-rows} - Aggregation - \paramInputFrac $5\%$ (SF1)}
      \label{fig:provForwardDebugQueryResAgg}
    \end{subfigure}
    \begin{subfigure}{0.49\linewidth}
      \includegraphics[width=\linewidth]{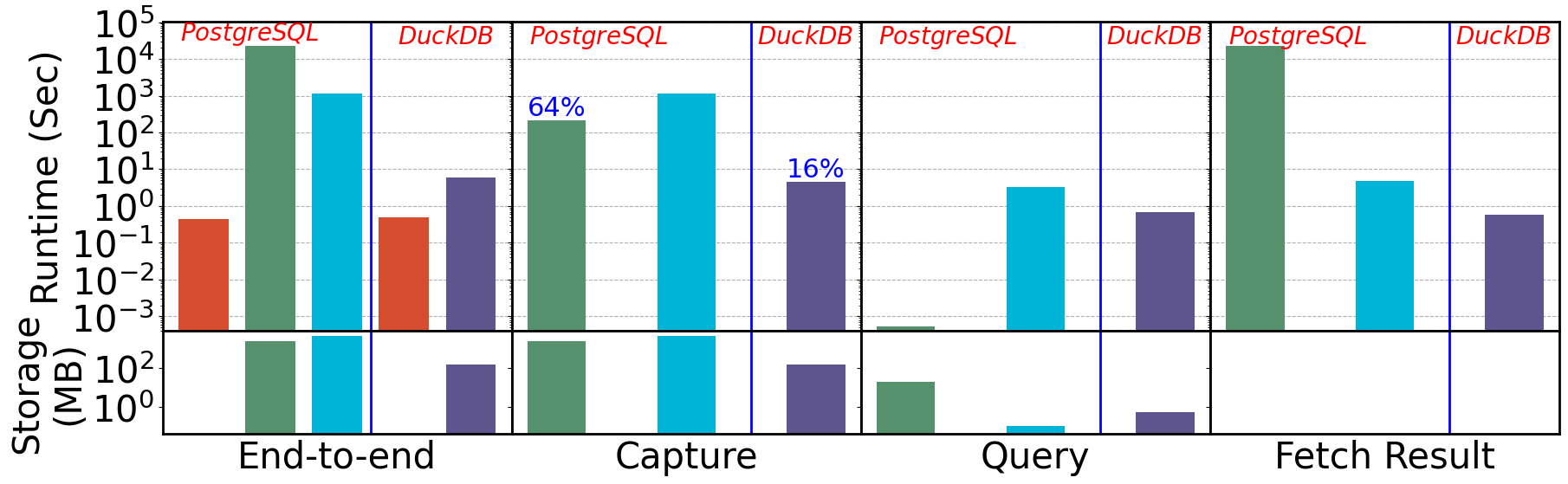}
      \vspace{-6mm}
      \caption{\taskname{forward-debug-rows} - Aggregation - \paramInputFrac $5\%$ (SF10)}
      \label{fig:provForwardDebugQueryResAgg-SF10}
    \end{subfigure}
    \end{minipage}
    \begin{minipage}{1.0\linewidth}
    \begin{subfigure}{0.49\linewidth}
      \includegraphics[width=\linewidth]{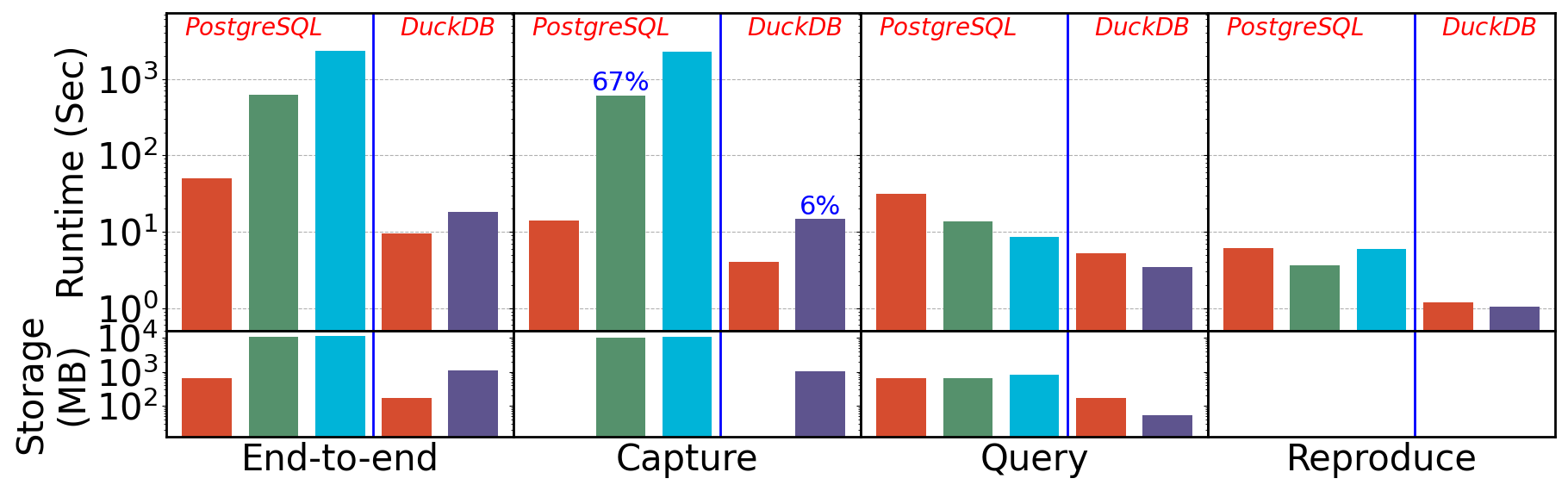}
      \vspace{-6mm}
      \caption{\taskname{reproducibility} - Full lineage (SF1)}
      \label{fig:lineageAndReproduce}
    \end{subfigure}
    \begin{subfigure}{0.49\linewidth}
      \includegraphics[width=\linewidth]{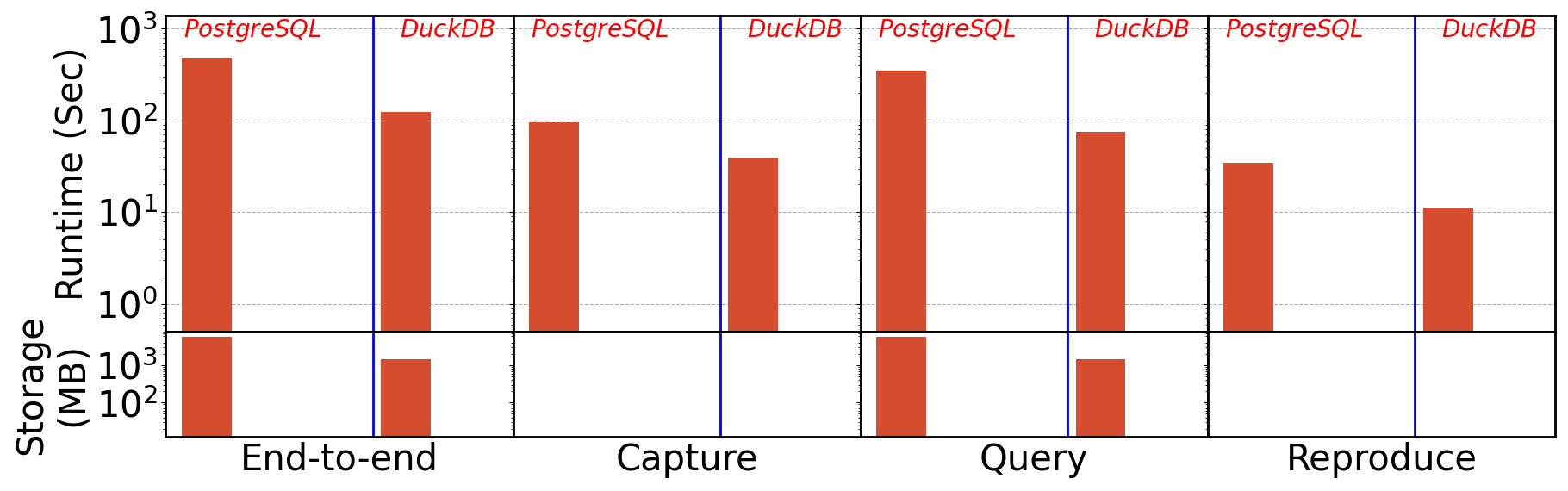}
      \vspace{-6mm}
      \caption{\taskname{reproducibility} - Full lineage (SF10)}
      \label{fig:lineageAndReproduce-SF10}
    \end{subfigure}

  \end{minipage}
    \begin{minipage}{1.0\linewidth}

    \begin{subfigure}{0.49\linewidth}
      \includegraphics[width=\linewidth]{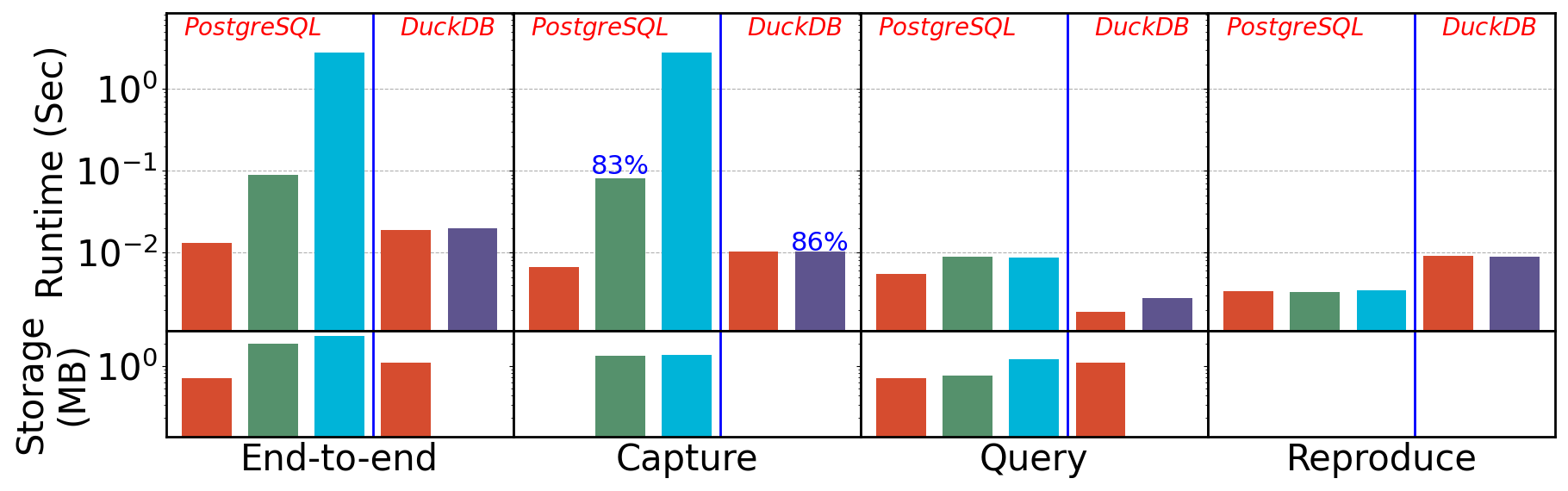}
      \vspace{-6mm}
      \caption{\taskname{reproducibility} - \sizeWitnessFullFrac 0.01\% (SF1)}
      \label{fig:minWitAndReproduce}
    \end{subfigure}
    \begin{subfigure}{0.49\linewidth}
      \includegraphics[width=\linewidth]{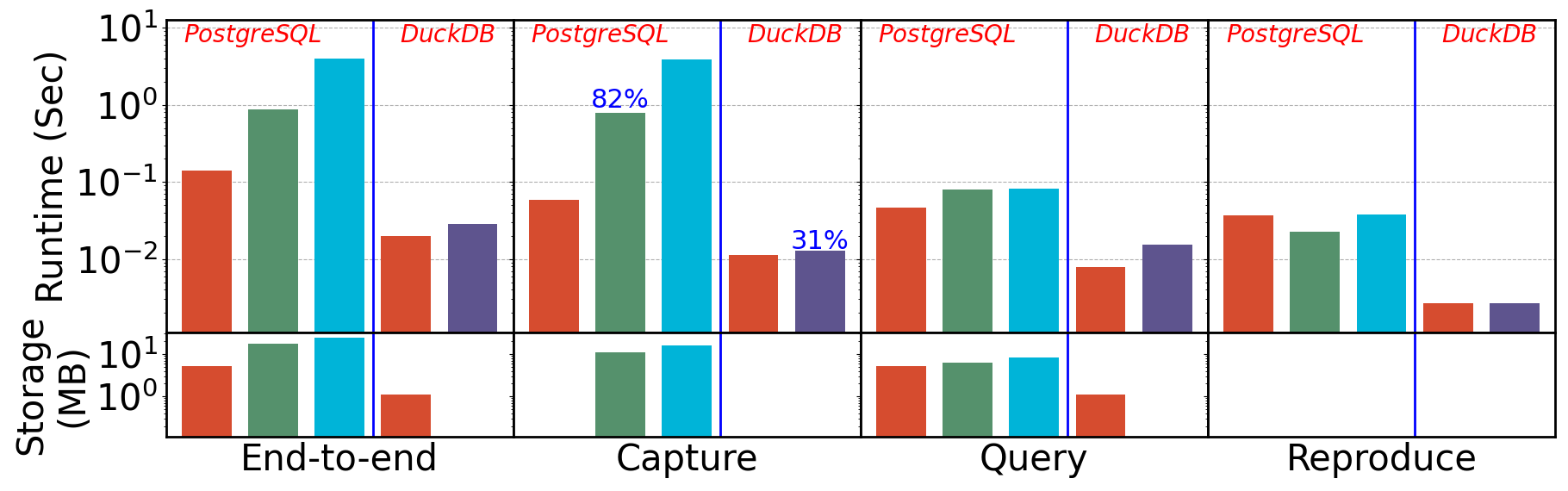}
      \vspace{-6mm}
      \caption{\taskname{reproducibility} - \sizeWitnessFullFrac 0.01\% (SF10)}
      \label{fig:minWitAndReproduce-SF10}
    \end{subfigure}
   \end{minipage}
  \begin{minipage}{1.0\linewidth}
    \begin{subfigure}{0.49\linewidth}
      \includegraphics[width=\linewidth]{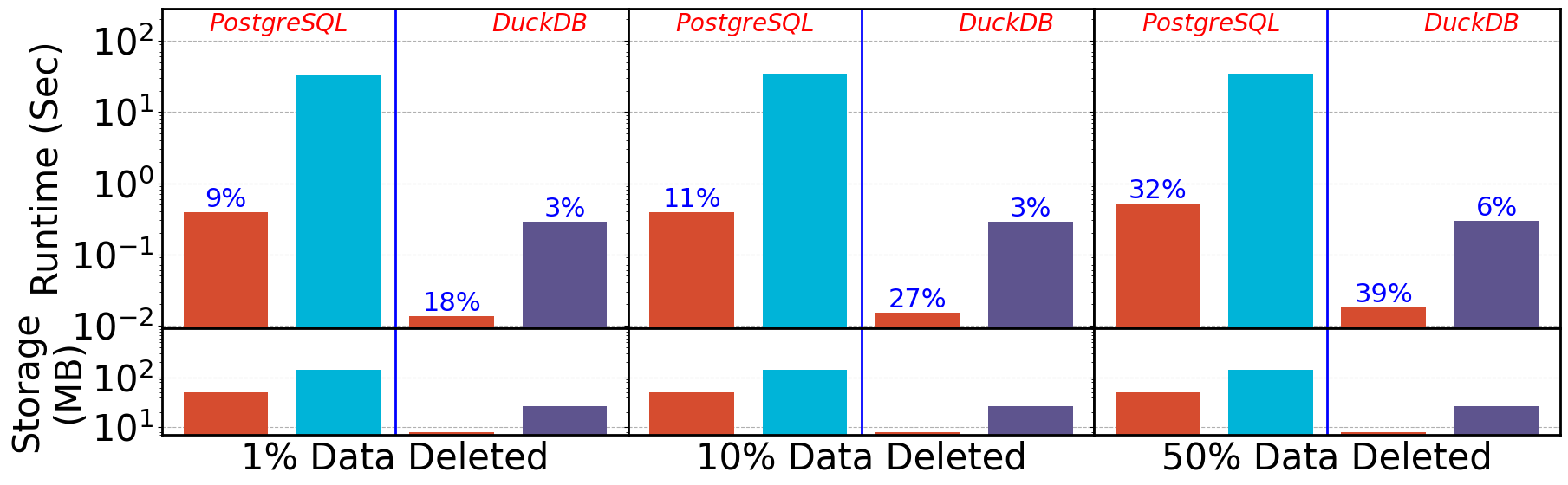}
      \vspace{-6mm}
      \caption{\taskname{what-if-ana} - \qWhat - Varying $\qparam{r}$ (SF1)}
      \label{fig:whatif}
    \end{subfigure}
    \begin{subfigure}{0.49\linewidth}
      \includegraphics[width=\linewidth]{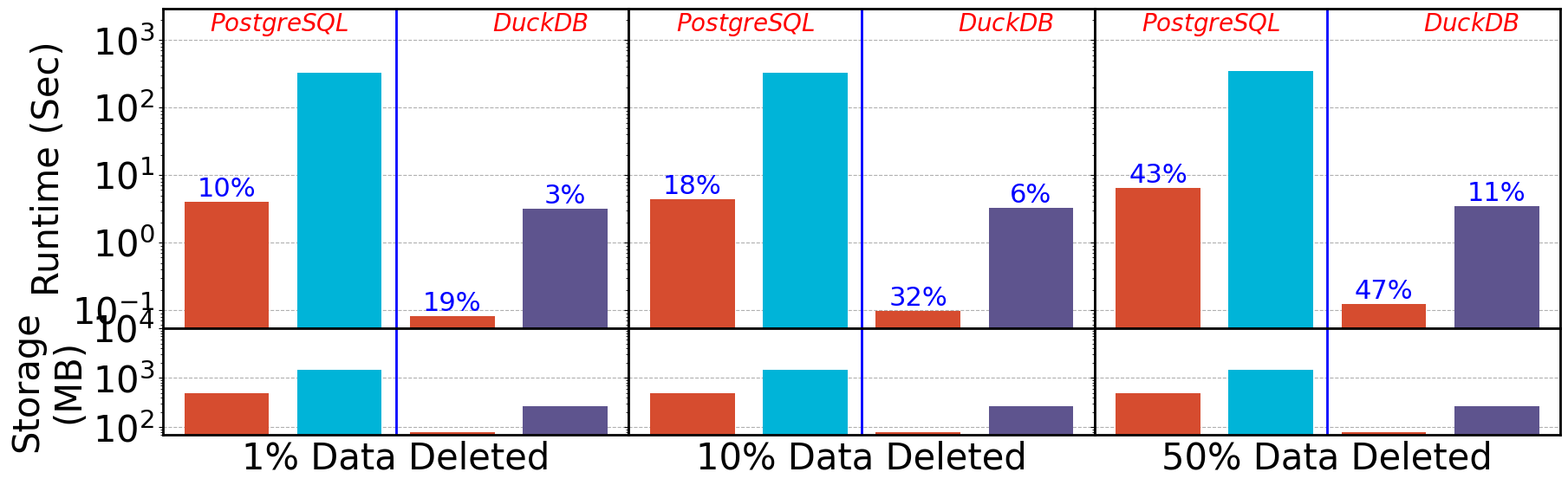}
      \vspace{-6mm}
      \caption{\taskname{what-if-ana} - \qWhat - Varying $\qparam{r}$ (SF10)}
      \label{fig:what-SF10}
    \end{subfigure}
  \end{minipage}
  \label{fig:use-case-tasks}
  \vspace{-4mm}
  \caption{Experimental Evaluation for Use-case Specific Tasks}
\end{figure*}



\subsection{Use-case-driven Workloads}
\label{sec:exp-use-case-specific-tasks}

\revdel{We first evaluate workloads that require provenance to be consumed by downstream tasks. These experiments highlight that provenance-capture cost alone does not determine end-to-end performance: representation choices and the ability to push task-specific constraints into provenance capture can substantially affect runtime.}

\parttitle{\taskname{backward-debug}}
\Cref{fig:provBackDebug} reports end-to-end runtime for backward debugging, where provenance is retrieved for a fraction \paramResultFrac of query results. 
\gls{gprom} is the only evaluated system that can both restrict provenance capture to selected output tuples and directly return provenance as relational rows\footnote{Some versions of \gls{smokedduck} do support backtracking provenance in the second phase of capture for individual result rows, but there are limitations in the current implementation, see \withlongversion{\cite{techreport}}{\Cref{sec:prov-syst-setup}}.}. As a result, its runtime scales with \paramResultFrac. In contrast, the other systems first capture provenance for all results and then retrieve the relevant input rows using row identifiers. 
The breakdown in \Cref{fig:provBackDebugBreakdowns} shows that capture time dominates \revm{their runtime.} While \gls{smokedduck} has the lowest first-phase capture time, the cost of reconstructing provenance in the second phase outweighs this advantage. 


\parttitle{\taskname{forward-debug-rows}}
\Cref{fig:provForwardDebugQueryResAgg} \iffullversion{and ~\Cref{fig:provForwardDebugQueryResJoin} show}
\ifnotfullversion{shows} the cost of identifying result tuples affected by erroneous input rows ($\paramInputFrac=5\%$) for aggregation \iftechreport{and join queries} (SF1 and SF10).    
\iftechreport{For the aggregation query (\Cref{fig:provForwardDebugQueryResAgg}),}
  \gls{muller} has lower capture cost than \gls{provsql}, but higher end-to-end runtime because affected rows must be identified by scanning provenance arrays for erroneous tuple identifiers. \revm{This is also why the performance gap between \gls{provsql} and \gls{muller} widens for SF10.}
  Furthermore, this shows that efficient capture is not sufficient if the resulting representation is expensive to query for downstream tasks.

\begin{table}[t]
	\centering
	\begingroup
	\setlength{\tabcolsep}{1pt}
	\renewcommand{\arraystretch}{1.05}
    \revm{
	\small
	\resizebox{\linewidth}{!}{
		\begin{tabular}{|>{\columncolor{WhiteSmoke}}c|rrr|rrr|}
			\hline
			                 & \multicolumn{3}{c|}{\cellcolor{WhiteSmoke}{\textbf{SF1}}} & \multicolumn{3}{c|}{\cellcolor{WhiteSmoke}{\textbf{SF10}}}                                                                                        \\
			                 & \cellcolor{WhiteSmoke}{0.01\%}                            & \cellcolor{WhiteSmoke}{1\%} & \cellcolor{WhiteSmoke}{20\%} & \cellcolor{WhiteSmoke}{0.01\%} & \cellcolor{WhiteSmoke}{1\%} & \cellcolor{WhiteSmoke}{20\%} \\
			\gls{gprom}      & 4.23 (0.06)                                               & 4.29 (6.00)                 & 4.90 (115)                   & 154 (0.6)               & 155 (58)             & 161 (1146)            \\
			\gls{smokedduck} & 0.21 (0.25)                                               & 0.22 (0.75)                 & 0.26 (11 )                   & 2.44 (0.25)             & 2.59 (6.25)          & 2.69 (119)            \\
			\gls{muller}     & 4.26 (0.67)                                               & 4.66 (38.0)                 & 11.14 (749)                  & 154 (4.7)               & 158 (377)            & 221 (7475)            \\
			\gls{provsql}    & 4.26 (0.24)                                               & 4.59 (17.0)                 & 9.05 (334)                   & 154 (1.7)               & 156 (167)            & 192 (3338)            \\
			\hline
		\end{tabular}
	}}
	\endgroup
	\caption{\revm{Cost of constructing different sizes of witnesses at SF1 and SF10. We report execution time in seconds, followed by storage consumption in MB (in parentheses).}}
	\label{tbl:time-storage-reducedlineage}
\end{table}

\parttitle{\taskname{reproducibility}}
\Cref{fig:lineageAndReproduce,fig:minWitAndReproduce,fig:lineageAndReproduce-SF10,fig:minWitAndReproduce-SF10} compare reproducibility using lineage (\revm{overkill}) and using a single witness at $\paramSF = 1$ \revm{and $\paramSF = 10$.} \revm{For SF10  (full lineage) all systems but \gls{gprom} time out.} 
\revm{Since none of the evaluated systems can directly compute a single witness, for these systems using a witness is a trade-off: we have to capture lineage (provenance polynomials for \gls{provsql}) and extracting a witness from the lineage. Then this witness is used when reproducing querying results, lowering the cost of this step.}
\revm{\Cref{tbl:time-storage-reducedlineage} shows the time and storage costs of constructing a witness representing $0.01\%, 1\%$ and $20\%$ of the full lineage. 
  Nonetheless, this experiment demonstrates that witness-based reproducibility can provide significant runtime and storage savings when a query has many alternative derivations. 
}

\parttitle{\revm{\taskname{what-if-ana}}} %
\revm{For this task each system is given a delta deleting some input tuples represented as a table mapping variables in the provenance polynomials of query results to their new multiplicity ($0$).
For \gls{gprom} and \gls{smokedduck}, we materialize the
results with the provenance information, and join the materialized results with
the multiplicity table to compute the query result delta. For \gls{provsql}, we
use the \textbf{sr\_boolean()} function to evaluate the polynomial expressions under a provenance mapping setting delete tuple variables to zero.}
\revm{
\Cref{fig:whatif,fig:what-SF10} shows the runtime varying the amount of deleted inputs. 
The
percentages above the bars indicate the proportion of total execution time spent
on incremental maintenance using the materialized provenance (omitted for \gls{provsql} as the system is not competitive). 
}
\revm{
\gls{provsql} has significantly higher runtime cost, with the runtime keeping
relatively stable across different deletion ratios, because regardless of the
amount of deleted provenance, the \textbf{sr\_boolean()} function always evaluates the full polynomial to decide which result tuples are affected. Thus, the cost is determined by
the size of provenance expressions rather than the proportion of deleted provenance.
For \gls{gprom} and \gls{smokedduck}, the materialization cost remains
constant, while the cost of incremental maintenance scales in the number of  deleted inputs.
}

\parttitle{Discussion}
\revm{Unsurprisingly, capturing provenance that is just expressive enough to support a use-case is beneficial, showing a limitation of all four systems in not supporting direct capture of witnesses.}
\gls{smokedduck} is highly efficient when only first-phase capture is considered, making it attractive when provenance must be collected eagerly for many queries.
However, tasks that require reconstructed provenance can shift the advantage toward single-phase systems such as \gls{gprom}.
\revm{These experiments unearth an often ignored cost: many tasks require access to full row data which is surprisingly expensive for certain provenance representations.}

\subsection{Provenance-centric Workloads}
\label{sec:exp_prov_specific}
These tasks focus exclusively on provenance capture. \revm{As usual, we show the relative time spend in the first phase for \gls{muller} and \gls{smokedduck} as percentages on top of bars.} 
As a reference, we also report the runtime of each query without provenance capture.


\begin{figure*}[ht]
\centering
  \begin{minipage}{1.0\linewidth}
    \begin{subfigure}{1.0\linewidth}
      \centering
      \includegraphics[width=0.6\linewidth]{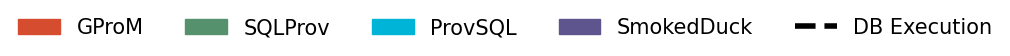}
    \end{subfigure}

    \begin{subfigure}{0.49\linewidth}
      \includegraphics[width=\linewidth]{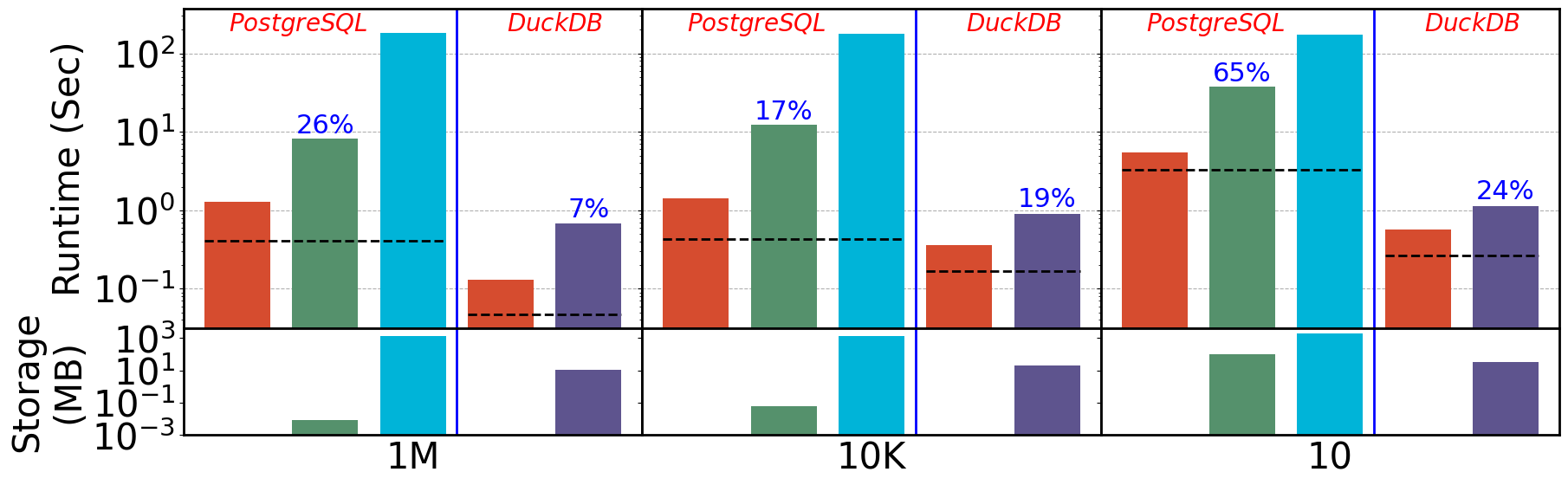}
      \vspace{-6mm}
      \caption{\taskname{per-result-provenance} - Aggregation - varying $\qparam{A_{grp}}$}
      \label{fig:fixProvVaryPerResProvSizeAgg}
    \end{subfigure}
    \begin{subfigure}{0.49\linewidth}
      \includegraphics[width=\linewidth]{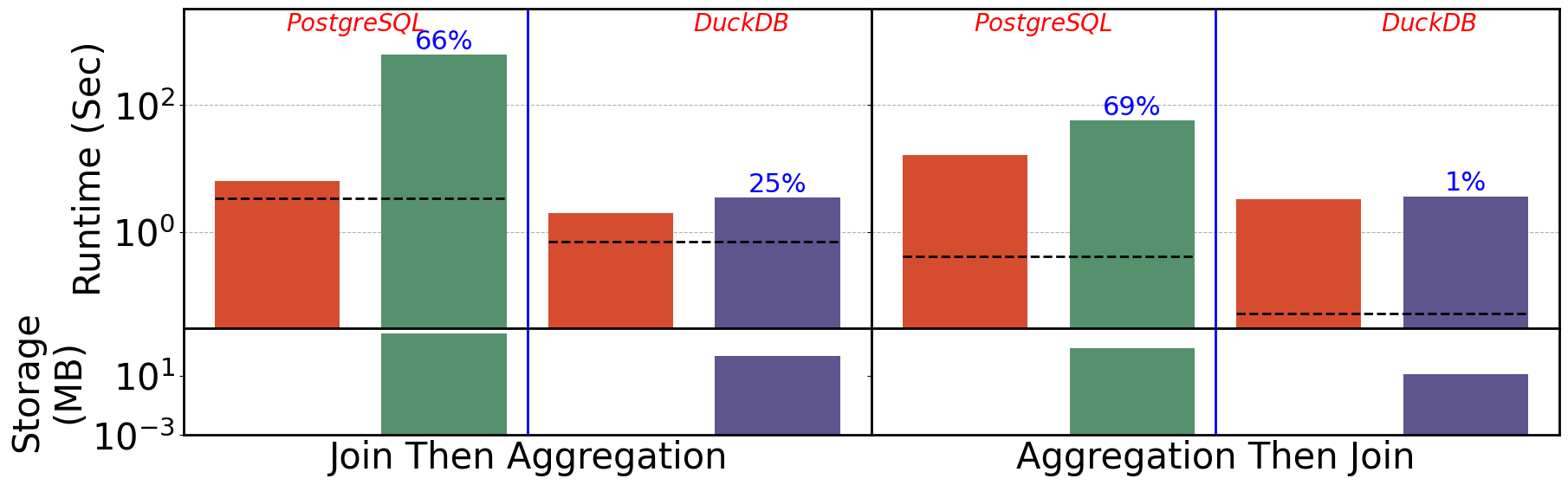}
      \vspace{-6mm}
      \caption{\taskname{factorize} - \qJoinAgg \& \qAggJoin}
      \label{fig:varyStructureFilter}
    \end{subfigure}
  \end{minipage}
  \begin{minipage}{1.0\linewidth}
    \begin{subfigure}{0.49\linewidth}
      \includegraphics[width=\linewidth]{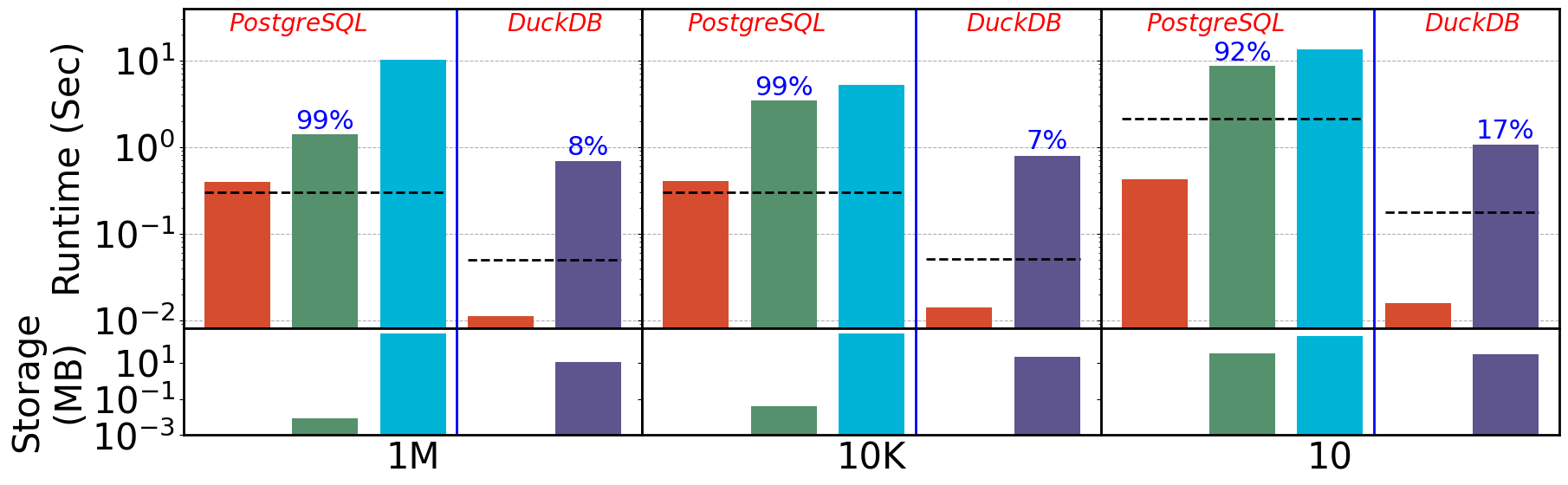}
      \vspace{-6mm}
      \caption{\taskname{per-result-provenance} - \lstinline!DISTINCT! - varying $\qparam{A_{grp}}$ (SF1)}
      \label{fig:fixProvVaryPerResProvSizeDist}
    \end{subfigure}
    \begin{subfigure}{0.49\linewidth}
      \includegraphics[width=\linewidth]{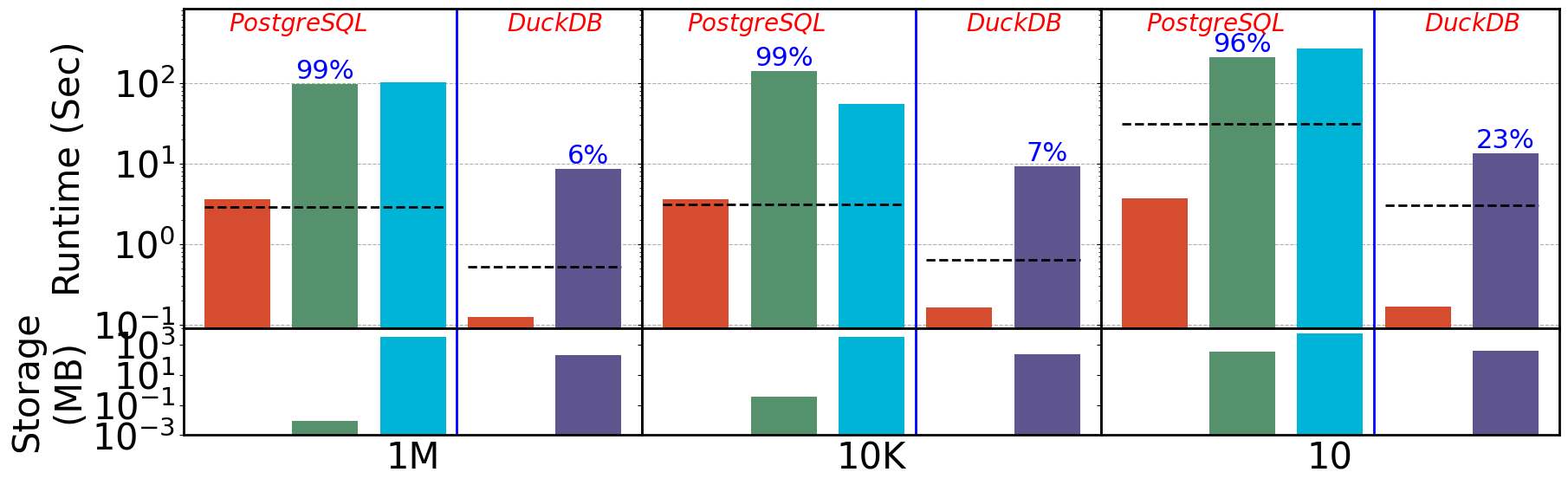}
      \vspace{-6mm}
      \caption{\taskname{per-result-provenance} - \lstinline!DISTINCT! - varying $\qparam{A_{grp}}$ (SF10)}
      \label{fig:fixProvVaryPerResProvSizeDist-SF10}
    \end{subfigure}
  \end{minipage}
  \begin{minipage}{1.0\linewidth}
    \begin{subfigure}{0.49\linewidth}
      \includegraphics[width=\linewidth]{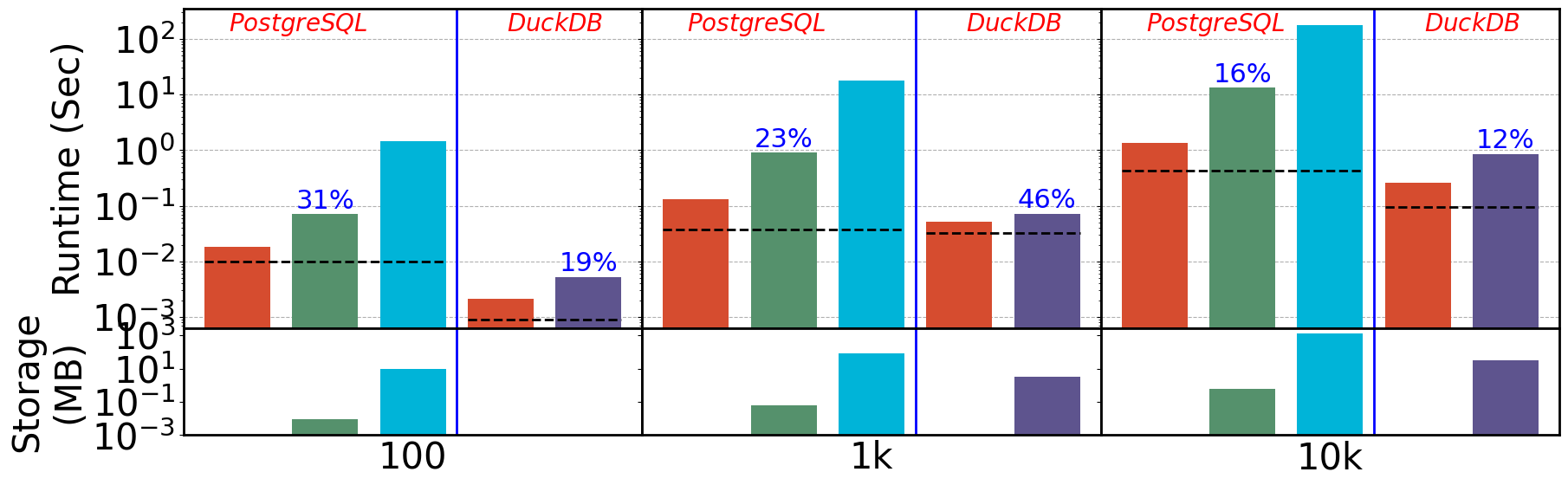}
      \vspace{-6mm}
      \caption{\taskname{totalprovsize} - vary \sizeTotProv by varying $\qparam{n}$ in $\Tgrpnum{\qparam{n}}$ (SF1)}
      \label{fig:varyGroupNumber}
    \end{subfigure}
    \begin{subfigure}{0.49\linewidth}
      \includegraphics[width=\linewidth]{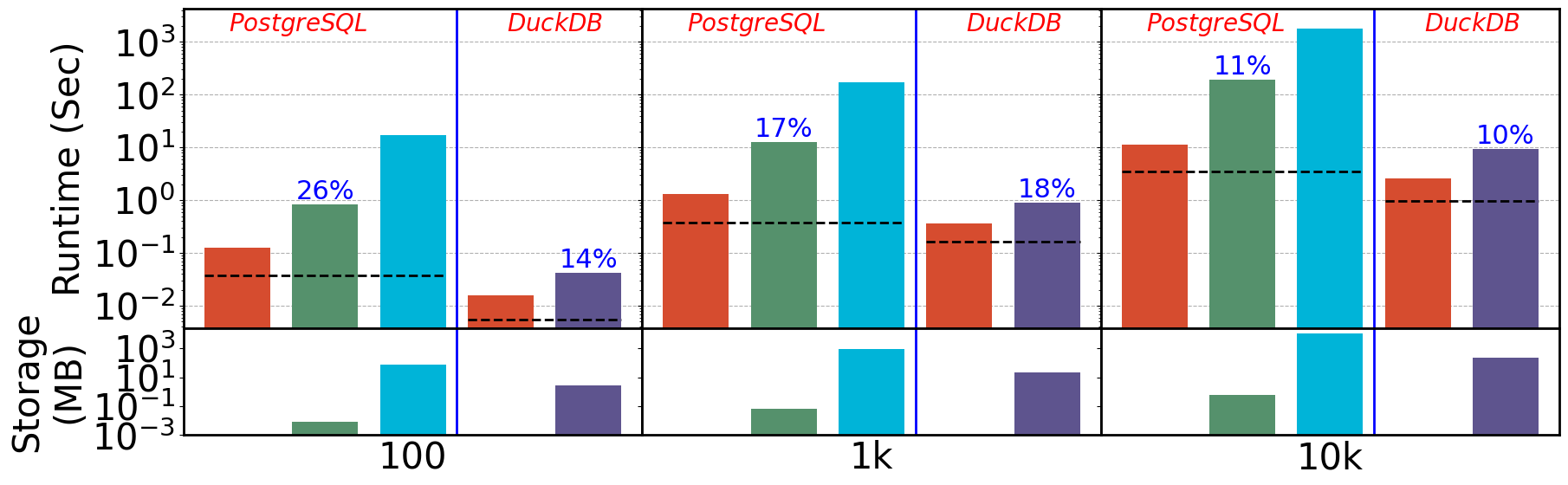}
      \vspace{-6mm}
      \caption{\taskname{totalprovsize} - vary \sizeTotProv by varying $\qparam{n}$ in $\Tgrpnum{\qparam{n}}$ (SF10)}
      \label{fig:varyGroupNumber-SF10}
    \end{subfigure}
    \end{minipage}
  \begin{minipage}{1.0\linewidth}
    \begin{subfigure}{0.49\linewidth}
      \includegraphics[width=\linewidth]{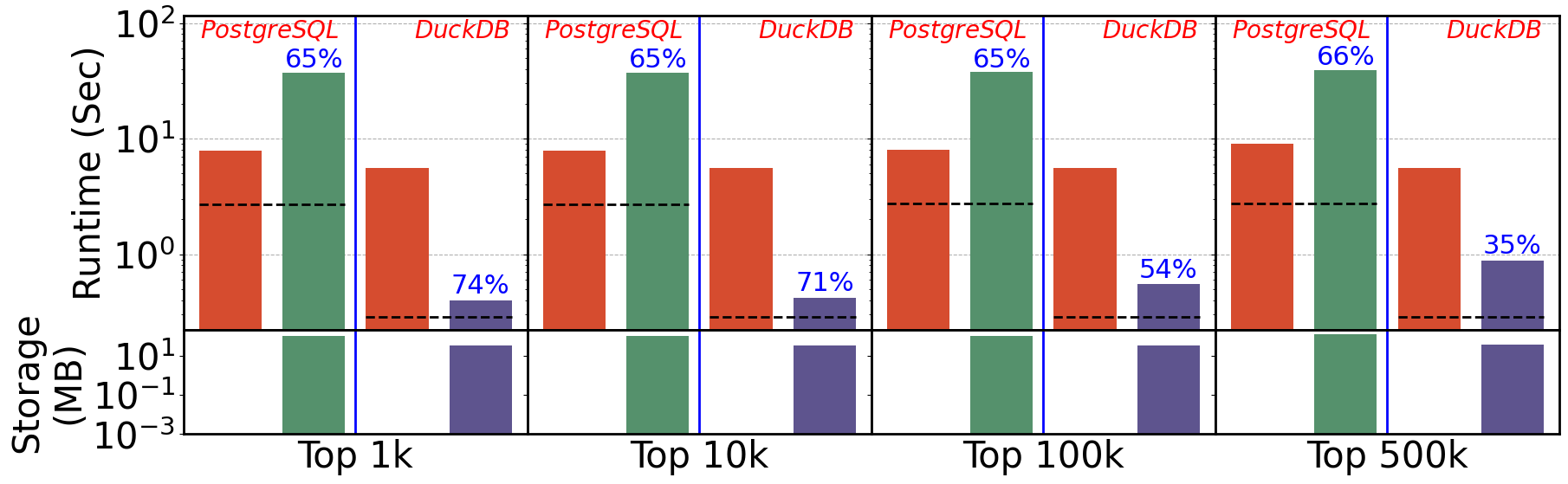}
      \vspace{-6mm}
      \caption{\taskname{inter-prov-size} - \qTopK - vary $\qparam{k}$ (SF1).}
      \label{fig:varyTopK}
    \end{subfigure}
    \begin{subfigure}{0.49\linewidth}
      \includegraphics[width=\linewidth]{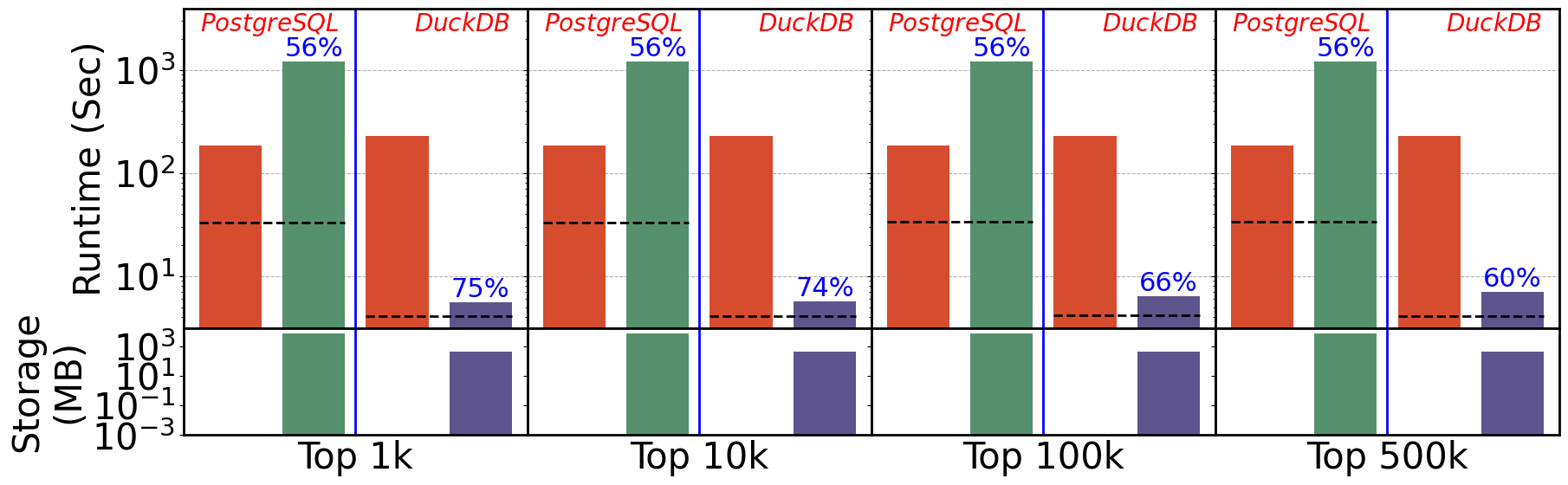}
      \vspace{-6mm}
      \caption{\taskname{inter-prov-size} - \qTopK - vary $\qparam{k}$ (SF10).}
      \label{fig:varyTopK-SF10}
    \end{subfigure}
  \end{minipage}
   \begin{minipage}{1.0\linewidth}
    \begin{subfigure}{0.49\linewidth}
      \includegraphics[width=\linewidth]{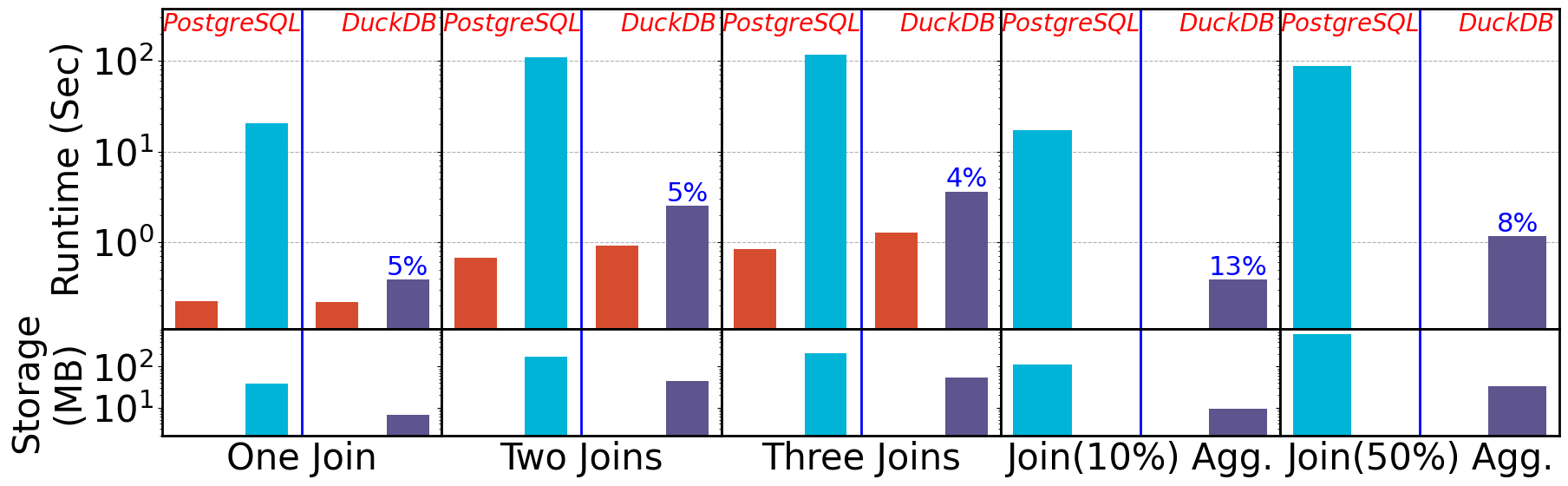}
      \vspace{-6mm}
      \caption{\taskname{prov-poly-T} - \qPPJn{n} and \qPPJA (SF1)}
      \label{fig:provPoly}
    \end{subfigure}
    \begin{subfigure}{0.49\linewidth}
      \includegraphics[width=\linewidth]{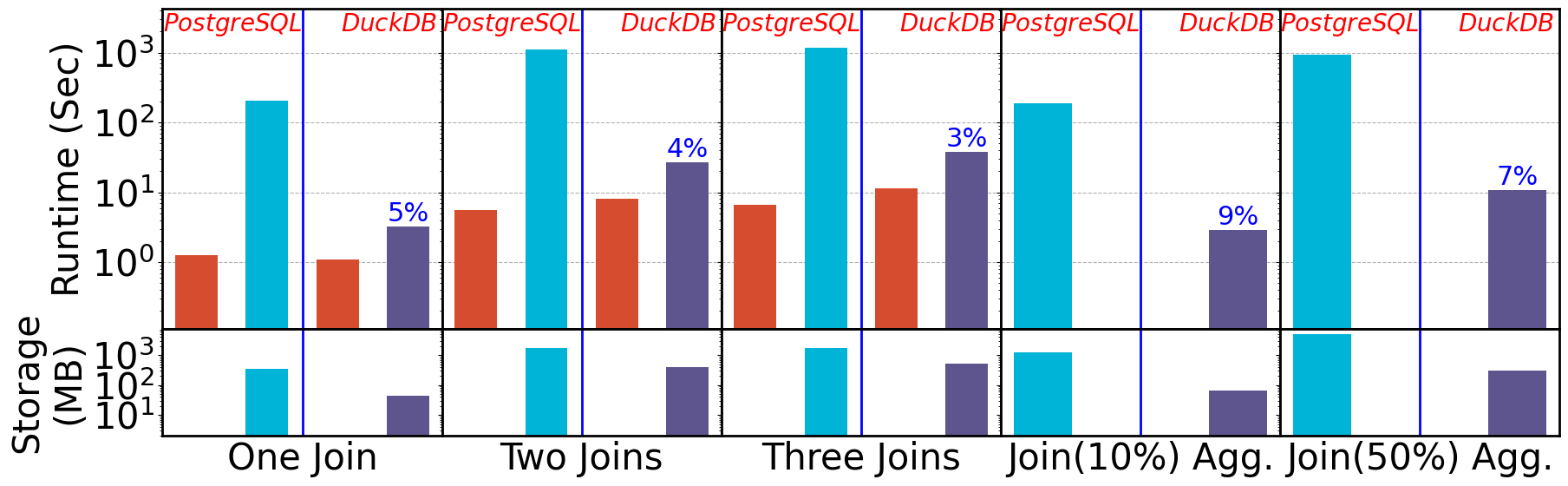}
      \vspace{-6mm}
      \caption{\taskname{prov-poly-T} - \qPPJn{n} and \qPPJA (SF10)}
      \label{fig:provPoly-SF10}
    \end{subfigure}
  \end{minipage}
  \begin{minipage}{1.0\linewidth}
    \begin{subfigure}{0.49\linewidth}
      \includegraphics[width=\linewidth]{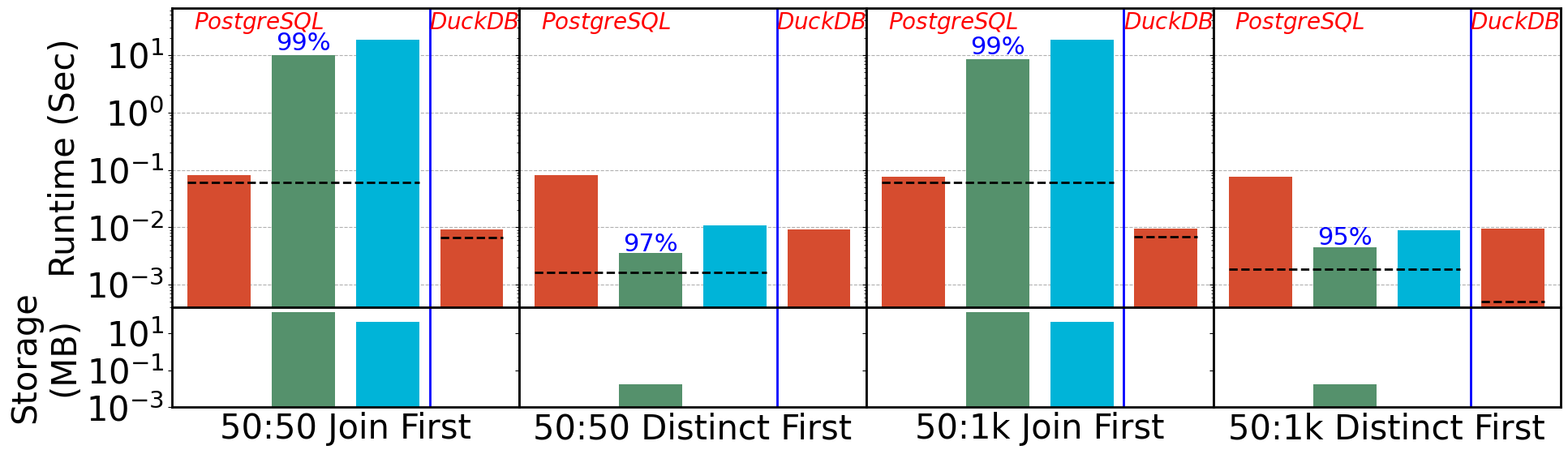}
      \vspace{-6mm}
      \caption{\taskname{factorize} - \qJoinDist \& \qDistJoin (SF1)}
      \label{fig:varyStructureDist}
    \end{subfigure}
    \begin{subfigure}{0.49\linewidth}
      \includegraphics[width=\linewidth]{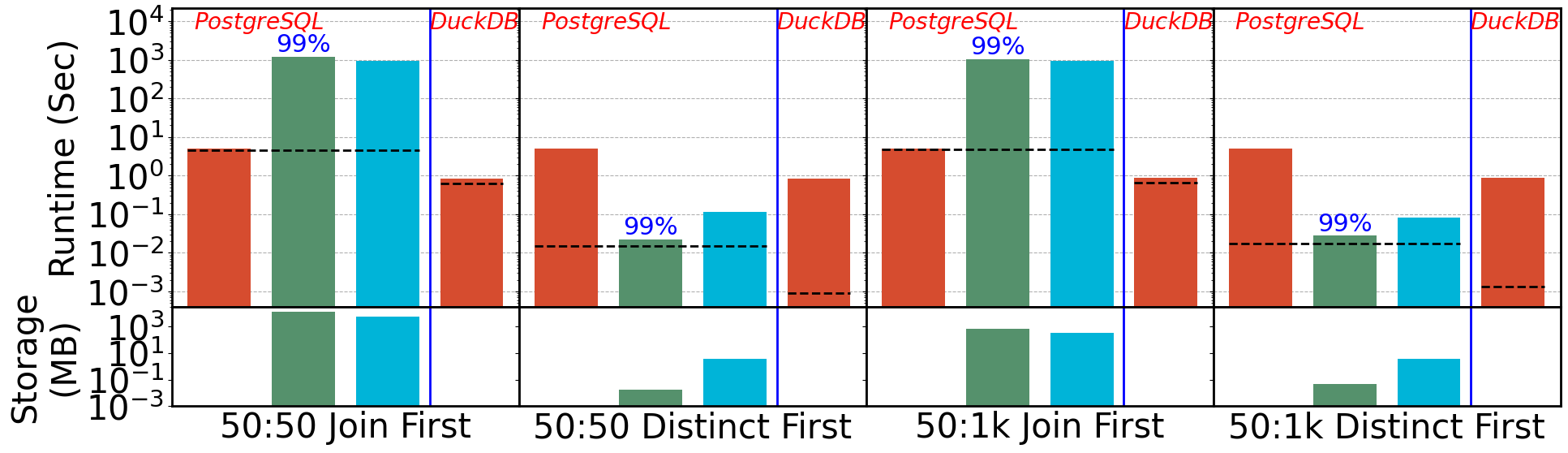}
      \vspace{-6mm}
      \caption{\taskname{factorize} - \qJoinDist \& \qDistJoin (SF10)}
      \label{fig:varyStructureDist-SF10}
    \end{subfigure}
  \end{minipage}
  \vspace{-4mm}
  \caption{Experimental evaluation for Provenance Structure \& Size Tasks}
\end{figure*}

\parttitle{\taskname{per-result-provenance}}
\label{exp_per_res_prov_size}
\Cref{fig:fixProvVaryPerResProvSizeDist} reports runtime and storage overhead while varying the provenance size per result (\sizePerResProv), \revm{fixing total provenance size (\sizeTotProv).} We evaluate both the aggregation query $\qFPAgg$ and the \lstinline!DISTINCT! query $\qFPDist$. Since \gls{provsql}'s circuit-construction cost is dominated by the total number of gates in a circuit, its runtime is largely insensitive to how provenance is distributed across results.
\revm{When only considering its first phase,} \gls{smokedduck} is the fastest system for $\qFPAgg$. For both \gls{smokedduck} and \gls{gprom},  reducing \sizePerResProv increases absolute runtime, but the relative runtime overhead over the query without provenance (dashed line) decreases. For $\qFPDist$, \gls{gprom} outperforms \gls{smokedduck} due to employing an optimization for \lstinline!DISTINCT! queries: when \lstinline!DISTINCT! is the last operator, it can sometimes be removed for capture. 


\parttitle{\taskname{totalprovsize}}
\label{exp_tot_prov_size}
\Cref{fig:varyGroupNumber,fig:varyGroupNumber-SF10} shows the runtime when varying the total provenance size \sizeTotProv by varying the total number of groups in an aggregation query. 
All systems scale roughly linearly with total provenance size, indicating that total provenance volume is a primary driver of capture cost.
Varying group size yields similar trends (see~\withlongversion{\cite{techreport}}{\Cref{sec:appendix-exp-prov-struct-size}}).

\parttitle{\taskname{inter-prov-size}}
\label{exp_intermediate_prov_size}
%
\Cref{fig:varyTopK} evaluates the impact of intermediate provenance by varying \sizeSpuriousProv, the ratio between intermediate and final provenance size,
using queries with a
\lstinline!LIMIT! clause. 
%
As the \lstinline!LIMIT! threshold increases,
\gls{smokedduck}'s total runtime also increases, while its first-phase capture cost remains nearly constant. This
behavior reflects its two-phase design: the first phase records provenance mappings for all intermediate results, whereas the second phase reconstructs provenance top-down only for the returned tuples. Consequently,
\gls{smokedduck} benefits when the final provenance is much smaller than the intermediate provenance. In contrast,
\gls{gprom} and \gls{muller} maintain nearly constant runtime across all
settings, as they use a bottom-up provenance tracing strategy which generates
provenance for the large set of intermediate results only to then filter most of this provenance at the \lstinline!LIMIT! operator. 
Thus, their runtime is not affected much when varying the \lstinline!LIMIT! threshold.


\parttitle{\taskname{prov-poly-T}}
\Cref{fig:provPoly} shows the runtime of capturing provenance polynomials. 
For \gls{gprom}, we request a string encoding of polynomials  using \lstinline!WITH SEMIRING COMBINER NX! to make the comparison closer to systems that explicitly materialize polynomial representations. 
\revm{\gls{smokedduck} has the lowest first-phase capture time, but once reconstruction and polynomial construction are included, \gls{gprom} achieves the best end-to-end runtime.} \gls{provsql} benefits from a compact circuit encoding, but its cost is dominated by the overhead of creating circuit gates through interprocess communication and writing to memory-mapped files.

\parttitle{\taskname{factorize}}
\label{exp_prov_factorization}
In \Cref{fig:varyStructureFilter}, we change the factorization structure of an aggregation over a join ($\qJoinAgg$) by pushing the aggregation into the join ($\qAggJoin$), thus, factorizing the provenance. Recall that $\sizeFactorFrac$ is the size of factorized versus non-factorized provenance.
For $\qAggJoin$, $\sizeFactorFrac$ is $\sim \sfrac{1}{10}$. \gls{muller}
and \gls{smokedduck} benefit significantly from factorization, up to $\sim 12 X$
faster, because compared with \qJoinAgg, there is less data to be materialized
in the first phase. \gls{gprom} performs the worst, since it cannot exploit
factorization and \qAggJoin introduces another level of aggregation computation, making it more expensive to compute than \qJoinAgg.
%
%
\Cref{fig:varyStructureDist,fig:varyStructureDist-SF10} show the result  for distinct after join ($\qJoinDist$) versus  pushing the duplicate elimination ($\qDistJoin$) for $\sizeFactorFrac\simeq\frac{1}{200}$ and $\sizeFactorFrac=\frac{1}{20}$. \gls{smokedduck} is excluded as the provenance it produces for \lstinline!DISTINCT! is incomplete.
While \gls{gprom}'s runtime is nearly
identical for the two queries because it cannot exploit factorization, \gls{muller} and \gls{smokedduck} capitalize on the dramatically smaller provenance representation. 
\revm{For SF10 \gls{provsql}'s representation of circuits as individual gates  pays off and it outperforms \gls{muller} which generates large arrays.}

\begin{figure}
	\centering
	\begin{minipage}{1.0\linewidth}
		\resizebox{\linewidth}{!}{
			\begin{tabular}{|>{\columncolor{WhiteSmoke}}c|r|rrr|rr|r|rrr|}
				\hline
				         & \multicolumn{6}{c|}{\cellcolor{WhiteSmoke}{\textbf{\gls{postgres}}}} & \multicolumn{4}{c|}{\cellcolor{WhiteSmoke}{\textbf{\gls{duckdb}}}}                                                                                                                                                                                                                                                                                                                    \\ \cline{2-11}
				         & \textbf{\gls{gprom}}                                                 & \multicolumn{3}{c|}{{\textbf{\gls{muller}}}}                       & \multicolumn{2}{c|}{{\textbf{\gls{provsql}}}} & \textbf{\gls{gprom}}              & \multicolumn{3}{c|}{{\textbf{\gls{smokedduck}}}}                                                                                                                                                                             \\
				         & \multicolumn{1}{c|}{\costCap}                                        & \multicolumn{1}{c}{\costCapOne}                                    & \multicolumn{1}{c}{\costCapTwo}               & \multicolumn{1}{c|}{\sizeStorage} & \multicolumn{1}{c}{\costCap}                     & \multicolumn{1}{c|}{\sizeStorage} & \multicolumn{1}{c|}{\costCap} & \multicolumn{1}{c}{\costCapOne} & \multicolumn{1}{c}{\costCapTwo} & \multicolumn{1}{c|}{\sizeStorage} \\ \hline
				$Q_1$    & \textbf{2.90}                                                        & 28.20                                                              & \tpchtimeout                                  & \color{blue}{327.6}               & \tpchtimeout                                     & \tpchtimeout                      & 0.910                         & \textbf{0.160}                  & \textbf{0.386}                  & \color{blue}{22.7}                \\
				$Q_2$    & 0.27                                                                 & \textbf{0.12}                                                      & \textbf{0.01}                                 & \color{blue}{0.1}                 & \revc{\sysmisssql}                               & \revc{\sysmisssql}                & \textbf{0.183}                & 0.014                           & 0.354                           & \color{blue}{14.0}                \\
				$Q_3$    & \textbf{0.47}                                                        & 0.80                                                               & 0.20                                          & \color{blue}{2.6}                 & \revc{\sysmisssql}                               & \revc{\sysmisssql}                & 0.178                         & \textbf{0.061}                  & \textbf{0.091}                  & \color{blue}{20.0}                \\
				$Q_4$    & 2.20                                                                 & \textbf{0.50}                                                      & \textbf{0.16}                                 & \color{blue}{2.9}                 & \revc{\sysmisssql}                               & \revc{\sysmisssql}                & \textbf{0.352}                & 0.062                           & 0.340                           & \color{blue}{18.7}                \\
				$Q_5$    & \textbf{0.27}                                                        & 0.40                                                               & 0.10                                          & \color{blue}{0.5}                 & \revc{\sysmisssql}                               & \revc{\sysmisssql}                & \textbf{0.177}                & 0.070                           & 0.123                           & \color{blue}{5.4}                 \\
				$Q_6$    & \textbf{0.31}                                                        & 1.30                                                               & 1.67                                          & \color{blue}{6.3}                 & 2.01                                             & \color{blue}{75.75}               & 0.071                         & \textbf{0.032}                  & \textbf{0.002}                  & \color{blue}{0.5}                 \\
				$Q_7$    & 0.97                                                                 & 0.64                                                               & 0.08                                          & \color{blue}{0.4}                 & \textbf{0.64}                                    & \color{blue}{25.81}               & \textbf{0.336}                & 0.150                           & 0.783                           & \color{blue}{72.3}                \\
				$Q_8$    & \textbf{0.20}                                                        & \revc{\sysmisssql}                                                 & \revc{\sysmisssql}                            & \revc{\sysmisssql}                & \revc{\sysmisssql}                               & \revc{\sysmisssql}                & 0.485                         & \textbf{0.042}                  & \textbf{0.083}                  & \color{blue}{4.0}                 \\
				$Q_9$    & \textbf{0.59}                                                        & 3.08                                                               & 3.40                                          & \color{blue}{21.9}                & 8.5                                              & \color{blue}{292}                 & 2.409                         & \textbf{0.153}                  & \textbf{0.252}                  & \color{blue}{15.6}                \\
				$Q_{10}$ & \textbf{0.80}                                                        & 1.62                                                               & 0.73                                          & \color{blue}{9.4}                 & \revc{\sysmisssql}                               & \revc{\sysmisssql}                & 0.389                         & \textbf{0.123}                  & \textbf{0.104}                  & \color{blue}{16.7}                \\
				$Q_{11}$ & 1.65                                                                 & \textbf{0.37}                                                      & \textbf{0.02}                                 & \color{blue}{4.0}                 & \revc{\sysmisssql}                               & \revc{\sysmisssql}                & 6.272                         & \textbf{0.008}                  & \textbf{0.030}                  & \color{blue}{1.1}                 \\
				$Q_{12}$ & \textbf{0.43}                                                        & \revc{\sysmisssql}                                                 & \revc{\sysmisssql}                            & \revc{\sysmisssql}                & 2.55                                             & \color{blue}{50.8}                & 0.125                         & \textbf{0.061}                  & \textbf{0.051}                  & \color{blue}{4.7}                 \\
				$Q_{13}$ & \textbf{1.60}                                                        & 11.50                                                              & 68.62                                         & \color{blue}{98.0}                & \revc{\sysmisssql}                               & \revc{\sysmisssql}                & \textbf{0.643}                & 0.168                           & 0.533                           & \color{blue}{41.1}                \\
				$Q_{14}$ & \textbf{0.31}                                                        & \revc{\sysmisssql}                                                 & \revc{\sysmisssql}                            & \revc{\sysmisssql}                & \revc{\sysmisssql}                               & \revc{\sysmisssql}                & 0.064                         & \textbf{0.035}                  & \textbf{0.027}                  & \color{blue}{7.2}                 \\
				$Q_{15}$ & 1.75                                                                 & \textbf{1.29}                                                      & \textbf{0.15}                                 & \color{blue}{1.3}                 & \revc{\sysmisssql}                               & \revc{\sysmisssql}                & 1.490                         & \textbf{0.058}                  & \textbf{0.070}                  & \color{blue}{5.6}                 \\
				$Q_{16}$ & \tpchtimeout                                                         & \textbf{1.08}                                                      & \textbf{0.37}                                 & \color{blue}{8.5}                 & \revc{\sysmisssql}                               & \revc{\sysmisssql}                & \tpchtimeout                  & \textbf{0.022}                  & \textbf{0.050}                  & \color{blue}{3.4}                 \\
				$Q_{17}$ & \textbf{3.06}                                                        & 4.20                                                               & 0.01                                          & \color{blue}{10.4}                & \revc{\sysmisssql}                               & \revc{\sysmisssql}                & 0.512                         & \textbf{0.055}                  & \textbf{0.118}                  & \color{blue}{0.6}                 \\
				$Q_{18}$ & 4.31                                                                 & \textbf{2.15}                                                      & \textbf{0.01}                                 & \color{blue}{0.1}                 & \revc{\sysmisssql}                               & \revc{\sysmisssql}                & \tpchtimeout                  & \textbf{0.361}                  & \textbf{1.462}                  & \color{blue}{159.9}               \\
				$Q_{19}$ & 0.04                                                                 & 0.05                                                               & 0.01                                          & \color{blue}{0.1}                 & \textbf{0.09}                                    & \color{blue}{24.3}                & \textbf{0.141}                & 0.071                           & 0.075                           & \color{blue}{14.6}                \\
				$Q_{20}$ & \revc{\sysmisssql}                                                   & \revc{\sysmisssql}                                                 & \revc{\sysmisssql}                            & \revc{\sysmisssql}                & \revc{\sysmisssql}                               & \revc{\sysmisssql}                & \revc{\sysmisssql}            & \textbf{0.055}                  & \textbf{0.033}                  & \color{blue}{4.2}                 \\
				$Q_{21}$ & \revc{\sysmisssql}                                                   & \textbf{0.93}                                                      & \textbf{0.05}                                 & \color{blue}{0.3}                 & \revc{\sysmisssql}                               & \revc{\sysmisssql}                & \revc{\sysmisssql}            & \textbf{0.177}                  & \textbf{0.457}                  & \color{blue}{46.0}                \\
				$Q_{22}$ & 26.32                                                                & \textbf{0.10}                                                      & \textbf{0.01}                                 & \color{blue}{0.4}                 & \revc{\sysmisssql}                               & \revc{\sysmisssql}                & \tpchtimeout                  & \textbf{0.031}                  & \textbf{0.009}                  & \color{blue}{3.9}                 \\
				\hline 
			\end{tabular}
		}
		\vspace{-4mm}
		\caption{SF1}
		\label{fig:tpch}
	\end{minipage}
	\begin{minipage}{1.0\linewidth}
		\resizebox{\linewidth}{!}{
\revc{
			\begin{tabular}{|>{\columncolor{WhiteSmoke}}c|r|rrr|rr|r|rrr|}
				\hline
				         & \multicolumn{6}{c|}{\cellcolor{WhiteSmoke}{\textbf{\gls{postgres}}}} & \multicolumn{4}{c|}{\cellcolor{WhiteSmoke}{\textbf{\gls{duckdb}}}}                                                                                                                                                                                                                                                                                                                    \\ \cline{2-11}
				         & \textbf{\gls{gprom}}                                                 & \multicolumn{3}{c|}{{\textbf{\gls{muller}}}}                       & \multicolumn{2}{c|}{{\textbf{\gls{provsql}}}} & \textbf{\gls{gprom}}              & \multicolumn{3}{c|}{{\textbf{\gls{smokedduck}}}}                                                                                                                                                                             \\
				         & \multicolumn{1}{c|}{\costCap}                                        & \multicolumn{1}{c}{\costCapOne}                                    & \multicolumn{1}{c}{\costCapTwo}               & \multicolumn{1}{c|}{\sizeStorage} & \multicolumn{1}{c}{\costCap}                     & \multicolumn{1}{c|}{\sizeStorage} & \multicolumn{1}{c|}{\costCap} & \multicolumn{1}{c}{\costCapOne} & \multicolumn{1}{c}{\costCapTwo} & \multicolumn{1}{c|}{\sizeStorage} \\ \hline
				$Q_1$    & \textbf{12.5}                                                        & \tpchtimeout                                                       & \tpchtimeout                                  & \sysmisssql                       & \tpchtimeout                                     & \color{blue}{\tpchtimeout}        & \textbf{1.762}                & 1.511                           & 4.587                           & \color{blue}{226}                 \\
				$Q_2$    & 2.23                                                                 & \textbf{1.92}                                                      & \textbf{0.003}                                & \color{blue}{0.4}                 & \sysmisssql                                      & \sysmisssql                       & 16.61                         & \textbf{0.172}                  & \textbf{3.891}                  & \color{blue}{139}                 \\
				$Q_3$    & \textbf{7.16}                                                        & 14.2                                                               & 1.73                                          & \color{blue}{30}                  & \sysmisssql                                      & \sysmisssql                       & \textbf{0.952}                & 0.805                           & 1.012                           & \color{blue}{198}                 \\
				$Q_4$    & \textbf{4.77}                                                        & 5.35                                                               & 0.18                                          & \color{blue}{33.5}                & \sysmisssql                                      & \sysmisssql                       & 13.56                         & \textbf{0.652}                  & \textbf{3.655}                  & \color{blue}{187}                 \\
				$Q_5$    & 7.71                                                                 & \textbf{5.30}                                                      & \textbf{0.81}                                 & \color{blue}{5.8}                 & \sysmisssql                                      & \sysmisssql                       & \textbf{1.409}                & 0.874                           & 1.762                           & \color{blue}{49.5}                \\
				$Q_6$    & \textbf{4.55}                                                        & 11.1                                                               & 2.25                                          & \color{blue}{74}                  & 21.5                                             & \color{blue}{4178}                & \textbf{0.329}                & 0.322                           & 0.026                           & \color{blue}{5.23}                \\
				$Q_7$    & \textbf{6.05}                                                        & 12.9                                                               & 0.68                                          & \color{blue}{4.7}                 & 11.6                                             & \color{blue}{3634}                & \textbf{2.600}                & 2.157                           & 9.512                           & \color{blue}{810}                 \\
				$Q_8$    & \textbf{2.07}                                                        & \sysmisssql                                                        & \sysmisssql                                   & \sysmisssql                       & \sysmisssql                                      & \sysmisssql                       & 26.09                         & \textbf{0.881}                  & \textbf{1.101}                  & \color{blue}{38.9}                \\
				$Q_9$    & \textbf{13.2}                                                        & 36.1                                                               & 36.5                                          & \color{blue}{262}                 & 91.3                                             & \color{blue}{2642}                & \textbf{2.290}                & 2.000                           & 3.460                           & \color{blue}{158}                 \\
				$Q_{10}$ & \textbf{8.01}                                                        & 19.0                                                               & 5.82                                          & \color{blue}{110}                 & \sysmisssql                                      & \sysmisssql                       & 3.423                         & \textbf{1.302}                  & \textbf{1.197}                  & \color{blue}{140}                 \\
				$Q_{11}$ & \tpchtimeout                                                         & \textbf{4.14}                                                      & \textbf{0.08}                                 & \color{blue}{48}                  & \sysmisssql                                      & \sysmisssql                       & \tpchtimeout                  & \textbf{0.083}                  & \textbf{0.290}                  & \color{blue}{10.7}                \\
				$Q_{12}$ & \textbf{6.39}                                                        & \sysmisssql                                                        & \sysmisssql                                   & \sysmisssql                       & 25.3                                             & \color{blue}{4146}                & \textbf{0.606}                & 0.606                           & 0.503                           & \color{blue}{47.1}                \\
				$Q_{13}$ & \textbf{18.4}                                                        & \syscrash                                                          & \syscrash                                     & \syscrash                         & \sysmisssql                                      & \sysmisssql                       & \textbf{7.374}                & 2.098                           & 7.696                           & \color{blue}{411}                 \\
				$Q_{14}$ & \textbf{6.23}                                                        & \sysmisssql                                                        & \sysmisssql                                   & \sysmisssql                       & \sysmisssql                                      & \sysmisssql                       & \textbf{0.364}                & 0.460                           & 0.444                           & \color{blue}{35.2}                \\
				$Q_{15}$ & 22.81                                                                & \textbf{11.1}                                                      & \textbf{1.96}                                 & \color{blue}{14.7}                & \sysmisssql                                      & \sysmisssql                       & 9.366                         & \textbf{0.590}                  & \textbf{0.739}                  & \color{blue}{56.0}                \\
				$Q_{16}$ & \tpchtimeout                                                         & \textbf{11.7}                                                      & \textbf{3.06}                                 & \color{blue}{84.6}                & \sysmisssql                                      & \sysmisssql                       & \tpchtimeout                  & \textbf{0.259}                  & \textbf{0.616}                  & \color{blue}{29.2}                \\
				$Q_{17}$ & 44.1                                                                 & \textbf{41.0}                                                      & \textbf{0.05}                                 & \color{blue}{124}                 & \sysmisssql                                      & \sysmisssql                       & 8.875                         & \textbf{1.197}                  & \textbf{1.335}                  & \color{blue}{5.20}                \\
				$Q_{18}$ & 37.6                                                                 & \textbf{28.4}                                                      & \textbf{0.04}                                 & \color{blue}{0.46}                & \sysmisssql                                      & \sysmisssql                       & \tpchtimeout                  & \textbf{5.105}                  & \textbf{19.07}                  & \color{blue}{1627}                \\
				$Q_{19}$ & \textbf{0.55}                                                        & 0.63                                                               & 0.01                                          & \color{blue}{0.08}                & 0.72                                             & \color{blue}{2098}                & \textbf{0.743}                & 0.824                           & 1.158                           & \color{blue}{115}                 \\
				$Q_{20}$ & \sysmisssql                                                          & \sysmisssql                                                        & \sysmisssql                                   & \sysmisssql                       & \sysmisssql                                      & \sysmisssql                       & \sysmisssql                   & \textbf{0.569}                  & \textbf{0.349}                  & \color{blue}{42.2}                \\
				$Q_{21}$ & \sysmisssql                                                          & \textbf{9.11}                                                      & \textbf{0.40}                                 & \color{blue}{3.4}                 & \sysmisssql                                      & \sysmisssql                       & \sysmisssql                   & \textbf{2.101}                  & \textbf{5.243}                  & \color{blue}{455}                 \\
				$Q_{22}$ & \tpchtimeout                                                         & \textbf{1.21}                                                      & \textbf{0.13}                                 & \color{blue}{4.1}                 & \sysmisssql                                      & \sysmisssql                       & \tpchtimeout                  & \textbf{0.351}                  & \textbf{0.103}                  & \color{blue}{38.6}                \\
				\hline 
			\end{tabular}
		}
        }
		\vspace{-4mm}
		\caption{SF10}
		\label{fig:tpch10}
	\end{minipage}
	\vspace{-4mm}
	\caption{\taskname{tpch}: runtime ({\costCap} in sec.) and storage overhead ({\sizeStorage} in MB). {\costCapOne} ({\costCapTwo}) is the runtime for phase I (II).}
	\label{fig:tpch1and10}
\end{figure}

%
\parttitle{Discussion}
These experiments show that the choice of capture strategy has a major impact on performance. When only sufficient information needs to be recorded for later provenance reconstruction, two-phase systems have a clear advantage because they execute only the first capture phase. In this setting, \gls{smokedduck} often achieves the lowest overhead. \revm{However, surprisingly, when retrieval of provenance is also taken into account then \gls{smokedduck} is outperformed by \gls{gprom} which is due to its high indexing cost of captured provenance.}
Exploiting provenance factorization can substantially reduce runtime and storage requirements. However,  these benefits are only significant when the provenance is highly factorizable. For moderate levels of factorization, \revm{the higher per-tuple overhead of \gls{muller} and \gls{provsql} outweigh the gains.} 
\subsection{Query-centric Workloads}\label{sec:exp-query-centric}

We finally evaluate workloads that stress query structure and SQL language features. As in the provenance-centric workloads, we report only \costCapOne for two-phase systems such as \gls{smokedduck} and \gls{muller}, unless noted otherwise.

\subsubsection{TPC-H}
\parttitle{\taskname{tpch}}
\label{sec:exp_tpch}
\Cref{fig:tpch} shows provenance capture runtime for \benchTPCH queries. 
We set a timeout of 5 minutes. 
\revm{We use the same indicators as in \cref{sec:benchmark-support} (\sysmisssql) to indicate that a system does not suport a query.}
\tpchtimeout indicates that the system timed out. The fastest system's runtime for a query and DBMS is highlighted in bold. 
For several queries, provenance size is moderate, making \gls{muller} and \gls{provsql} more competitive with the exception of $Q_1$ and $Q_{13}$, where provenance size is large (e.g., \gls{provsql} writes over $\sim 2.5$ GB of data to disk for query $Q_1$). Excluding queries with nested subqueries, \gls{smokedduck} is up to $\sim 7$ times faster than \gls{gprom} and 2-3 times faster for most queries. Furthermore, for queries with (multiple) nested subqueries (e.g., $Q_{2}, Q_{11}$, $Q_{17}$, $Q_{21}$, and $Q_{22}$) the capability of a system to factorize provenance is critical: in fact, for some of these queries \gls{smokedduck} outperforms \gls{gprom} by several OOM. \gls{gprom} times out on more queries for \gls{duckdb}, even though \gls{duckdb} is generally faster than \gls{postgres}, due to having to use  \gls{duckdb} 1.0.0 and no parallelism ($threads=1$) for compatibility with \gls{smokedduck}.

\begin{figure}[t]
\centering
  \begin{minipage}{1.0\linewidth}
    \begin{subfigure}{1.0\linewidth}
      \centering
      \includegraphics[width=1.0\linewidth]{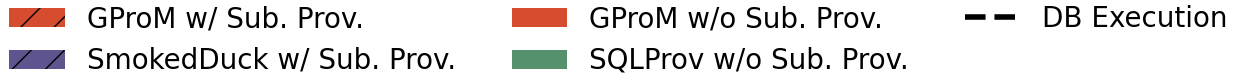}
    \end{subfigure}
    \begin{subfigure}{0.99\linewidth}
      \includegraphics[width=\linewidth]{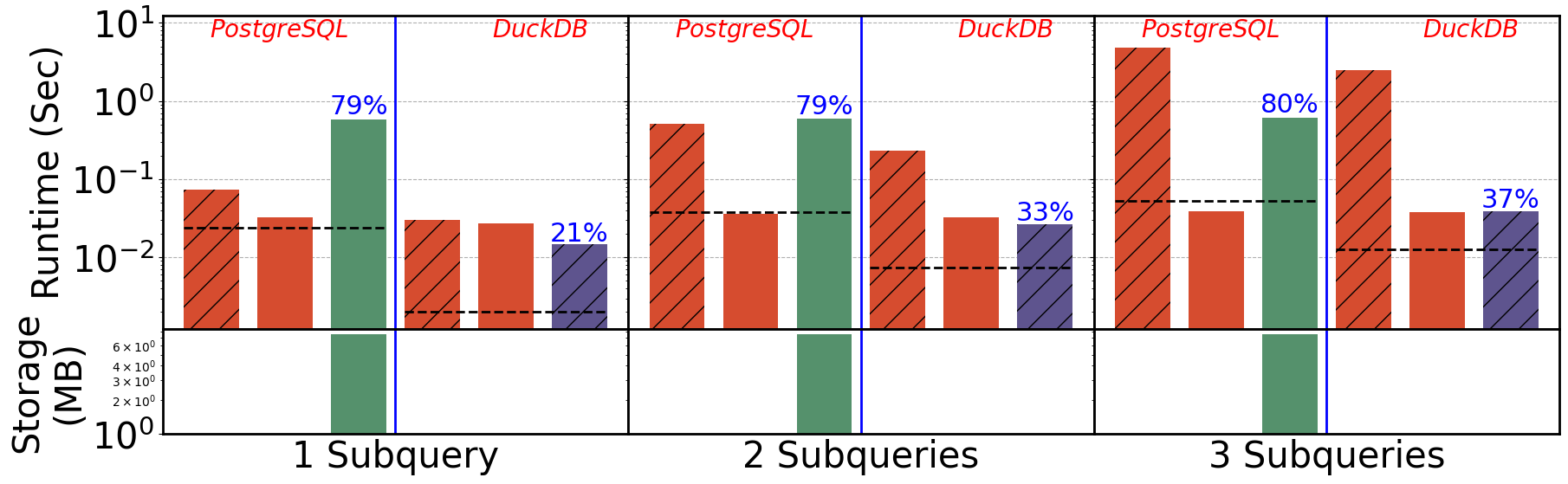}
      \vspace{-6mm}
      \caption{SF1}
      \label{fig:QSubQ-SF1}
    \end{subfigure}
    \begin{subfigure}{0.99\linewidth}
      \includegraphics[width=\linewidth]{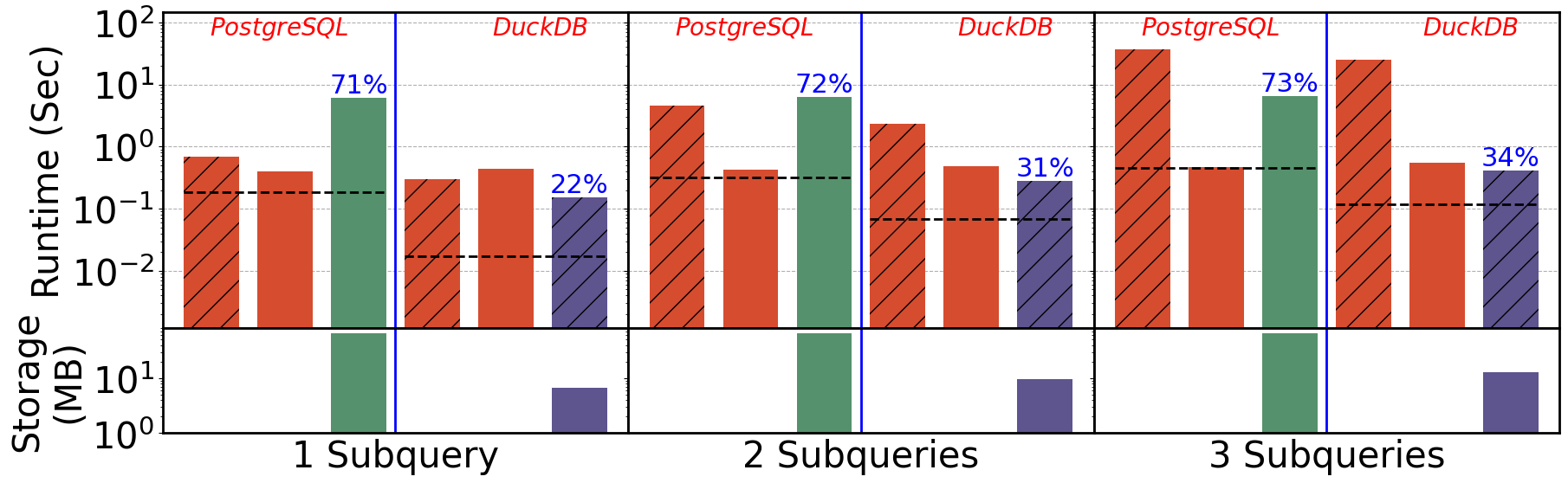}
      \vspace{-6mm}
      \caption{SF10}
      \label{fig:QSubQ-SF10}
    \end{subfigure}
  \end{minipage}
  \vspace{-4mm}
   \caption{\taskname{subQ} - Vary number of subqueries in \qWSUB}
   \label{fig:QSubQ}
\end{figure}
\parttitle{\taskname{subQ}}
\Cref{fig:QSubQ} shows the result for $\qWSUB$, varying the number of
subqueries in the \lstinline!WHERE! clause. For \gls{gprom} and \gls{smokedduck}, capturing
provenance for tables inside subqueries causes runtime to grow rapidly, because each additional subquery increases the total provenance size by roughly an order of magnitude. When provenance is not captured for tables appearing inside
subqueries, all evaluated systems remain comparatively stable, since the subqueries primarily act as a filter only. 

\parttitle{Discussion}
The query-centric workloads show that query structure \revm{and SQL constructs} can be as important as provenance size.
For complex queries with relatively small provenance, \gls{provsql} and \gls{muller} are closer to \gls{gprom}, typically within a small constant factor rather than orders of magnitude slower. Nested subqueries expose important differences in representation and capture strategy. \gls{gprom} suffers from rewriting nested subqueries into \lstinline!LATERAL! joins, which are not always optimized well by \gls{postgres}, and from using a flat, non-factorized representation that \revm{cannot exploit factorization and} enumerates all combinations of tuples drawn from the provenance of each subquery.
These results reinforce the need for query-centric workloads in PBench. 

\section{Related Work}
\label{sec:related_work}


\parttitle{Provenance Models}
Several provenance models have been proposed to provide a formal semantics for
explaining query results under different classes of queries ~\cite{CC09, G21,  HD17}. A witness~\cite{BK01} is
a subset of database that is sufficient to generate the same result.
Lineage ~\cite{CW00b,CW01},
capturing all inputs that contribute to a result of query, was first introduced
in ~\cite{WS97} and then was formalized based on sufficiency and necessity
~\cite{CW00b}.
Why-provenance~\cite{BK01, CW00b} identifies which sets of input tuples (witnesses) are
sufficient to generate the result.
Where-provenance~\cite{BK01} traces the input
tuples from which the result is derived.
Green et al.~\cite{GK07, GT17} introduced K-relations and
demonstrated that the semiring $\semNX$ whose elements are polynomials over variables $X$ that represent tuples generalizes all other provenance models expressible as semirings (including, e.g., lineage and why-provenance).
Niu et al
~\cite{NiuGLLGKLP21} proposes provenance sketches, a coarse-grained
provenance model. 
The approach captures sketches
over-approximating the provenance of a query and utilizes these sketches to
speed-up subsequent queries. \cite{ainy-16-p, AB15a} discuss  how to summarize provenance polynomials by merging multiple variables into one new variable.
Why-not~\cite{CJ09} methods explain missing results using provenance.
Detailed introductions to relational provenance models can be found in~\cite{CC09, G21, HD17, KG12}.

\parttitle{Provenance Use Cases}
Important use cases of provenance include  the creation of \emph{"reproducibility packages"} for computational experiments~\cite{chirigati2016reprozip,
  that2017sciunits} that include sufficient input data to guarantee that computations (queries in the relational case) produce the same result as in the original experiment~\cite{PM15, PW15}.
Provenance serves as a tool for debugging. \cite{NG17} presents a system for debugging
transactions with provenance. Provenance is essential for
probabilistic databases ~\cite{van2017query, suciu2020probabilistic, SenellartJMR18,sen-26-p}, where
provenance polynomials (or lineage formulas for set semantics)  provide a symbolic representation of tuple derivations and are used to compute the marginal probabilities  of query results. In view maintenance
under deletion propagation scenarios~\cite{BK02b, kimelfeld-12-mcvdp}, provenance polynomials are sufficient for maintaining results as exploited, e.g., in FADE~\cite{mohammed-24-f}.
Provenance polynomials have also been used in How-to analysis~\cite{MG11c, MS12, XZ18, gradel2020provenance}.

\parttitle{Relational Provenance Systems}
Provenance can be captured by annotating data and propagating these annotations~\cite{AF18, GA09}, by recording mappings between input and output tuples of operators~\cite{sen-26-p, MohammedSK023, PsallidasW18, MD18a}, or by top-down backtracing results to the inputs that contributed to them~\cite{CW00b}. This can be done by
using relational queries or by extending the database
system~\cite{kohler2012declarative,NiuKGGLR17}. Systems
like GProM~\cite{AF18},
Perm~\cite{GlavicMA13},
Smoke~\cite{PsallidasW18}, \gls{smokedduck}~\cite{MohammedSK023}, Links~\cite{FehrenbachC18},
ProvSQL\cite{SenellartJMR18}, SQLProv~\cite{MD18a}, Trio~\cite{AgrawalBSHNSW06}, DataProv~\cite{pintor-26-dinapcppt}, and
DBNotes\cite{BhagwatCTV05} capture provenance for SQL
queries.


\section{Conclusions and Discussion}
\label{sec:concl-future-work}

We presented \gls{pbench}, the first comprehensive benchmark for relational provenance systems. \gls{pbench} evaluates systems along three complementary dimensions: SQL-centric workloads that stress query features, provenance-centric workloads that isolate the effects of provenance size and representation, and use-case-driven workloads that measure end-to-end performance for applications such as debugging, reproducibility, and probabilistic query processing.
Using \gls{pbench}, we systematically compare four representative provenance systems: \gls{gprom}, \gls{provsql}, \gls{muller}, and \gls{smokedduck}.

\parttitle{\reva{Guidance for selecting provenance systems}}
\reva{Our compliance analysis and experimental results can aid practitioners in selecting the right provenance system for their needs and to estimate the resources that are required to support their provenance workloads. The first important choice is what database backend the user wants to build on as this already restricts the choice of provenance system. Furthermore, based on the targeted use case and required SQL features, provenance systems that do not support sufficiently expressive provenance models or that lack support for the right SQL language features can be excluded.
Another important consideration are storage requirements.  \gls{provsql} and \gls{muller} add significant storage overhead to enable provenance capture for a database and incur additional overhead during provenance capture. Practitioners should take our results into account to determine whether they have sufficient storage available to use one of these systems for their provenance needs.}

Our results show that no single system dominates across all workloads. Tight integration with the query engine minimizes provenance-capture overhead, whereas 
systems that expose provenance directly as relational data often provide superior end-to-end performance. More generally, our evaluation highlights the importance of minimizing the per-tuple cost of provenance capture, as lightweight capture mechanisms often outperform more sophisticated representations. 
We further show that provenance representation and capture strategy have a greater impact on end-to-end efficiency than capture cost alone. In particular, support for provenance factorization is essential.
%
Overall, our study demonstrates that provenance systems should be designed and evaluated with their target applications in mind. Many practical tasks require only a subset of provenance or a simpler provenance model, making highly expressive provenance unnecessarily expensive. 
Conversely, applications such as 
view maintenance fundamentally require more expressive provenance despite their higher cost. By providing a unified methodology for evaluating provenance capture, storage, querying, and downstream use, \gls{pbench} enables reproducible comparison of provenance systems and provides a foundation for designing future systems that better balance expressiveness, efficiency, and usability.

\clearpage



\bibliographystyle{ACM-Reference-Format}
\bibliography{prov}


\appendix
\section{Query Templates}%
\label{sec:appendix_query_template}

In this section, we present all query templates used in the benchmark tasks.

\begin{table*}
	\centering
	\resizebox{\linewidth}{!}{
		\begin{tabular}{|l|lllllll|}
			\hline
			\thead{Task}                                        & \thead{Query}           & \thead{Tables}                                         & \thead{Parameter}                                                    & \thead{Join Format}                 & \thead{Tot. Prov.}                          & \thead{Inter. Res.}                       & \thead{Res.}        \\
			\hline
			\taskname{backward-debug}                           & \qBDebug                & $\Tgrpnum{1k}$, $\Tjoin{c}$                            & --                                                                   & $\JRSelFmt{1000\%}{1-10}$           & $\sim 1 \text{M}$                           & $10 \text{M}$                             & $1\text{K}$         \\
			\hline
			\multirow{2}{*}{\taskname{forward-debug-rows}}      & \qFDebug                & $\Tgrpnum{1k}$, $\Tjoin{c}$                            & --                                                                   & $\JRSelFmt{1000\%}{1-10}$           & $\sim 0.33 \text{M}$                        & $10 \text{M}$                             & $333$               \\
			                                                    & \qFDebugJ               & $\Tgrpnum{1k}$, $\Tjoin{c}$                            & --                                                                   & $\JRSelFmt{1000\%}{1-10}$           & $\sim 0.33 \text{M}$                        & $10 \text{M}$                             & $\sim 3.3 \text{M}$ \\
			\hline
			\multirow{1}{*}{\taskname{reproducibility} -- Lineage} & \qLin                   & $\Tfp{10M}$, $\Tjoin{c}$                               & --                                                                   & $\JRSelFmt{1000\%}{1-10}$           & $\sim 10 \text{M}$                          & $100 \text{M}$                            & $1 \text{K}$        \\
			\hline
			\multirow{3}{*}{\taskname{reproducibility} -- Witness} & \multirow{3}{*}{\qWit}  & \multirow{3}{*}{$\Tgrpnum{\qparam{n}}$, $\Tjoin{c}$}   & $\qparam{n} = 1K$                                                    & $\JRSelFmt{1000\%}{1-10}$           & $\sim 11 \text{K}$                          & $10 \text{K}$                             & $1 \text{K}$        \\
			                                                    &                         &                                                        & $\qparam{n} = 100\text{K}$                                           & $\JRSelFmt{1000\%}{1-10}$           & $\sim 101 \text{K}$                         & $1 \text{M}$                              & $1 \text{K}$        \\
			                                                    &                         &                                                        & $\qparam{n} = 2 \text{M}$                                            & $\JRSelFmt{1000\%}{1-10}$           & $\sim 2 \text{M}$                           & $20 \text{M}$                             & $1 \text{K}$        \\
			\hline
			\multirow{5}{*}{\taskname{prov-poly-T}}             & \qPPJa                  & $\Tgrpnum{1k}$, $\Tjoin{c}$                            & --                                                                   & $\JRSelFmt{100\%}{1[10\%]-10}$      & $\sim 0.1 \text{M}$                         & $1 \text{M}$                              & $1 \text{M}$        \\
			                                                    & \qPPJb                  & $\Tgrpnum{1k}$, $\Tjoin{c}$, $\Tjoin{j}$               & --                                                                   & $\JRSelFmt{500\%}{1[10\%]-10-5}$    & $\sim 0.1 \text{M}$                         & $5 \text{M}$                              & $5 \text{M}$        \\
			                                                    & \qPPJc                  & $\Tgrpnum{1k}$, $\Tjoin{c}$, $\Tjoin{j}$, $\Tjoin{jj}$ & --                                                                   & $\JRSelFmt{500\%}{1[10\%]-10-5-1}$  & $\sim 0.1 \text{M}$                         & $5 \text{M}$                              & $5 \text{M}$        \\
			\hline
			                                                    & \multirow{2}{*}{\qPPJA} & \multirow{2}{*}{$\Tgrpnum{1k}$, $\Tjoin{s}$}           & $\qparam{A_{sel}} = \text{p10}$                                      & $\JRSelFmt{100\%}{1[10\%]-10}$      & $\sim 0.1 \text{M}$                         & $1 \text{M}$                              & $100 $              \\
			                                                    &                         &                                                        & $\qparam{A_{sel}} = \text{p50}$                                      & $\JRSelFmt{500\%}{1[50\%]-10}$      & $\sim 0.5 \text{M}$                         & $5 \text{M}$                              & $500 $              \\
			\taskname{per-result-provenance}                    & \qFPAgg, \qFPDist       & $\Tfp{10M}$                                            & $|\qparam{A_{grp}}| \in \{10, 1K, 1M\}$                              & --                                  & $10 \text{M}$                               & --                                        & $\{10, 1K, 1M\}$    \\
			\hline
			\multirow{2}{*}{\taskname{totalprovsize}}           & \qVPGN                  & $\Tgrpnum{\qparam{n}}$                                 & $\qparam{n} \in \{100, 1K, 10K\}$                                    & --                                  & $\{0.1 \text{M}, 1 \text{M}, 10 \text{M}\}$ & --                                        & $\{100, 1K, 1M\}$   \\
			                                                    & \qVPGS                  & $\Tgrpsize{\qparam{n}}$                                & $\qparam{n} \in \{100, 1K, 10K\}$                                    & --                                  & $\{0.1 \text{M}, 1 \text{M}, 10 \text{M}\}$ & --                                        & $1K$                \\
			\hline
			\taskname{inter-prov-size}                          & \qTopK                  & $\Tfp{\qparam{10M}}$                                   & $\qparam{k} \in \{1\text{K}, 10\text{K}, 100\text{K}, 500\text{K}\}$ & --                                  & $\sim 10 \text{M}$                          & $1 \text{M}$                              & $\qparam{k}$        \\
			\hline
			\taskname{subQ}                                     & \qWSUB                  & $\Tgrpnum{100}$, $\Tjoin{c}$                           & $\qparam{n} \in \{1, 2, 4\}$                                         & --                                  & $\sim 100 \text{K}$                         & \{1 \text{M}, 10 \text{M}, 100 \text{M}\} & $100$               \\
			\hline
		\end{tabular}
	}
	\caption{Query templates ($\paramSF = 1$) discussed in ~\Cref{sec:appendix_query_template}: tables accessed, varied parameters, join format, total provenance size (Tot. Prov.), intermediate result size (Inter. Res.) and result size (Res.)}
	\label{tbl:qtemplate-tbl-appendix-query}
\end{table*}
\subsection{Use-case Specific Tasks}
\label{sec:appd-templ-use-case}


\subsubsection{Backward Debugging}
\label{sec:appd-templ-backward-debug}
~\\%
\qBDebug shown below is used in \taskname{backward-debug}:
\begin{lstlisting}
SELECT ga, avg(va) AS ava, avg(vb) AS avb
FROM $\Tgrpnum{1k}$ JOIN $\Tjoin{c}$ ON (ga = c1to10)
GROUP BY ga
\end{lstlisting}

\qBDebug joins each tuple from $\Tgrpnum{1k}$ with $10$ tuples from $\Tjoin{c}$,
 producing a total of $1K$ result tuples. The total provenance size
is $\sim 1\text{M} \cdot \paramSF$ \big($1 \paramSF \cdot (\text{M} + 10 \text{K})$\big). The provenance of each result tuple contains $\sim 10 \text{K} \cdot \paramSF$ tuples. In this task, we vary the fraction of result tuples for which provenance needs to be produced.


\subsubsection{Forward Debugging}
\label{sec:appd-templ-forward-debug}
~\\%
\qFDebug shown below
is used in \taskname{forward-debug-rows}:
\begin{lstlisting}
SELECT ga, avg(va) AS ava, avg(vb) AS avb
FROM $\Tgrpnum{1k}$, $\Tjoin{c}$
WHERE ga = c1to10 and ga >= 667 and ga <= 1000
GROUP BY ga
\end{lstlisting}
\qFDebug joins each tuple in $\Tgrpnum{1k}$  with 10 tuples in $\Tjoin{c}$ and produces $334$ result tuples with $3.34 \text{M} \cdot \paramSF$ intermediate
tuples generated by the join operator. The total size of provenance is $\sim
	0.33 \text{M} \cdot \paramSF$.

\qFDebugJ
is used in \taskname{forward-debug-rows} and
\taskname{forward-debug-res-prov}:
\begin{lstlisting}
SELECT ga, va, vb
FROM $\Tgrpnum{1k}$, $\Tjoin{c}$
WHERE ga = c1to10
  AND ga >= 667
  AND ga <= 1000
\end{lstlisting}

Both the final result and intermediate provenance sizes of \qFDebugJ are $3.34
	\text{M} \cdot \paramSF$. The total size of provenance is the same as \qFDebug.
Both join operators in these query templates have a $100\%$ selectivity and each tuple
from $\Tgrpnum{1k}$ has 10 join partners in table $\Tjoin{c}$.


\subsubsection{Reproducibility}
\label{sec:appd-templ-reprod}
~\\%
\qLin (shown below) is used in \taskname{reproducibility} -- Lineage:
Query \qLin accesses $\Tfp{10M}$ and $\Tjoin{c}$, and
outputs $1K$ result tuples. The join
selectivity is $100\%$ and each tuple from $\Tfp{10M}$ can
join 10 tuples from $\Tjoin{c}$. The intermediate tuple size is $100
	\text{M} \cdot \paramSF$ and the total provenance size is $\sim 10 \text{M} \cdot \paramSF$.

\qWit (shown below) is used in \taskname{reproducibility} -- Witness.
\qWit uses $\Tfp{\qparam{n}}$, reduced size of $\Tfp{10M}$ but total number of
groups kept the same, varying $n \in \{1K \cdot \paramSF, 100K \cdot \paramSF, 2M \cdot \paramSF\}$ which is the total size
of the table. The result sizes are $1 \text{K} \cdot \paramSF$ even if we vary the
$\qparam{n}$, and the total provenance sizes are in $\{11 \text{K} \cdot \paramSF, 101
	\text{K} \cdot \paramSF, \sim 2 \text{M} \cdot \paramSF\}$. The intermediate result sizes are in $\{110
	\text{K} \cdot \paramSF, \sim 1 \text{M} \cdot \paramSF, \sim 10 \text{M} \cdot \paramSF\}$.


\begin{lstlisting}[mathescape=true]
$\qLin$: SELECT gb, min(va) AS minva
     FROM $\Tfp{10M}$ JOIN $\Tjoin{c}$ ON gb = c1to10
     GROUP BY gb
\end{lstlisting}

\begin{lstlisting}[mathescape=true]
$\qWit$:SELECT gb, min(va) AS minva
     FROM $\Tfp{\qparam{n}}$ JOIN $\Tjoin{c}$ ON gb = c1to10
     GROUP BY gb
\end{lstlisting}



\subsubsection{Provenance Polynomials}
\label{sec:appd-templ-prov-poly}
~\\%
The three SPJ queries, \qPPJa, \qPPJb, \qPPJc, varying the number of join
operations, and one SPJA qury,\qPPJA varying the join selectivity, are are used
for \taskname{reproducibility} -- Coarse-grained, show as below:

\begin{lstlisting}[mathescape=true]
$\qPPJa$: SELECT ga
        FROM $\Tgrpnum{1k}$ JOIN $\Tjoin{s}$ ON ga = p10
\end{lstlisting}

\begin{lstlisting}[mathescape=true]
$\qPPJb$: SELECT ga
        FROM $\Tgrpnum{1k}$ JOIN $\Tjoin{s}$ ON ga = p10 JOIN $\Tjoin{j}$ ON ga = c5
\end{lstlisting}

\begin{lstlisting}[mathescape=true]
$\qPPJc$: SELECT ga
        FROM $\Tgrpnum{1k}$
             JOIN $\Tjoin{s}$ ON ga = p10
             JOIN $\Tjoin{j}$ ON ga = c5
             JOIN $\Tjoin{jj}$ ON ga = cc1
\end{lstlisting}

\begin{lstlisting}[mathescape=true]
$\qPPJA$: SELECT ga, avg(va) AS ava
        FROM $\Tgrpnum{1k}$ JOIN $\Tjoin{s}$ ON ga = $\qparam{A_{sel}}$
        GROUP BY ga
\end{lstlisting}

For SPJ queries, \qPPJa, \qPPJb and \qPPJc, we vary the number of join operators
to vary the intermediate size in terms of returned rows in $\{1 \text{M} \cdot \paramSF,
	5 \text{M} \cdot \paramSF, 5 \text{M} \cdot \paramSF\}$, leading result sizes of $1 \text{M} \cdot \paramSF$, $5
	\text{M} \cdot \paramSF$ and $5 \text{M} \cdot \paramSF$. The total size of provenance tuples is $\sim 0.1
	\text{M} \cdot \paramSF$ for all queries. For \qPPJb and \qPPJc, even through  the size of the total provenance and
intermediate results and the final result are the same, the size of polynomials
of each result tuple differ: 3 and 4, respectively. One rationale for controlling the number of join operators is to examine systems' behavior on
different polynomial structure, fixing all other settings.

\qPPJA accesses tables $\Tgrpnum{1K}$ and $\Tjoin{s}$ varying the join
selectivity in $\{10\%, 50\%\}$, controlled by selecting the  attribute $\qparam{A_{sel}}$ in $\Tjoin{s}$ to join,
yielding intermediate result
sizes of $1 \text{M} \cdot \paramSF$ and $5 \text{M} \cdot \paramSF$ and final result sizes of $100$ and $500$. The size
of the total provenance is then $\sim 0.1 \text{M} \cdot \paramSF$ and $\sim 0.5 \text{M} \cdot \paramSF$.




\subsection{Provenance Structure \& Size}
\label{sec:appd-templ-prov-spec}


\subsubsection{Provenance Size per Result Tuple}
\label{sec:appd-templ-per-res-prov}
~\\%
\qFPAgg and \qFPDist are used for \taskname{per-result-provenance}.

\begin{lstlisting}[mathescape=true]
$\qFPAgg:$ SELECT $\qparam{A_{grp}}$, avg(va) AS ava, avg(vb) AS avb
      FROM $\Tfp{10M}$
      GROUP BY $\qparam{A_{grp}}$
\end{lstlisting}

\begin{lstlisting}[mathescape=true]
$\qFPDist$: SELECT DISTINCT $\qparam{A_{grp}}$
      FROM $\Tfp{10M}$
\end{lstlisting}

Both queries access a single table $\Tfp{10M}$. We control the
number of groups (or distinct values) to $\paramSF \cdot 10 (1K or 1M)$ by selecting which attribute $\param{A_{grp}}$ to  group on (or project out in case of distinct) for the purpose of varying
provenance size per result tuple.


\subsubsection{Varying Total Provenance Size}
\label{sec:appd-templ-ttl-prov}
~\\%
\qVPGN and \qVPGS  show below are used in
\taskname{totalprovsize} to vary the total provenance size. \qVPGN fixes the
numer of tuples per group, $1K \cdot \paramSF$, and vary the number of groups $\qparam{n} \in
\{100, 1K, 10K\}$, and \qVPGS varies the size of per group:

\[
  \qparam{n} \in \{100,1K, 10K\},
\]
keeping the number of groups fixed to $1K \cdot \paramSF$.

\begin{lstlisting}[mathescape=true]
$\qVPGN$: SELECT ga, avg(va) AS ava, avg(vb) AS avb
       FROM $\Tgrpnum{\qparam{n}}$
       GROUP BY ga
\end{lstlisting}

\begin{lstlisting}
$\qVPGS$: SELECT ga, avg(va) AS ava, avg(vb) AS avb
       FROM $\Tgrpsize{\qparam{n}}$
       GROUP BY ga
\end{lstlisting}

The total provenance sizes for both tables ranges in
\[
  \{100 K \cdot \paramSF, 1M \cdot \paramSF, 10M \cdot \paramSF\}.
\]


\subsubsection{Intermediate Provenance Size}%
\label{sec:appd-templ-inter-prov-size} %
~\\%
Query \qTopK
(shown below) is used for \taskname{inter-prov-size}.
\begin{lstlisting}
SELECT gb, min(va) AS mva, min(vb) AS mvb
FROM $\Tfp{10M}$
GROUP BY gc
ORDER BY mva
LIMIT < $\qparam{k}$
\end{lstlisting}



For \qTopK, the total size of provenance is $\sim 10 \text{M} \cdot \paramSF$. We vary the number of tuples returned by \lstinline!LIMIT! operator by controlling the paramter $\qparam{k}$ $\in$ $\{1K, 10K, 100K, 500K\}$ to control $\sizeSpuriousProv$:
\[
\sizeSpuriousProv \in \{\frac{1}{2 \cdot \paramSF}, \frac{1}{10 \cdot \paramSF}, \frac{1}{100 \cdot \paramSF}, \frac{1}{1K \cdot \paramSF}\}
\]
\subsubsection{Provenance Factorization}
\label{sec:provRepresentation}

$\qJoinDist$ (shown below) used in \taskname{factorize} is a \lstinline!DISTINCT! on top of a join. We control \sizeFactorFrac (how factorizable the provenance is) by select the result attribute \qparam{A} and the attribute from $S$ we join on (\qparam{B}). Note that both queries produce the same final result and provenance and just differ in the factorization they induce (for systems that support that).
Query $\qDistJoin$ (shown below) additionally eliminates duplicates before joining $R$ and $S$:

\begin{lstlisting}[mathescape=true]
$\qJoinDist$: SELECT DISTINCT R.$\qparam{A}$
     FROM dj1 AS R JOIN dj2 AS S
     ON (R.$\qparam{A}$ = S.$\qparam{B}$)
\end{lstlisting}

\begin{lstlisting}[mathescape=true]
$\qDistJoin$: SELECT DISTINCT R.$\qparam{A}$
     FROM (SELECT DISTINCT $\qparam{A}$ FROM dj1) AS R
       JOIN (SELECT DISTINCT $\qparam{A}$ FROM dj2) AS S
       ON R.$\qparam{A}$ = S.$\qparam{B}$;
\end{lstlisting}
Note that the two joined tables have the same schema and data distribution. Each table has $10K \cdot \paramSF$ rows. 
Both $\qparam{A}$ and $\qparam{B}$ are chosen from one of three attributes: $da$ (one distinct value), $db$
(50 distinct values) and $dc$ ($1k$ distinct values). We evaluate each pair of these
three attributes from the two tables.  For the  first query \qJoinDist which yields a polynomial of the form $\delta(\sum r_{i}
	\times s_{i})$, \sizeFactorFrac is 1 independent of the choice of $\qparam{A}$ and $\qparam{B}$ as the provenance for
every result tuple is already expressed as a flat sum-of-products.
\Cref{fig:sop_factorfrac_distinct_second} shows \sizeFactorFrac for the
second query.

\begin{figure}
	\centering
	\resizebox{\linewidth}{!}{
		\begin{tabular}{|c|c|c|c|c|}
			\hline
			$\delta$            & Join Condition & \provSize{P} $(\sum_{i} r_{i})\semimul(\sum_{j} s_{j})$) & \provSize{\sop{P}} ($\sum r_{i} \times s_{i}$)        & \sizeFactorFrac                     \\
			\hline
			\multirow{3}{*}{da} & R.da = S.da    & $2 \cdot 10K \cdot \paramSF$                             & $2 \cdot 10K \cdot \paramSF \cdot 10K \cdot \paramSF$ & $\frac{1}{10K \cdot \paramSF}$      \\
			                    & R.da = S.db    & $(10K + 200) \cdot \paramSF$                             & $2 \cdot 10K \cdot \paramSF \cdot 200 \cdot \paramSF$ & $\sim \frac{1}{400 \cdot \paramSF}$ \\
			                    & R.da = S.dc    & $(10K + 10) \cdot \paramSF $                             & $2 \cdot 10K \cdot \paramSF \cdot 10 \cdot \paramSF$  & $\sim \frac{1}{20 \cdot \paramSF}$  \\ \hline
			\multirow{2}{*}{db} & R.db = S.db    & $2 \cdot 200 \cdot \paramSF$                             & $2 \cdot 200 \cdot \paramSF \cdot 200 \paramSF$       & $\frac{1}{200 \cdot \paramSF}$      \\
			                    & R.db = S.dc    & $(200 + 10) \cdot \paramSF$                              & $2 \cdot 100 \cdot \paramSF \cdot 10 \cdot \paramSF$  & $\sim \frac{1}{20 \cdot \paramSF}$  \\ \hline
			dc                  & R.dc = S.dc    & $(10 + 10) \cdot \paramSF$                               & $2 \cdot 10 \cdot \paramSF \cdot 10 \cdot \paramSF$   & $\frac{1}{10 \cdot \paramSF}$       \\ \hline
		\end{tabular}
	}
	\vspace{-3mm}
	\caption{\lstinline!DISTINCT! \sizeFactorFrac}
	\vspace{-6mm}
	\label{fig:sop_factorfrac_distinct_second}
\end{figure}
Additionally, in this task we use  $\qJoinAgg$, an aggregation on top of a join.
\PLDel{
	\PL{ Yes, added, we vary the selectivity as test for task of intermediate result, we test the same three selectivities for differnt structures Join-agg-having and agg-having-join
		\BG{Are we varying anything in there? If yes, add parameters}}
    }{Now, we use the new queries for factorization, varying parameters the groups inside the inner aggregation}
    \BG{We do not have any experimental results for this, so then we should not claim that we vary anything}
\begin{lstlisting}
SELECT $\qparam{A_{grp}}$, avg(va) AS ava, avg(vb) AS avb
FROM $\Tfp{10M}$ AS R JOIN $\Tjoin{c}$ AS S ON $\qparam{A_{grp}}$ = c1to10
GROUP BY $\qparam{A_{grp}}$
\end{lstlisting}
The factorized version,  $\qAggJoin$, pushes the aggregation into the left side of the join, yielding factorized provenance:
\begin{lstlisting}
SELECT $\qparam{A_{grp}}$, sum(sva) / sum(cntva) as ava,
       sum(svb) / sum(cntvb) as avb
FROM (
  SELECT $\qparam{A_{grp}}$, sum(va) AS sva, sum(vb) AS svb,
         count(va) as cntva, count(vb) as cntvb
  FROM $\Tfp{10M}$ GROUP BY $\qparam{A_{grp}}$
) AS R JOIN $\Tjoin{c}$ AS S ON $\qparam{A_{grp}}$ = c1to10
GROUP BY $\qparam{A_{grp}}$
\end{lstlisting}
For these two query template, we vary the parameter number of groups in the
output of group-by $\qparam{n} \in \{10 \cdot \paramSF, 1\text{K} \cdot \paramSF\}$ controlled by varying the
group by attribute $\qparam{A_{grp}}$.
Query $\qJoinAgg$ produces a flat sum-of-products $\delta(\sum
	r_{i} \semimul s_{i})$ and $\qAggJoin$ returns factorized polynomials of the form
$\delta\big(\sum ((\sum_{i} r_{i}) \semimul s_{i})\big)$. 
The number of groups is $1K * \cdot \paramSF$ and each group has  $100K \cdot
	\paramSF$ tuples. For the first aggregation query we have $\sizeFactorFrac = 1$.
For the factorized query, $\sizeFactorFrac \sim \frac{1}{10}$.\BG{it is $\frac{1}{10}$}

\subsection{Query Constructs \& Structure}
\label{sec:appd-templ-query-constructs}

\subsubsection{Subquery}
\label{sec:appd-templ-subq}
We use the following query template $\qWSUB$ varying the number of subqueries
in the \lstinline!WHERE!. The template access two tables: $\Tgrpnum{100}$ and
$\Tjoin{c}$. We fix the result size and vary the total provenance size
($\sizeTotProv \in \{10^{6} \cdot \paramSF, 10^{7} \cdot \paramSF, 10^{8} \cdot \paramSF\}$) by
increasing $10X$ for one additional subquery introduced, varying the average
provenance size per result tuple ($\sizePerResProv \in \{10^{4} \cdot \paramSF, 10^{5} \cdot \paramSF, 10^{6} \cdot \paramSF\}$)
\begin{lstlisting}
SELECT ga, avg(va)
FROM $\Tgrpnum{100}$ v
WHERE
  EXISTS (SELECT 1 FROM $\Tjoin{c}$ j1 WHERE j1.c1to10 = v.ga)
  [
   AND EXISTS (SELECT 1 from $\Tjoin{c}$ j2 where j2.c1to10 = v.ga)
   AND EXISTS (SELECT 1 from $\Tjoin{c}$ j3 where j3.c1to10 = v.ga)
  ]
GROUP BY ga
\end{lstlisting}

~\Cref{tbl:qtemplate-tbl-appendix-query} presents the query templates discussed
in this section. Please see ~\Cref{sec:join-selectivity} for details of join format.



\section{Additional System Details}
\label{sec:app-evaluated-systems}

We now present additional details on evaluated systems including discussing how these systems capture provenance for an example query and how benchmark tasks are implemented for each system.

\subsection{Provenance System Evaluation Protocol}
\label{sec:prov-syst-setup}

\BGDel{For \gls{gprom}, we can
directly work on top of result of capturing since the capture result contains
query result and its all contributed data. For \gls{provsql}, \gls{muller} and
\gls{smokedduck}, when querying the lineage data, we need to map each result id
(UUID for \gls{provsql} and tuid for \gls{muller}) to all lineage tuples' real ids
and to fetch the lineage tuples. Then reproduce the result using the lineage
data only.}{merge into experiments}

\BGDel{For debugging use case, the capture and query steps are the same as
reproducibility. Then comes the debugging phase. For backward debugging, instead
of reproducibility, it requires to fetch the specific data that cause the error
results. And for forward debugging, we need to check the error result tuples or
affected query caused by the error data.}{merge into debug or delete}

We now discuss in detail what versions of the systems we used in the benchmark and how tasks that go beyond mere capture are implemented in each system.

\subsubsection{GProM}
\label{sec:additional-gprom}
\gls{gprom} is available on github:
\url{https://github.com/IITDBGroup/gprom}. For \gls{pbench}, we use git commit
\texttt{06a1ea4b}. GProM allows the user to control what information to
propagate as provenance. The default is to propagate all attributes of input
tables.

\parttitle{Provenance Capture}
For tasks where the goal is to just capture which input row identifiers
contribute, we did only propagate row identifier attributes (e.g., single
attribute keys or system row identifiers). This done by adding \lstinline!USE PROVENANCE(x)! to a \lstinline!FROM! clause item to instruct the system to use column $x$ as provenance (instead of all columns).
If the workload just requires row identifiers in the provenance to be returned, we project away non-provenance attributes.
For example consider two tables $R(\underline{a},b)$ and $S(\underline{c},d)$ where primary key attributes (used as row identifiers for provenance tracking) are underlined. For the following query,
\begin{lstlisting}
SELECT sum(a) AS sa, b
FROM R, S
WHERE b = c
GROUP BY b;
\end{lstlisting}
this is the query submitted to \gls{gprom}:
\begin{lstlisting}
SELECT prov_r_a, prov_s_c -- if only provenance is requested
FROM (PROVENANCE OF (SELECT sum(a) AS sa, b
                     FROM R USE PROVENANCE (a),
                          S USE PROVENANCE (c)
                     WHERE b = c
                     GROUP BY b);
\end{lstlisting}

\parttitle{Forward and backward debugging}
For forward and backward debugging, we add additional filter
operations on top of provenance requests to fetch the desired tuples. For example,
since \gls{gprom} captures the provenance alongside with the result, backward
debugging tasks can be done by filtering for erroneous outputs to fetch the
corresponding provenance. For the example query above, to trace the provenance of a result tuple $(1500,x)$, we submit the following query to \gls{gprom}: \PLCmt{Yes, for provenance of multiple tables, we use join and where condition to get the error results' provenance. Basically the logic is what show here but we use different approach: we first get provenance for each table. then we follow queries' logic join the provenance of each table (same join condition) then add where condition to get the error tuples' provenance.  we did extra computation over the rewrite queries. \BG{For multiple ones do we use WHERE or join?}}

\begin{lstlisting}
WITH prov AS
(
PROVENANCE OF (SELECT sum(a) AS sa, b
                     FROM R , S
                     WHERE b = c
                     GROUP BY b
)
SELECT *
FROM
(SELECT DISTINCT prov_r_a,prov_r_b FROM prov
 WHERE sa = 1500 AND b = 'x')
  JOIN
(SELECT DISTINCT prov_s_c, prov_s_d FROM prov
 WHERE sa = 1500 AND b = 'x')
WHERE prov_r_b = prov_s_c;
\end{lstlisting}


For forward debugging a subset of the results should be returned which have an erroneous row in their provenance. For example for a tuple $(145,x) \in R$, we would issue: \PL{Like backward debug, we work on top of rewrite queries: 1. get lineage of each table, 2. join them together, 3. find the result based on the error data we assumed.\BG{do we filter based on row identifiers or do we propagate full provenance like shown below}}

\PL{for a $Q$ and the rewritten query $Q_{rw}$, we treat the result of $Q_{rw}$ as the full lineage. Since our query is aggregation-group-by, 1. we get the each table's lineage by using select distinct id, other attrs to get the non-repeated tuples (lineage) to remove duplicate ones in the full lineage. then we join the tables' lineage to simulate the $Q$ workflow adding WHERE clause to fetch the data required (according to results' group-by value for backward debug, Or according to the error input values for forward debug) }
\begin{lstlisting}
WITH prov AS
( PROVENANCE OF (SELECT sum(a) AS sa, b
                   FROM R , S
                   WHERE b = c
                   GROUP BY b
)
SELECT sa, b
FROM prov
WHERE prov_r_a = 145 AND prov_r_b = 'x';
\end{lstlisting}


\parttitle{Reproducibility}
For reproducibility tasks, we propagate all attributes
of provenance tuples, and retrieve and materialize the provenance data. For instance, for the example query from above:

\begin{lstlisting}
CREATE TABLE materialized_prov AS
(
    SELECT *
    FROM (PROVENANCE OF (SELECT sum(a) AS sa, b
                         FROM R, S
                         WHERE b = c
                         GROUP BY b)
);
\end{lstlisting}
Then the provenance tuples from each table are materialized:
\begin{lstlisting}
CREATE TABLE prov_r AS
(SELECT DISTINCT prov_r_a, prov_r_b FROM materialized_prov);

CREATE TABLE prov_s AS
(SELECT DISTINCT prov_s_c, prov_s_d FROM materialized_prov);
\end{lstlisting}

The query's result is then reproduced by querying this materialized provenance:\PL{Yes, we did the same. but slightly from the following: when we materialize the provenance, we apply the DISTINCT operator for all attributes (do not remove any attributes to keep the number of provenance attributes exactly as the number of the table) of a table and store provenance of each table sepeartly. and then when reproducing the query result applying  apply the lineage using the corresponding lineage table.  \BG{Is that what we do?}}
\begin{lstlisting}
SELECT sum(a) AS sa, b
  prov_r, prov_s
  WHERE prov_r_b = prov_s_c
  GROUP BY prov_r_b;
\end{lstlisting}

\subsubsection{ProvSQL}
\label{sec:additional-provsql}

\gls{provsql} is available on github:
\url{https://github.com/PierreSenellart/provsql}. The system is constructed as a
Postgres extension. We build the extension based on git commit
\texttt{c4a0afd5}.
\PLDel{\BG{version X}}{Added}\BG{They are now have version numbers we should say which version this corresponds too}
To add variables as initial provenance  to a table $R$ in the database using
\lstinline!SELECT add_provenance('R')!.
During provenance capture, the size of \gls{mmap} files, storing the gates of all provenance circuits for tables in a database and for (intermediate) results of a queries accessing these table, grows rapidly. Once the files reach approximately $\sim
200 \text{GB}$, the system is no longer able to handle queries reliably. To
ensure a consistent experimental setup, we create a backup of the \gls{mmap}'ed
files after constructing provenance tokens for all required tables. Before each
experiment, the current \gls{mmap} files are discarded and restored from the
backup. This guarantees that every query is executed from the same initial
provenance state and prevents performance degradation and failures caused by exhausting the available disk space. 
\PLDel{\BG{Explain how we handle tasks that need input or output rows}}{Added}

For workloads concerning provenance structure \& size and query constructs \& structure, we
directly execute the benchmark queries and measure the performance. For any query accessing tables with provenance tokens (where \lstinline!SELECT add_provenance('R')! was run for the tables), \gls{provsql} automatically rewrites the query to construct circuits for the provenance polynomials of result tuples and returns and additional column storing the root of a sub-circuit corresponding to the provenance polynomial for a result tuple.

For use-case
specific tasks, during provenance capture, we transform polynomials using the
\texttt{src\_which()} function which outputs \gls{lineage} as arrays of inputs'
identifiers rather than \texttt{uuid} values, which makes it efficient to
retrieve the original tuples when needed. For reproducibililty tasks, we re-construct query
results by re-executing queries over tuples identified from the captured
provenance. Let us reuse the tables \lstinline!R! and \lstinline!S! and query
defined in ~\Cref{sec:additional-gprom}. The three queries below show the
breakdown steps (capture, query provenance and reproducibility) to complete a
reproducibility task. Note that we show the example of query provenance of table
\lstinline!R!.
\begin{lstlisting}
CAPTURE:
CREATE TABLE materialized_prov_provsql AS
(
SELECT UNNEST(provone::integer[]) AS provone,
  UNNEST(provtwo::integer{}) AS provtwl
FROM (
  SELECT sr_which(provenance(), 'mapping_r') AS provone,
         sr_which(provenance(), 'mapping_s') AS provtwo

  FROM (SELECT sum(a) as sa, b
        FROM R, S WHERE b = c
        GROUP BY b)
);
\end{lstlisting}

\begin{lstlisting}
QUERY:
CREATE TABLE prov_r
SELECT R.a, R.b
FROM (
  SELECT DISTINCT provone
  FROM materialized_prov_provsql
), R
WHERE R.a = prov_r.provone;

CREATE TABLE prov_s
SELECT S.a, S.b
FROM (
  SELECT DISTINCT provone
  FROM materialized_prov_provsql
), S
WHERE S.c = prov_r.provtwo;
\end{lstlisting}

\begin{lstlisting}
REPRODUCIBILITY:
SELECT sum(a) AS sa, b
FROM prov_r, prov_s
WHERE b = c
GROUP BY b;
\end{lstlisting}
\PLDel{\BG{Show a simple example query}}{Added} For backward debugging tasks, 
it differs from reproducibility task in the last step, in which we fetch the
provenance for erroneous result tuples (according to \lstinline!GROUP BY! value) shown below:
\begin{lstlisting}
SELECT R.a, R.b, S.c, S.d
FROM prov_r, prov_s
WHERE b = c
  AND R.b = 'x'
;
\end{lstlisting}
\PLDel{\BG{Show SQL}}{Added} For forward debugging, we query the result data with the corresponding
provenance (shown below).
\begin{lstlisting}
CREATE TABLE materialized_prov_provsql AS
(
SELECT sa as sa, b as b, provone AS provone,
   provtwo AS provtwo
FROM (
  SELECT sr_which(provenance(), 'mapping_r') AS provone,
         sr_which(provenance(), 'mapping_s') AS provtwo

  FROM (SELECT sum(a) as sa, b
        FROM R, S WHERE b = c
        GROUP BY b)
);
\end{lstlisting}
Since the aggregation result of \gls{provsql} cannot be used for further
computation, we fetch the computable version of aggregation result by joining the result with materialized table (shown below).
\begin{lstlisting}
CREATE TABLE materialized_prov_res AS
(
  SELECT U.sa as sa, T.b as b,
    T.provone as provone, T.provtwo as provtwo
  FROM (
    SELECT sum(a) AS sa, b
    FROM R, S WHERE b = c
    GROUP BY b
  ) U, materialized_prov_provsql T
  WHERE T.b = U.b
)
\end{lstlisting}
Then we fetch the impacted result rows by checking whether erroneous
inputs contribute to results.
\begin{lstlisting}
SELECT sa, b
FROM materialized_prov_res
WHERE EXISTS (
  SELECT 1
  FROM R
  WHERE R.a = 145
     AND R.b = 'x'
     AND R.a = ANY(materialized_prov_res.provone::integer[])
);
 \end{lstlisting}

\PLDel{\BG{Show example SQL for both, keep the base query simple like in the GProM case above}}{added}

\subsubsection{SQLProv}
\label{sec:additional-sqlprov}

The full code of \gls{muller} is not publicly available. We reached out to the
authors and were provided with code and instructions that enabled us to run
their approach.
\BG{link to our repository}
The \gls{muller} follows the same execution protocol as \gls{provsql}, as both
systems capture provenance using tuple' identifiers. \gls{muller} materializes
data into logging tables during the first phases. For example, reusing our
running example from ~\Cref{sec:additional-gprom} of the aggregation-join query,
\gls{muller} logs the joining result of \lstinline!R! and
\lstinline!S! and the aggregation result into
materialized tables \lstinline!logjoin! and \lstinline!logaggregation! storing
each tuple's \lstinline!tuid!. Before
execution of each query, we truncate the corresponding log tables, ensuring
accurate measurements of storage overhead.
\PLDel{\BG{Talk about the logging tables and how we clean them}}{Added}


\subsubsection{SmokedDuck}
\label{sec:smokedduck}

\gls{smokedduck} is available on github (\url{https://github.com/cudbg/sd}) And
over pipy (\url{https://pypi.org/project/smokedduck/}). However, the version on
pipy crashes with a segfault. We were in contact with the authors and based on
their feedback did use the code available in the branch
\url{https://github.com/cudbg/sd/tree/smokedduck-2025-f}
using git commit \texttt{5c0e89d4}.
The different branches of \gls{smokedduck} differ in how backtracing in phase II
operates. Some versions provide an interface where the user provides a single
output \texttt{rowid} and the system traces back provenance for that row only
using indexes that are build in memory for the captured provenance after phase I while others
construct a query that joins the mapping tables between output and input rowids of operators written during phase I to return the
full provenance. The branch we utilized was using the full rowids
backtracking. While we were able to run phase I successfully with this version
of \gls{smokedduck}, we encountered issues with phase II. With feedback from the
authors and our own investigation we were able to get most of the queries running.

\gls{smokedduck} is a forked version of duckdb based on duckdb version
\texttt{1.0.0}. Furthermore, the system was only functional when limiting parallel query execution to a single thread (\lstinline!SET threads=1;!). For fairness of comparison we used this version in the
evaluation for \gls{gprom} too. However, as mentioned in~\Cref{sec:exp-query-centric} this penalizes \gls{gprom} as newer versions of \gls{duckdb} are significantly better in handling the more complex rewritten queries produced by \gls{gprom} for provenance capture.

For use-case tasks, we use the version
(\url{https://github.com/cudbg/sd/tree/lineage_capture_v5}) with the commit
\texttt{3569be24} that can trace back
full provenance in phase II.
For reprodicibility and forward debugging tasks, \gls{smokedduck} follows the
same task protocol as \gls{provsql} and \gls{muller}. Similar to these systems,
\gls{smokedduck} represents provenance using row identifiers, although it relies
on table \texttt{rowid}s instead of defined tuple identifiers. For forward
debugging, the protocol is mostly the same. However, since \gls{smokedduck} only
returns \texttt{rowid}s of provenance tuples, in order to complete the tasks, we
first associate each result tuple with it provenance using \texttt{out\_index}
field in the retrieved provenance. We then check the affected result rows by
identifying whether their provenance contains erroneous input rows. Suppose we
materialize provenance traced from phase II into a table,
\lstinline!prov_smokedduck!, and the result of query into another
materialized table, \lstinline!res_smokedduck!, we use the
following query to fetch the affected rows to complete the task.
\begin{lstlisting}
SELECT U.sa, U.b
FROM prov_smokedduck AS T,
     res_smokedduck AS U,
     R
WHERE T.out_index = U.rowid -- mapping result with provenance
  AND R.rowid = T.r
  AND R.a = 145 and R.b = 'x';
\end{lstlisting}

\PLDel{\BG{show SQL examples}}{added}

\subsection{Example Provenance Capture Process}
\label{sec:example-prov-capt}

\Cref{fig:syss_cap_prov_for_ex} shows the capture process for query \qEmp from \Cref{fig:ex_intro_dbs} that we repeat here for convenience:

  \begin{lstlisting}
SELECT name, salary
FROM  Dept JOIN Emp ON (did = deptid)
WHERE region = 'North';
  \end{lstlisting}

\parttitle{\gls{gprom}}
In \Cref{fig:syss_cap_prov_for_ex}, attributes \texttt{Emp.cid} and \texttt{Dep.did} are selected as  provenance for input rows (using the \lstinline!USE PROVENANCE(x)! construct to select for each base table the attributes $x$ to track. The query send to \gls{gprom} is:
\begin{lstlisting}
PROVENANCE OF (
    SELECT name, salary
    FROM  Dept USE PROVENANCE (did)
          JOIN
          Emp USE PROVENANCE (cid)
          ON (did = deptid)
    WHERE region = 'North';
);
\end{lstlisting}
\gls{gprom} instruments the query to propagate the provenance attributes, result in the following query:
\begin{lstlisting}
SELECT F1_0.name AS name,
       F1_0.salary AS salary,
       F0_0.prov_dept_did AS prov_dept_did,
       F1_0.prov_emp_eid AS prov_emp_eid
FROM (SELECT F0_0.did AS did,
             F0_0.did AS prov_dept_did -- duplicate
                                       -- provenance attr
      FROM (SELECT F0_0.did AS did,
                   F0_0.region AS region
            FROM dept F0_0) F0_0
      WHERE (F0_0.region = 'North')) F0_0
      JOIN (SELECT F0_0.name AS name,
                   F0_0.deptid AS deptid,
                   F0_0.salary AS salary,
                   F0_0.eid AS prov_emp_eid  -- duplicate
                                             -- provenance
                                             --  whattr
            FROM emp F0_0) F1_0
      ON ((F0_0.did = F1_0.deptid)))
\end{lstlisting}

In the result of the instrumented query each tuple is paired with a \texttt{cid} and \texttt{did} value that encodes which input tuples were joined to derive this result. For example, $(Alice,110000)$ is the result of joining the \texttt{Emp} tuple with \texttt{cid=1} and department tuple with \texttt{did=101}.
\parttitle{\gls{provsql}}
To run the query with provenance tracking, it is required that previously the input tables accessed by the query were extended to store a variable associated with the row, e.g., for table \texttt{Emp} by running \lstinline!SELECT add_provenance('Emp');!.
\gls{provsql} automatically detects that a query is accessing a provenance enabled table and instruments the query to create circuit gates for provenance polynomials of intermediate results and the final query result. The invariant maintained is that every (intermediate) result tuple is extended with an extra column storing the UUID of the root of a circuit that encodes the provenance polynomials for each tuple. Note that subcircuits are shared. query shown in \Cref{fig:syss_cap_prov_for_ex},

the result tuple for Alice is associated with a gate with UUID $u_6$ which is a $+$-gate that is the root of the circuit encoding the polynomial $t_1 \cdot s_1$ for this result.

\parttitle{\gls{smokedduck}}
In the first phase -- shown on the left of \gls{smokedduck} in
\Cref{fig:syss_cap_prov_for_ex} -- the system executes query and materializes the
indices (\texttt{rowid}s of a table) of tuples into tables (show in yellow color
on the right).

Within the materialized index tables, \texttt{out\_index} starts from $0$
and increments by $1$ for each subsequent tuple. The \texttt{out\_index} in the materialized table of a operator serves as the \texttt{in\_index} in the
materialized table of its parent operator except for table access operator where
\texttt{in\_index} is the \texttt{rowid} of a tuple. Similarly, \texttt{lhs\_index}
(\texttt{rhs\_index}) in materialized table of a join operator works as
\texttt{in\_index}.

In the second phase (show on the right), the system joins the materialized index
tables to back trace the provenance. It outputs the provenance using
\texttt{rowid}s of the contributing source tuples. For example, provenance for
$(Alice, 110000)$ is $\{0, 0\}$ (assuming the \texttt{rowid} of two joined tuples
are $0$ and $0$).

\PLDel{\BG{describe}}{Updated}

\parttitle{\gls{muller}}
\gls{muller} executes the query using the tables built for this phase (in our
example \texttt{\texttt{Emp1} and \texttt{Dept1}}), and logs the \texttt{tuid}
(unique identifier for a tuple) of joined tuples into table \texttt{LogJoin} in
the first phase. In the second phase, the system bottom-up computes provenance
joining original tuples' \texttt{tuid}s from tables of \texttt{Emp2} and
\texttt{Dept2} (built for the second phase) with the materialized \texttt{tuid}s
and outputs \texttt{tuid}s of contributed tuples. For example, the provenance of
result tuple $(Alice, 110000)$ is $\{20, 1\}$. Note that the \texttt{tuid}s for
a tuple in constructed tables used by the first and second phases are the same.

\begin{figure*}[ht]
  \centering
  \begin{minipage}{1.0\linewidth}
    \centering
    \includegraphics[width=\linewidth]{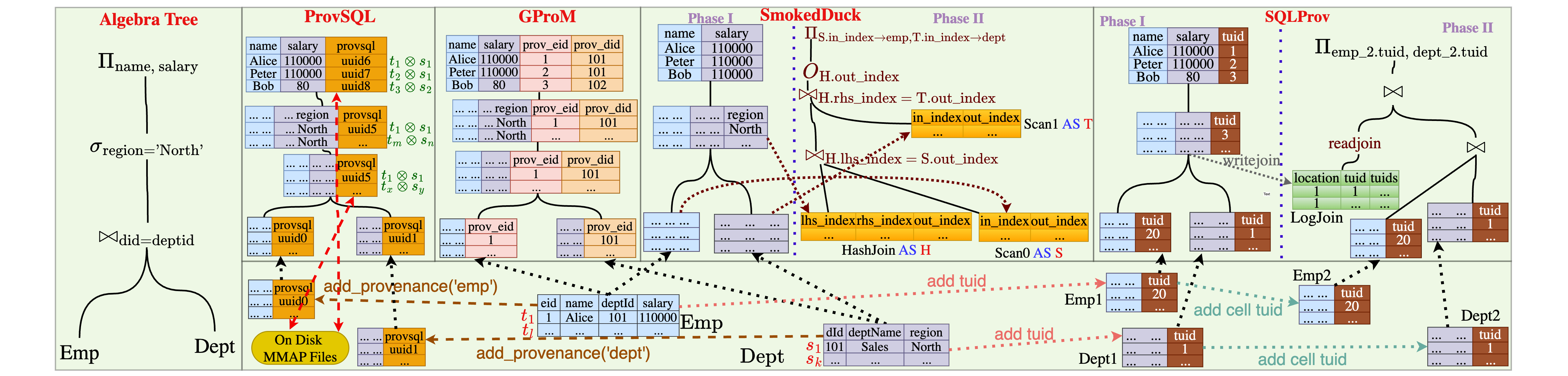}
  \end{minipage}
  \captionsetup{skip=0pt}
  \caption{Comparing provenance capture in different systems for example query $\qEmp$}
  \label{fig:syss_cap_prov_for_ex}
\end{figure*}



\section{Additional Benchmark Tasks}
\label{sec:addit-benchm-task}


\subsection{Use-case Specific Tasks}
\label{sec:appd-use-case-specific}

\subsubsection{Forward Debugging}
\label{sec:appd-forward-debuggin}
In \task{Forward debug - impacted queries}{forward-debug-queries} the system is provided with a set of queries and a set of rows from the database that are considered to be erroneous. This task is then to determine for each query $\query$ in the set whether it has at least one of the
erroneous rows in its provenance, i.e., the query's result is potentially affected by the error. We use
a query template, $\qFDQuery$
(shown below),
\begin{lstlisting}
SELECT ga, avg(va) AS ava, avg(vb) AS avb
FROM $\Tgrpnum{1k}$, $\Tjoin{c}$
WHERE ga = c1to10 and ga >= 1 and ga <= 333
GROUP BY ga
\end{lstlisting}
working on two synthetic tables: \emph{$\Tgrpnum{1k}$} and \emph{$\Tjoin{c}$}. 
We vary the error data rage in table \emph{\Tgrpnum{1k}} \paramInputFrac
in $1\%$, $10\%$ and $30\%$ of total provenance size $1 M \cdot \paramSF$.
The last task
\task{Forward debugging - provenance and result}{forward-debug-res-prov}
maps the erroneous provenance tuples with the affected result
tuples, and utilizes the same data and query settings as \taskref{forward-debug-rows}.

\subsubsection{Reprodicibility}
\label{sec:appd-reprod-coarse-grained}
\task{Reeval. - coarse-grained}{reproducility-coarse} uses coarse-grained provenance. For this task we consider the scenario of using provenance captured for one query to answer another future query~\cite{NiuGLLGKLP21, wu-17-cdpdvms}. In this context, coarse-grained provenance has the advantage of small storage size.
\BGDel{Among all the evaluated
	systems, \gls{gprom} supports capturing and utilizing the approximate provenance.
	To capture provenance in model, \gls{gprom} encodes fragments, horizontal
	partitions of relations, as bit-vector -- sketches. The system translates
	the sketches to \lstinline!WHERE! conditions and apply to queries when using
	sketches to reproduce the queries result. In this microbenchmark, we examine the
	performance of \gls{gprom} implementing reproducibility using approximate
	provenance.}{Merge into corresponding experiment section}
We use a query $\qAP$
(shown below),
and vary the number of fragments, rows of
table \emph{$\Tfp{10M}$}, $10 M \cdot \paramSF$, are grouped into, which determines the granularity of the captured provenance $\numFrags \in \{10,100,500\}$. 
\begin{lstlisting}
SELECT gb, avg(va) AS ava
FROM $\Tfp{10M}$ JOIN $\Tjoin{c}$ on gb = c1to10
GROUP BY gb HAVING avg(va) < 15
\end{lstlisting}
As in the reproducibility tasks, the coarse-grained provenance has to be captured and then in a separate step is used to answer a query.


\subsection{Query Constructs \& Structure Tasks}
\label{sec:appd_bench_query_specific}

In this part, we provide additional design of varying structure of queries and
what query constructs are used in \gls{pbench}.

\PL{top-k has been move to intermediate provenance size in benchmarks and exp,
	and the query is described in appendix-query-template. we remove it here}

\subsubsection{Complex Join Conditions}
\label{sec:bench_complex_cond}
\task{Complex Join}{complexjoin} uses a join query with a more complex join
condition expressed as a disjunctive \lstinline!WHERE! condition followed by an
aggregation.
\PL{added below\BG{What should we present as the purpose of this query?}}
These complex conditions prevent database engines from exploiting the standard optimizations
, such as selection-push-down. Thus, this creates a computationally intensive
environment that forces the systems to fully evaluate the join predicates during
the capture process.
We use a query $\qComplexJoin$
(shown below)
which joins tables \emph{$\Tgrpnum{1k}$} and \emph{$\Tjoin{c}$} and each tuple
from $\Tgrpnum{1k}$ has 10 join partners. We control the number of conjunctive
predict blocks, $\qparam{n} \in \{1, 2, 3\}$, that can form a disjunction. The
intermediate result sizes are $5M \cdot \paramSF$, $10 M \cdot \paramSF$ and $15 M
	\cdot \paramSF$ for $\qparam{n}$ ranging from 1 up to 3.
\begin{lstlisting}
SELECT ga, count(vb) AS cvb, avg(vb) AS avb
FROM $\Tgrpnum{1k}$, $\Tjoin{c}$
WHERE
     (ga >= 0 AND ga <= 300
      AND va >= 20 AND va <= 280
      AND vb >= 150 and vb <= 250
      AND ga = c1to50)
     [
       OR (ga >= 301 AND ga <= 600
          AND va >= 320 AND va <= 580
          AND vb >= 450 AND vb <= 550
          AND ga = c1to50)
       OR (ga >= 601 AND ga <= 900
         AND va >= 620 AND va <= 880
         AND vb >= 750 AND vb <= 850
         AND ga = c1to50)
     ]
GROUP BY ga
\end{lstlisting}

\subsubsection{Multi-Level Aggregation}
\label{sec:appendix-bench-multi-agg}
\task{Multi-level Aggr.}{multiagg} applies a multi-level aggregation query. Such
queries challenge provenance systems like \gls{gprom} that compute provenance
bottom-up through propagation as it significantly increases the size of
intermediate results.
We use query $\qMLAgg$ (shown below) over a single table \emph{$\Tfp{10M}$}, $10M \cdot \paramSF$. We
fix the total provenance size and control the number of groups $\qparam{n}$
$\in$ $\{1 \text{K} \cdot \paramSF, 1 \text{M} \cdot \paramSF\}$ in the inner aggregation by varying the group
by attribute $\qparam{A_{grp}}$. \qMLAgg first computes $\qparam{n}$ aggregation
tuples which are then further aggregated into a single row by the outer
aggregation.

\begin{lstlisting}
SELECT max(va) AS maxava, max(vb) AS maxvb
FROM (SELECT gb, avg(va) AS va, avg(vb) AS vb
      FROM $\Tfp{10M}$ GROUP BY $\qparam{A_{grp}}$) AS sub
\end{lstlisting}

\subsubsection{Argmin}
\label{sec:bench_argmin}
\task{Argmin}{argmin} is the argmin query $\qArgMin$
(shown below)
which is a one-to-ten join query that computes the
minimum for a group and then joins the aggregation result back to the input
table to retrieve additional attributes from the row(s) with the minimum
value. 
\PL{added below \BG{Is there anything interested to be said about the
		provenance structure?}}
This query runs over two tables, $\Tgrpnum{\qparam{n}}$ and $\Tjoin{c}$, and yields a
factorized polynomial $(\sum_{i} r_{i}) \semimul s_{i}$. We vary the parameter
$\qparam{n} \in \{100, 1K\}$ to vary the total provenance size in $\{\sim 100K \cdot \paramSF,
	\sim 1M \cdot \paramSF\}$ but fix the per tuple provenance size, $1 \text{K} \cdot \paramSF$.
\begin{lstlisting}
SELECT ga, minv, c1to10
FROM (SELECT ga, min(va) AS minv
      FROM $\Tgrpnum{\qparam{n}}$
      GROUP BY ga) AS R
     JOIN $\Tjoin{c}$ AS S ON R.minv = S.c1to10
\end{lstlisting}


\subsubsection{Recursive}
\label{sec:bench_recursive}
\task{Recursive Query}{recquery} uses a recursive query $\qRcr$
(shown below)
that
returns the end points and lengths of paths in a graph (relation \Tgraph) that
have less than $\qparam{d}$ steps. We vary parameter $\qparam{d} \in \{2,3\}$.
\PLDel{delete
	\BG{Say something about how this affects result size by choosing
		$\qparam{d}$}}{added}
The $\Tgraph$ represents a dense random graph where each node has an average out
degree of 100. Thus, Increasing the $\qparam{d}$ will lead to an exponential
expansion of search space.
The size of the provenance for this query grows significantly in $\qparam{d}$.
\begin{lstlisting}
WITH RECURSIVE rcr AS (
    SELECT f, t, 1 AS d
    FROM $\Tgraph$
    WHERE f <=$10 \cdot \paramSF$
    UNION ALL
    SELECT p.f AS f, p.t AS t, r.d + 1 AS d
    FROM rcr as r , $\Tgraph$ as p
    WHERE r.t = p.f and r.d < $\qparam{d}$
)
SELECT * FROM rcr;
\end{lstlisting}

\subsubsection{Window Function}
\label{sec:bench_window}
\task{Window Func.}{windowfunc} evaluates provenance capture for queries containing window functions. Window functions can result in large provenance. For instance, when using windows with \lstinline!UNBOUNDED PRECEDING! the provenance of a row contains all rows that precede this row in sort order. However, such provenance is highly compressible as the provenance of consecutive  rows overlap to a large degree.
\BGDel{In this part, we examine
	\gls{muller}, the system can work on window functions, behavior to capture
	provenance using window functions.}{to experiments}
We us three variants of query $\qWindow$
(shown below)
accessing table \emph{$\Tfp{10M}$}, size of $10 M \cdot \paramSF$: the first two queries use
\lstinline!PARTITION BY!, varying group by attribute $\qparam{A_{grp}}$ to vary
the number of groups in $\{10 \cdot \paramSF, 1k \cdot \paramSF\}$, resulting in provenance of limited size
per result row while the third omits the \lstinline!PARTITION BY! clause,
resulting in large provenance (on average half the input table is in the
provenance of a result tuple).
\begin{lstlisting}
SELECT ga, avg(va) OVER ([PARTITION BY $\qparam{A_{grp}}$]
                         ORDER BY id) AS rkava
FROM $\Tfp{10M}$;
\end{lstlisting}

\subsubsection{Limit Operator}
\label{sec:bench_limit}

\task{Limit Op.}{limitop} evaluates provenance capture for queries having limit
operator (non Top-k). Limit operator can examine if a provenance system exploits
the optimization to short-circuit execution and terminate early at the moment it
hits the limit boundary. And limit operator test a system with large
intermediate result but small final provenance size of query result. We use
the query template $\qLMT$ (shown below), applying \lstinline!LIMIT! operation
on top of group-by-aggregation, accessing a single table $\Tfp{10M}$. The total
size of provenance is fix and the total number of tuples inputted into
\lstinline!LIMIT! is $\paramSF \cdot 1M$. We vary the $\sizeSpuriousProv$,
$\sizeSpuriousProv \in \{0.1\%, 1\%, 10\%\}$ by controlling the number of
tuples, $\qparam{n} \in \{1K, 10K, 100K\}$, \lstinline!LIMIT! restricts.

\begin{lstlisting}
SELECT gc, avg(va) AS ava, avg(vc) AS avc
FROM $\Tfp{10M}$
GROUP BY gc
LIMIT $\qparam{n}$
\end{lstlisting}

\subsubsection{Set Operator}
\label{sec:bench_set}
\task{Set Op.}{setop} evaluates provenance capture for negative queries using
set operator \lstinline!EXCEPT!. We use the query template$\qSet$ (shown below)
accessing a single table $\Tfp{10M}$. The total provenance size is fixed, $10M \cdot \paramSF$ and
the amount of data from both sides of \lstinline!EXCEPT! is the same. We vary
the data remove rate, $\qparam{r}$, of left side to right side of
\lstinline!EXCEPT! operator. For example, $\qparam{r} = 0.1$ indicates that
$10\%$ data from both sides are the same. The remove rate is controlled by
varying value range, $\qparam{rng}$, in right side.

\begin{lstlisting}
(SELECT gb FROM fp WHERE gb <= 500)
EXCEPT
(SELECT gb FROM fp WHERE $\qparam{rng}$)
\end{lstlisting}


\begin{table*}
	\centering
	\resizebox{\linewidth}{!}{
	\begin{tabular}{|l|lllllll|}
		\hline
		\thead{Task}                                       & \thead{Query} & \thead{Tables}                      & \thead{Parameter}                                         & \thead{Join Format}                                                                              & \thead{Tot. Prov.}                                   & \thead{Inter. Res.}                               & \thead{Res.}                              \\
		\hline
		\taskname{forward-debug-queries}                   & \qFDebug      & $\Tgrpnum{1k}$, $\Tjoin{c}$         & --                                                        & $\JRSelFmt{1000\%}{1-10}$                                                                        & $\sim 1 \text{M}$                                    & $10 \text{M}$                                      & $1\text{K}$                               \\
		\hline
		\multirow{2}{*}{\taskname{forward-debug-res-prov}} & \qFDebug      & $\Tgrpnum{1k}$, $\Tjoin{c}$         & --                                                        & $\JRSelFmt{1000\%}{1-10}$                                                                        & $\sim 0.33 \text{M}$                                 & $10 \text{M}$                                      & $333$                                     \\
		                                                   & \qFDebugJ     & $\Tgrpnum{1k}$, $\Tjoin{c}$         & --                                                        & $\JRSelFmt{1000\%}{1-10}$                                                                        & $\sim 0.33 \text{M}$                                 & $10 \text{M}$                                      & $\sim 3.3 \text{M}$                       \\
		\hline
		\multirow{1}{*}{\taskname{reproducility-coarse}}   & \qAP          & $\Tfp{10M}$, $\Tjoin{c}$            & --                                                        & $\JRSelFmt{1000\%}{1-10}$                                                                        & $\sim 10 \text{M}$                                   & $100 \text{M}$                                     & $15$                                      \\
		\hline
		\taskname{complexjoin}                             & \qComplexJoin & $\Tgrpnum{1k}$, $\Tjoin{c}$         & $\qparam{n} \in \{1, 2, 3\}$                              & $\JRSelFmt{500\%}{1[10\%]-50}$, $\JRSelFmt{1000\%}{1[20\%]-50}$, $\JRSelFmt{1500\%}{1[30\%]-50}$ & $\sim 0.1\text{M},\sim 0.2\text{M},\sim 0.3\text{M}$ & $\sim 5 \text{M},\sim 10 \text{M},\sim 15\text{M}$ & $\{100, 200, 300\}$                       \\
		\hline
		\taskname{multiagg}                                & \qMLAgg       & $\Tfp{10M}$                         & $\qparam{n} \in \{1\text{K}, 1\text{M}\}$                 & --                                                                                               & $\sim 10 \text{M},\sim 15\text{M}$                   & $10 \text{M}$                                      & $\{1 \text{K}, 1\text{M}\}$               \\
		\hline
		\taskname{argmin}                                  & \qArgMin      & $\Tgrpnum{\qparam{n}}$, $\Tjoin{c}$ & $\qparam{n} \in \{100, 1\text{K}\}$                       & $\JRSelFmt{1000\%}{1-10}$                                                                        & $\sim 0.1 \text{M},\sim 1\text{M}$                   & $\{1 \text{M}, 10\text{M}\}$                       & $\{1 \text{K}, 10\text{K}\}$              \\
		\hline
		\taskname{recquery}                                & \qRcr         & \Tgraph                             & $\qparam{d} \in \{2, 3\}$                                 & --                                                                                               & 1 K                                                  & --                                                 & $\sim 110 \text{K}, \sim 1.1 \text{M}$    \\
		\hline
		\taskname{windowfunc}                              & \qWindow      & $\Tfp{10M}$                         & w/o partition, w/ partition($\qparam{A_{grp}}$)           & --                                                                                               & $10\text{M}$                                         & --                                                 & $10 \text{M}$                             \\
		\hline
		\taskname{limitop}                                 & \qLMT         & $\Tfp{10M}$                         & $\qparam{n} \in \{1 \text{K}, 10 \text{K}, 100\text{K}\}$ & --                                                                                               & $10 \text{M}$                                        & $1 \text{M}$                                       & $\{1\text{K}, 10 \text{K}, 100\text{K}\}$ \\
		\hline
		\taskname{setop}                                   & \qSet         & $\Tfp{10M}$                         & $\qparam{rng} \in \{[401,500], 250,500], [1, 500]\}$      & --                                                                                               & $10 \text{M}$                                        & --                                                 & $\{400, 250, 0\}$                         \\
		\hline
	\end{tabular}
	}
	\caption{Query templates ($\paramSF = 1$) discussed in ~\Cref{sec:addit-benchm-task}: tables accessed, varied parameters, join format, total provenance size (Tot. Prov.), intermediate result size (Inter. Res.) and result size (Res.)}
	\label{tbl:qtemplate-tbl-appendix-benchmarks}
\end{table*}

~\Cref{tbl:qtemplate-tbl-appendix-benchmarks} presents an overview of query templates discussed in ~\Cref{sec:addit-benchm-task}. Please refer ~\Cref{sec:join-selectivity} for the details of join format.


\section{Additional Experimental Results}
\label{sec:addit-exper-results}

\subsection{Use-case Specific Tasks}
\label{sec:appendix-exp-use-cases-taks}

\begin{figure*}[tp]
	\centering
	\begin{minipage}{1.0\linewidth}
		\centering
		\begin{subfigure}{0.7\linewidth}
			\centering
			\includegraphics[width=0.8\linewidth]{figures/Fig_legend_nodb.png}
		\end{subfigure}
	\end{minipage}
	\begin{minipage}{1.0\linewidth}
		\begin{subfigure}{0.49\linewidth}
			\includegraphics[width=\linewidth]{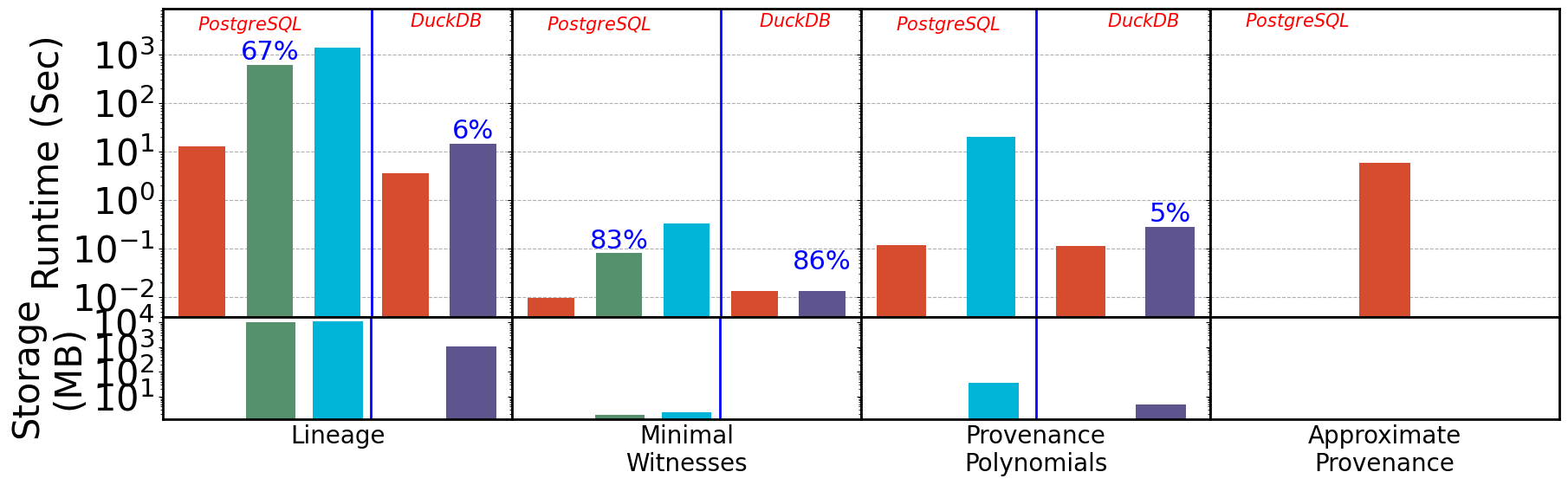}
			\vspace{-6mm}
			\caption{An overview of systems for different provenance models}
			\label{fig:provmodels}
		\end{subfigure}
		\begin{subfigure}{0.49\linewidth}
			\includegraphics[width=\linewidth]{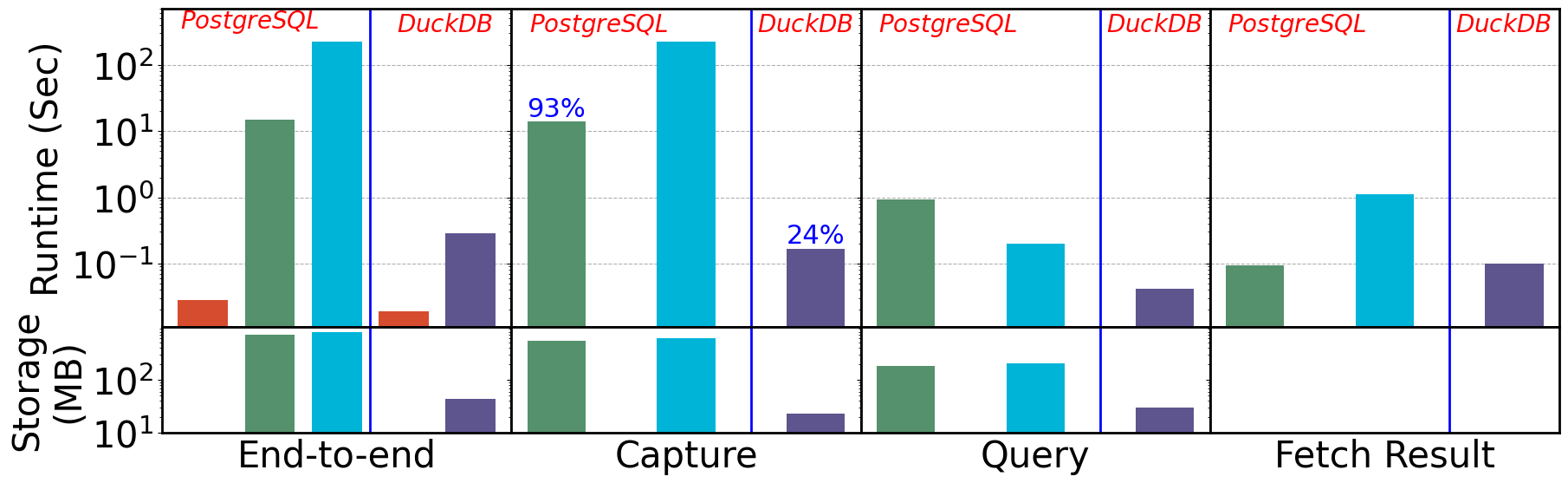}
			\vspace{-6mm}
			\caption{\taskname{forward-debug-rows} - Join - \paramInputFrac $5\%$}
			\label{fig:provForwardDebugQueryResJoin}
		\end{subfigure}
	\end{minipage}
	\begin{minipage}{1.0\linewidth}
		\begin{subfigure}{0.49\linewidth}
			\includegraphics[width=\linewidth]{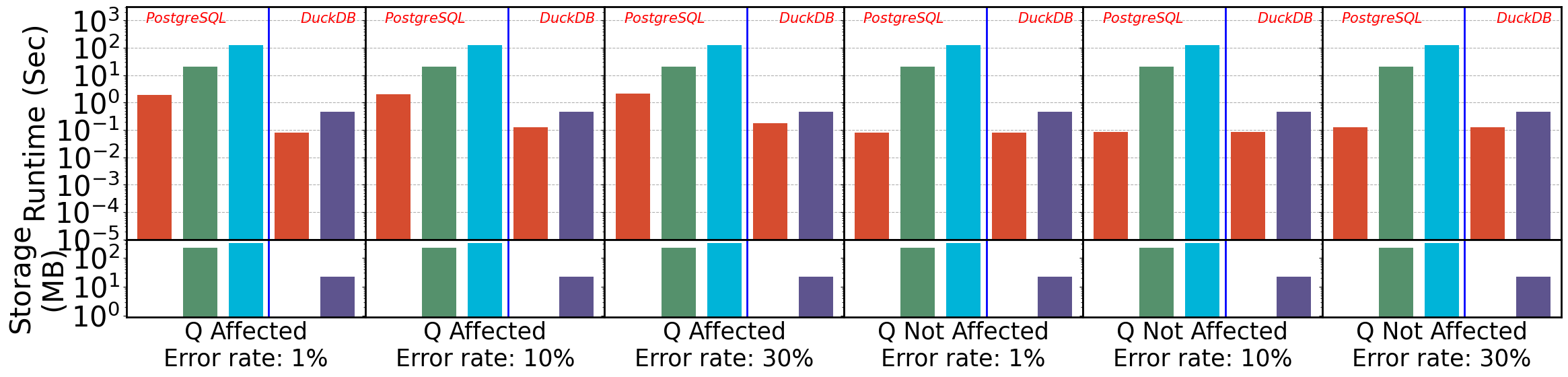}
			\vspace{-6mm}
			\caption{\taskname{forward-debug-queries} - end-to-end \costEtoE}
			\label{fig:provForwardDebug}
		\end{subfigure}
		\begin{subfigure}{0.49\linewidth}
			\includegraphics[width=\linewidth]{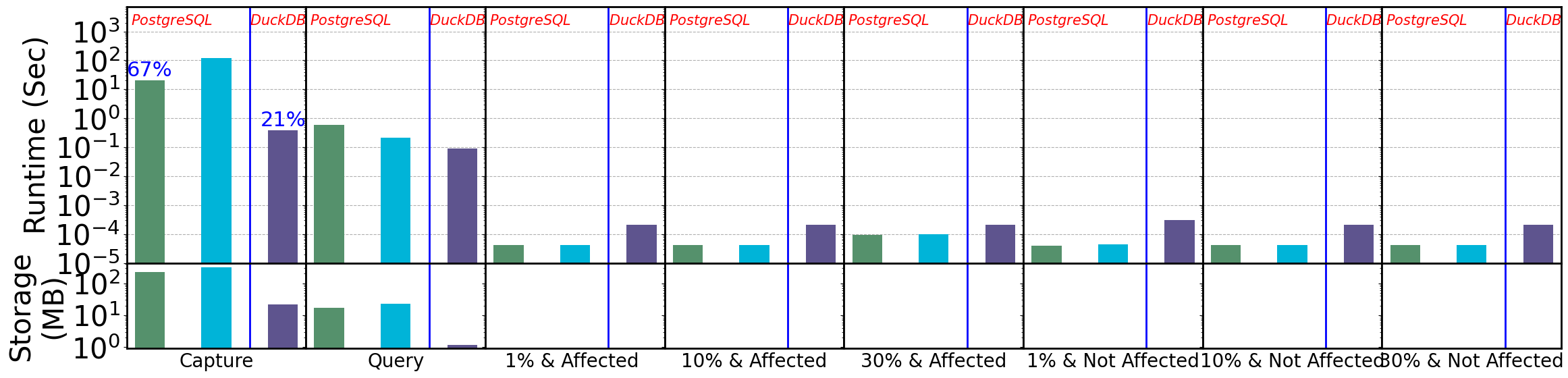}
			\vspace{-6mm}
			\caption{\taskname{forward-debug-queries} - breakdown}
			\label{fig:provForwardDebugBreakdowns}
		\end{subfigure}
	\end{minipage}
	\begin{minipage}{1.0\linewidth}
		\begin{subfigure}{0.49\linewidth}
			\includegraphics[width=\linewidth]{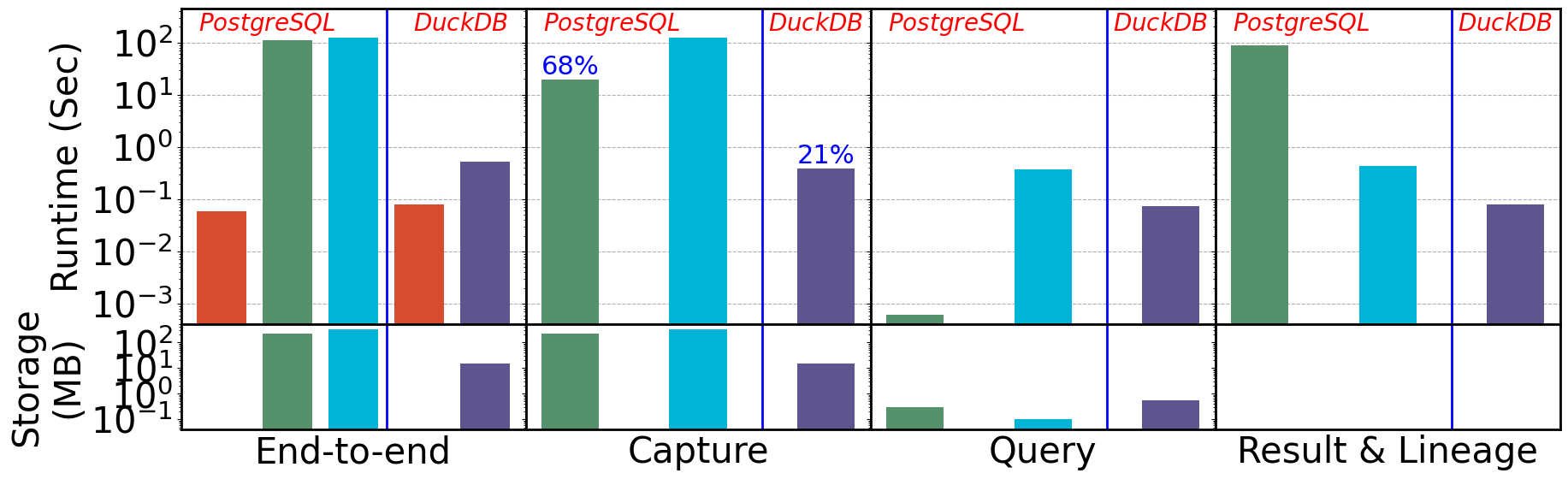}
			\vspace{-6mm}
			\caption{\taskname{forward-debug-res-prov} - Aggregation - \paramInputFrac $5\%$}
			\label{fig:provAndResMappingAgg}
		\end{subfigure}
		\begin{subfigure}{0.49\linewidth}
			\includegraphics[width=\linewidth]{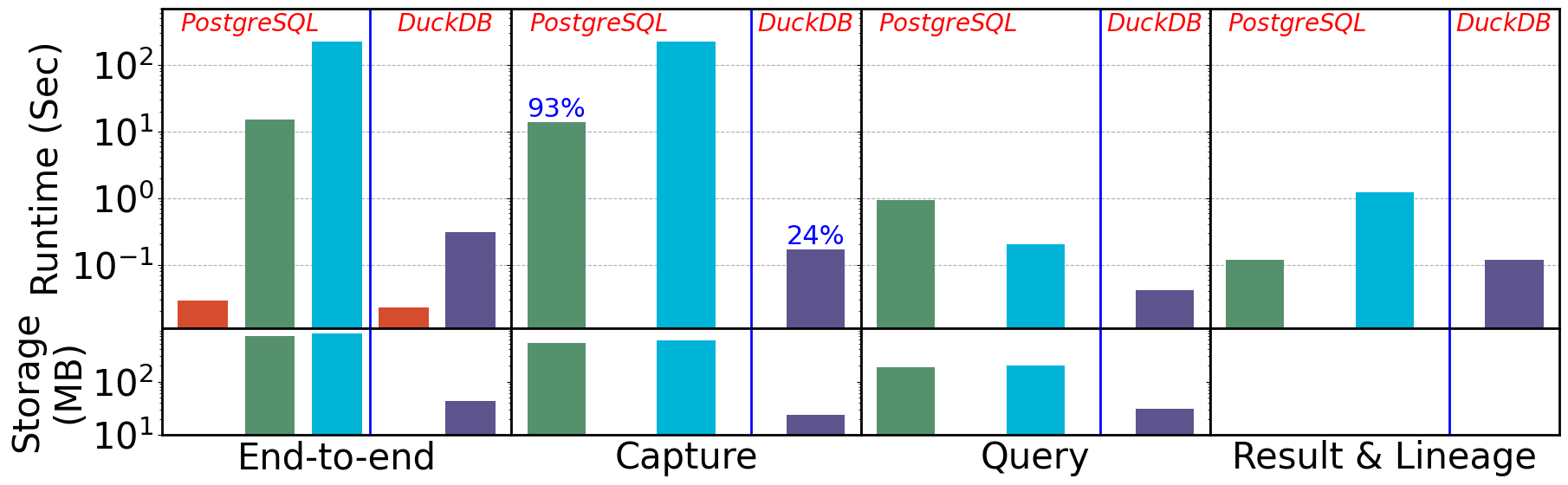}
			\vspace{-6mm}
			\caption{\taskname{forward-debug-res-prov} - Join - \paramInputFrac $5\%$}
			\label{fig:provAndResMappingJoin}
		\end{subfigure}
	\end{minipage}
	\begin{minipage}{1.0\linewidth}
		\begin{subfigure}{0.49\linewidth}
			\includegraphics[width=\linewidth]{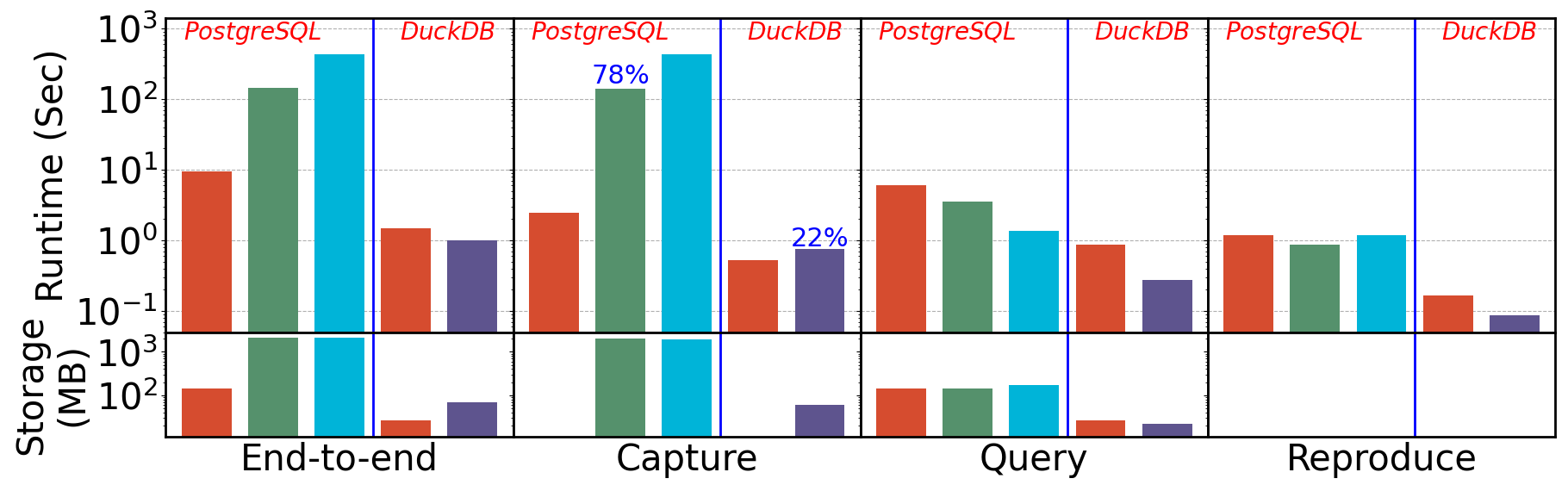}
			\vspace{-6mm}
			\caption{\taskname{reproducibility} - 20\% witnesses}
			\label{fig:20PWitAndReproduce}
		\end{subfigure}
		\begin{subfigure}{0.49\linewidth}
			\includegraphics[width=\linewidth]{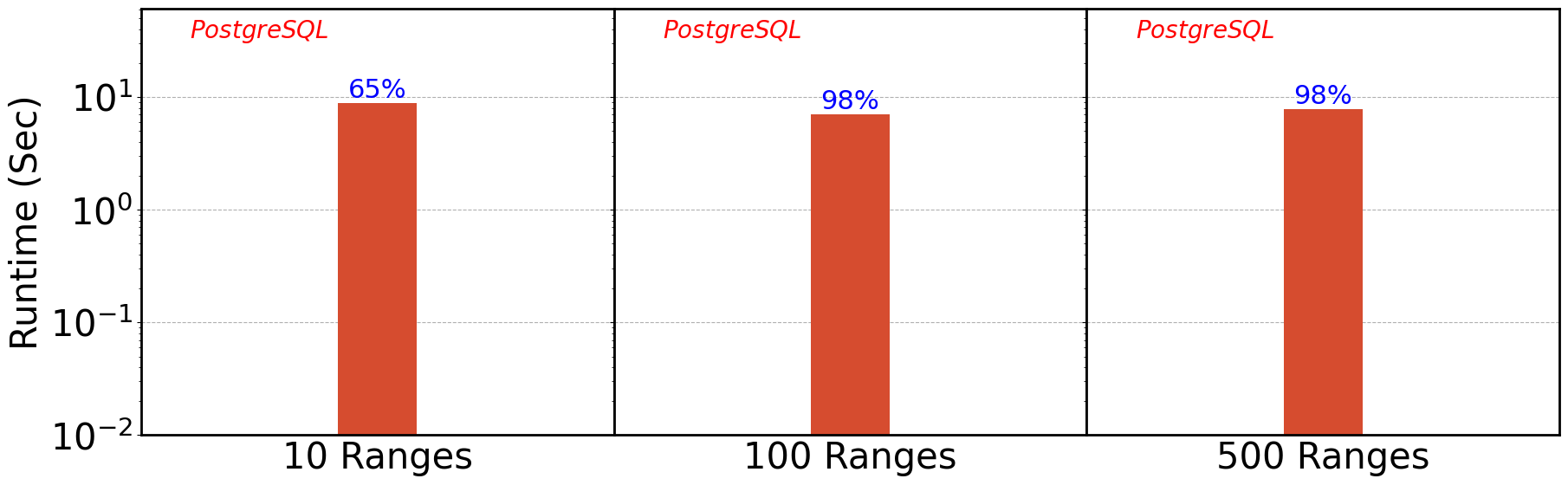}
			\vspace{-6mm}
			\caption{\taskname{reproducibility} -- Coarse-grained}
			\label{fig:apprProv}
		\end{subfigure}
	\end{minipage}
	\begin{minipage}{1.0\linewidth}
			\end{minipage}
	\label{fig:use-case-tasks-appendix}
	\vspace{-4mm}
	\caption{Use-case specific tasks: additional experiments}
\end{figure*}

\parttitle{\taskname{forward-debug-rows}}
\Cref{fig:provForwardDebugQueryResJoin} and
 show the end-to-end and breakdowns evaluation for template and
 $\qFDebugJ$. The result show that the capture cost dominate the over all
 performance of \gls{provsql}, \gls{smokedduck} and \gls{muller}. 

\parttitle{\taskname{forward-debug-queries}}
\Cref{fig:provForwardDebug}  and \Cref{fig:provForwardDebugBreakdowns} show
 show the end-to-end and breakdowns evaluation for templates
 $\qFDQuery$. \gls{gprom} shows the best performance as there is possible to add
 additional computation on top of query result to filter the desired
 result. While multiple steps are required for \gls{smokedduck}, \gls{muller}
 and \gls{provsql} since the provenance has to be retrieved to further
 process to detect which queries are affected by the erroneous input data.
 
\parttitle{\taskname{forward-debug-res-prov}}
\Cref{fig:provAndResMappingAgg} and \Cref{fig:provAndResMappingJoin} present the
evaluation for this use case $\qFDebug$ and $\qFDebugJ$. For gls{gprom}, we
propagate all attributes of contributed tuples, making it easy to complete this
task by retrieving the result and provenance data. Other systems follow our
three-step protocol to finish this task. This task differs from
\taskname{forward-debug-rows} in the last step where instead of fetching only
affected result tuples, we retrieve the erroneous inputs as well as the affected
result tuples.

\parttitle{\taskname{reproducibility} -- Witness}
  \Cref{fig:20PWitAndReproduce} show the
experimental result of query $\qLin$ for reproducibility using provenance models
lineage, minimal witness and $20\%$ lineage. These figures shows (1) the
end-to-end performance of all systems, and (2) performance breakdowns of systems
\gls{muller}, \gls{provsql} and \gls{smokedduck}.  \gls{provsql} needs to read
from and write to memory mapped files, and thus this leads worst performance
among all systems. The minimal witness model requires least cost of time and
storage to complete the reproducbility tasks, because the amount of total
provenance data becomes much less compared to lineage model which has the worst
performance. For \gls{smokedduck} and \gls{muller}, the percentage of phase I
over total capture time increases when size of lineage decreases, because (1)
phase II is more sensitive to the size of materialized
data, and less lineage means less computation in phase II, and (2) phase I is a
must-have phase even if a query produce no results.  In terms of storage usage,
lineage model is obviously largest. Note that for minimal witness,
\gls{smokedduck} consumes storage but data size is less than one block, and
thus, actual value cannot be queried.
Minimal witness model is an optimized for reproducing the result (reproduce
cost) in terms of both execution and storage cost.

\parttitle{\taskname{reproducility-coarse}}
\Cref{fig:apprProv} presents the \gls{gprom}'s capability to capture the
coarse-grained provenance. Compared to the table \emph{fp} partitioned 10
ranges, number of ranges of 100 and 500 lead to higher cost in capture the
provenance but less cost in reuse the sketches. Thus, the finer-grained
partitioning leads to skip more irrelevant data to achieve faster query
processing.

\begin{figure}[ht]
\centering
  \begin{minipage}{1.0\linewidth}
    \begin{subfigure}{1.0\linewidth}
      \centering
      \includegraphics[width=0.8\linewidth]{figures/Fig_legend.png}
    \end{subfigure}
  \end{minipage}
  \begin{minipage}{1.0\linewidth}
    \begin{subfigure}{1.0\linewidth}
      \includegraphics[width=\linewidth]{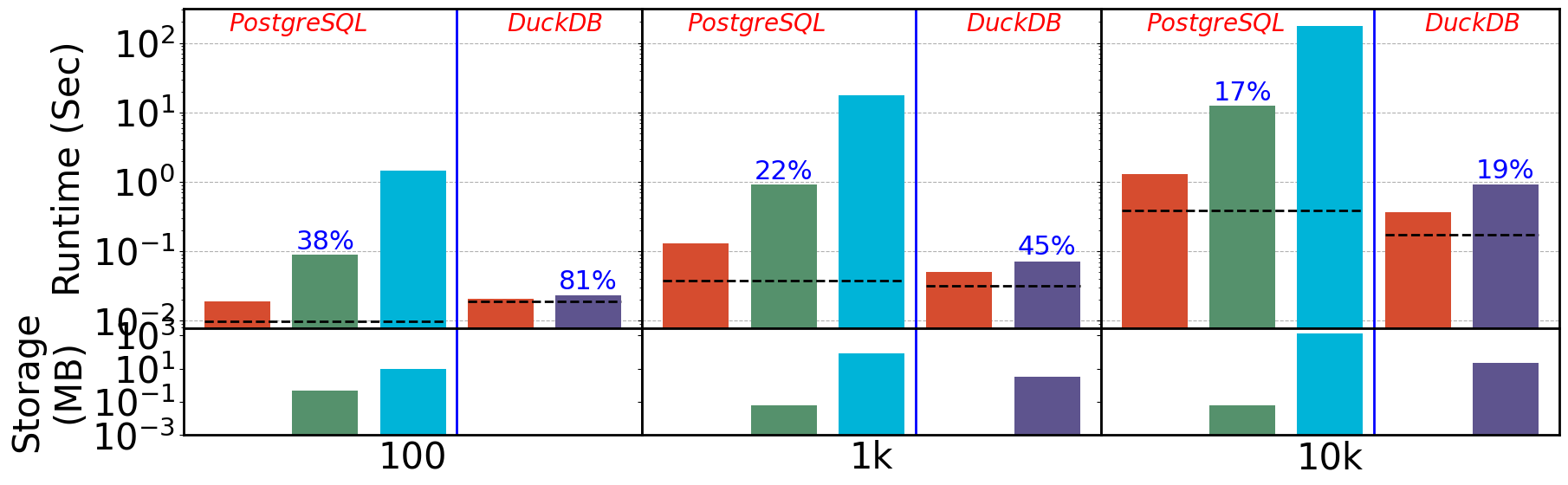}
      \vspace{-6mm}
      \caption{Vary provenance size by varying size of groups}
      \label{fig:appendix-varyGroupSize}
    \end{subfigure}
 \end{minipage}
  \caption{Provenance structure \& size: additional experiments}
  \label{fig:exp-appendix-use-case}
\end{figure}

\subsection{Provenance Structure \& Size}
\label{sec:appendix-exp-prov-struct-size}
\parttitle{\taskname{totalprovsize}}
\Cref{fig:appendix-varyGroupSize} shows the runtime when varying the total provenance size \sizeTotProv by varying the size of group in an aggregation query. 
All systems show a trend of linear scale with total provenance size, indicating
that total provenance dominates the cost of capture cost.

\PLDel{\BG{There are plots but we do not describe the results}}{Added}

\begin{figure*}[ht]
\centering
  \begin{minipage}{1.0\linewidth}
    \begin{subfigure}{1.0\linewidth}
      \centering
      \includegraphics[width=0.8\linewidth]{figures/Fig_legend.png}
    \end{subfigure}
    \begin{subfigure}{0.49\linewidth}
      \includegraphics[width=\linewidth]{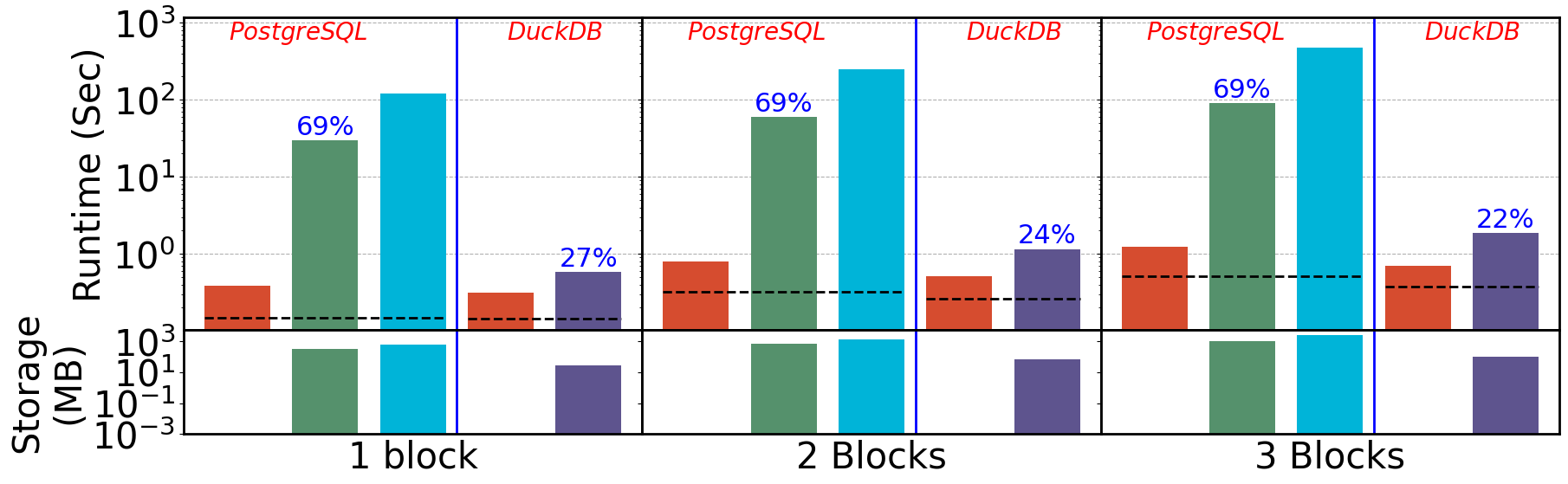}
      \vspace{-6mm}
      \caption{Complex join conditions}
      \label{fig:appendix-complexJoin}
    \end{subfigure}
    \begin{subfigure}{0.49\linewidth}
      \includegraphics[width=\linewidth]{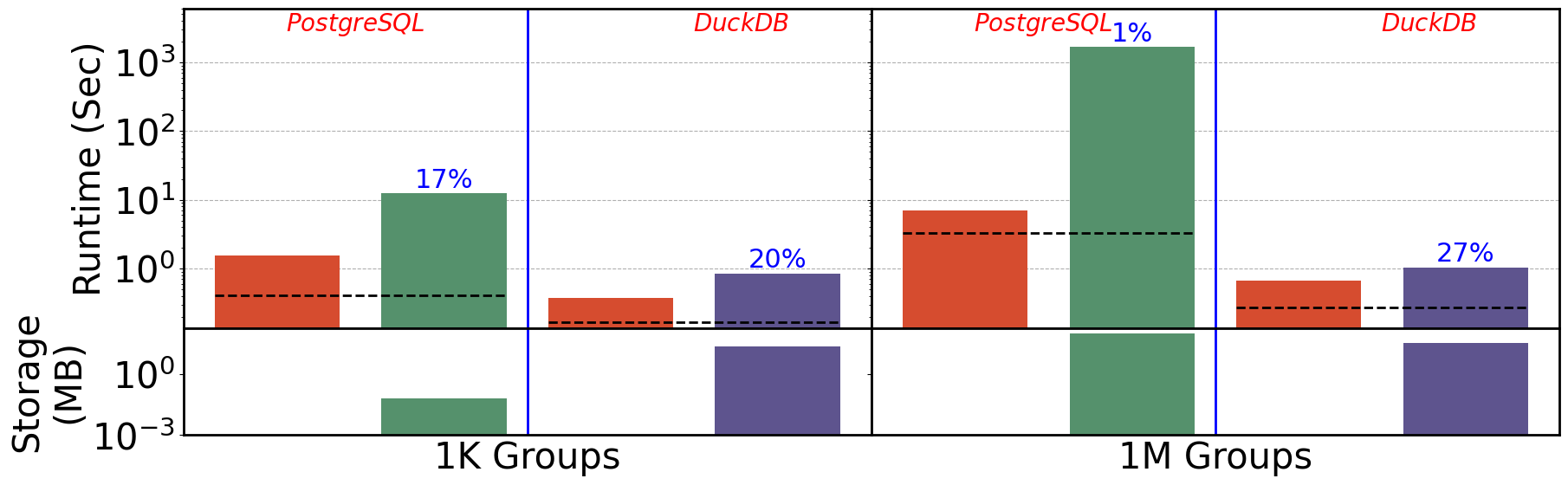}
      \vspace{-6mm}
      \caption{Multi-level aggregations}
      \label{fig:appendix-multlevelAgg}
    \end{subfigure}
  \end{minipage}
  \begin{minipage}{1.0\linewidth}
    \begin{subfigure}{0.49\linewidth}
      \includegraphics[width=\linewidth]{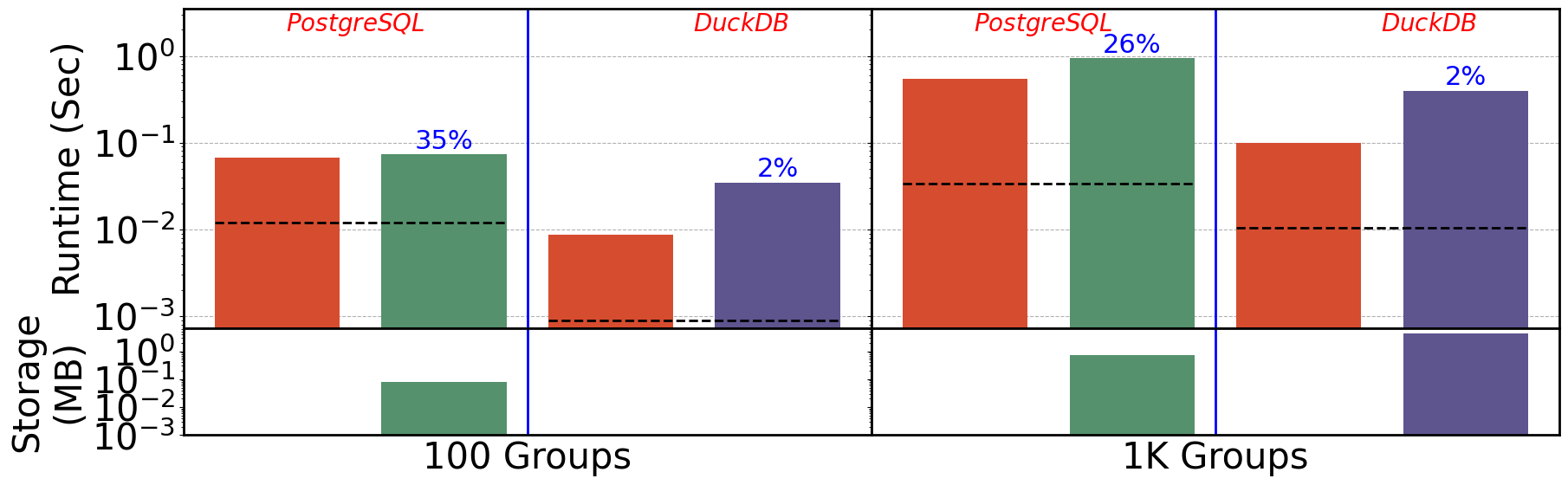}
      \vspace{-6mm}
      \caption{Arg-Min}
      \label{fig:appendix-qargmin}
    \end{subfigure}
    \begin{subfigure}{0.49\linewidth}
      \includegraphics[width=\linewidth]{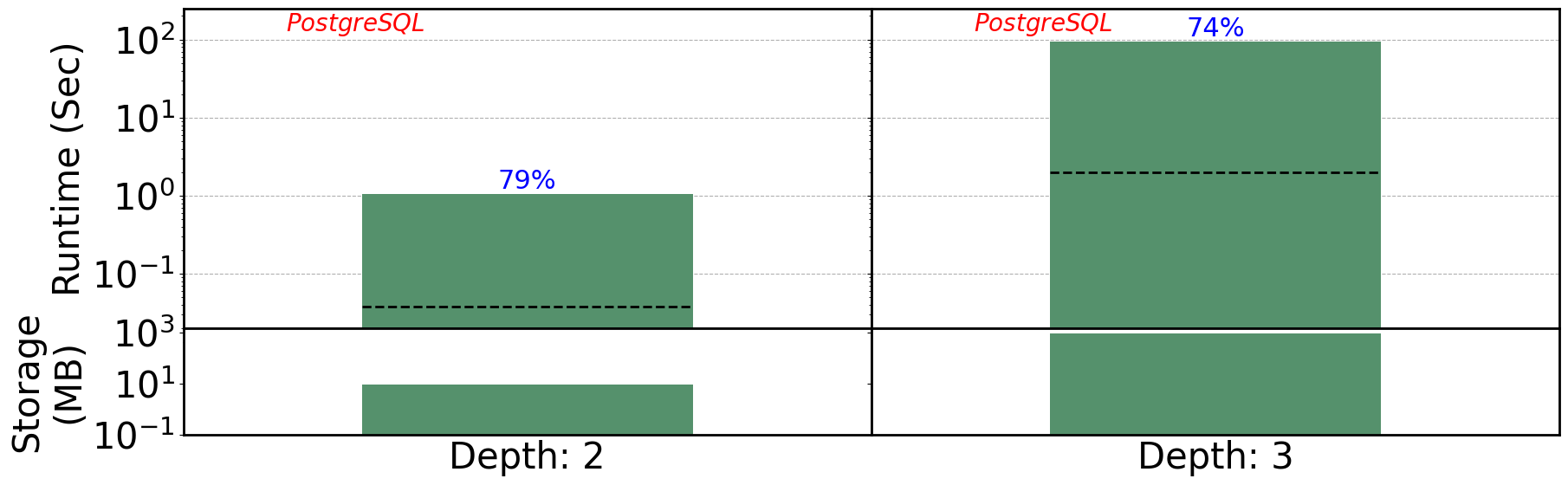}
      \vspace{-6mm}
      \caption{Recursive}
      \label{fig:appendix-qrecursive}
    \end{subfigure}
  \end{minipage}
  \begin{minipage}{1.0\linewidth}
    \begin{subfigure}{0.49\linewidth}
      \includegraphics[width=\linewidth]{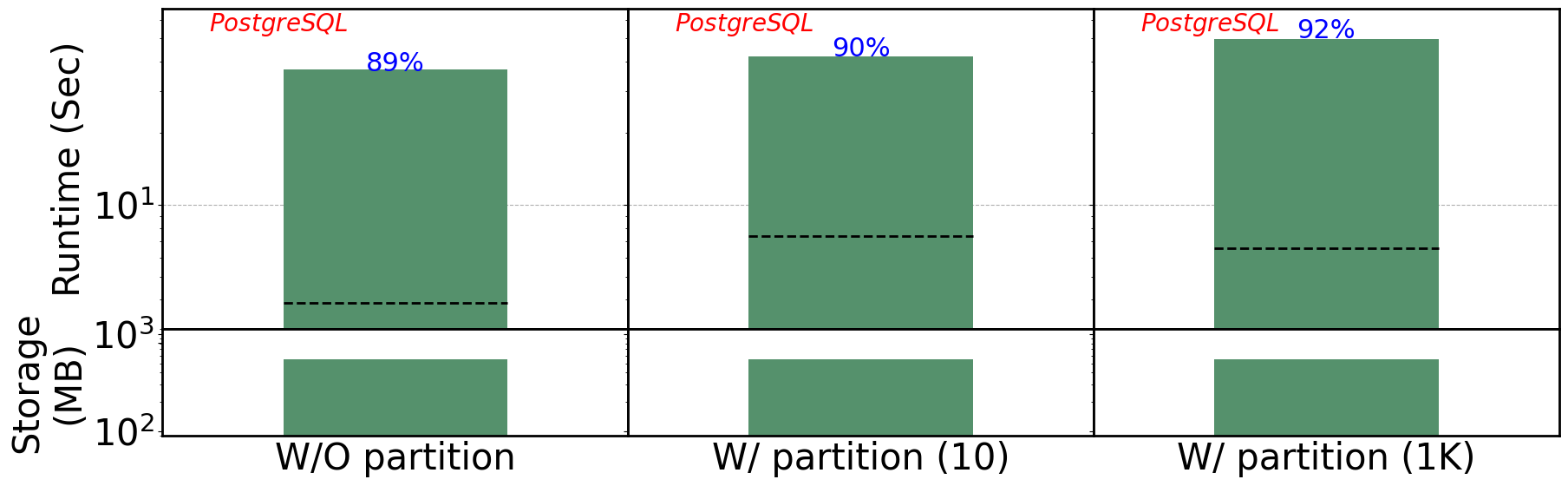}
      \vspace{-6mm}
      \caption{Window Operators}
      \label{fig:appendix-qwindowop}
    \end{subfigure}
    \begin{subfigure}{0.49\linewidth}
      \includegraphics[width=\linewidth]{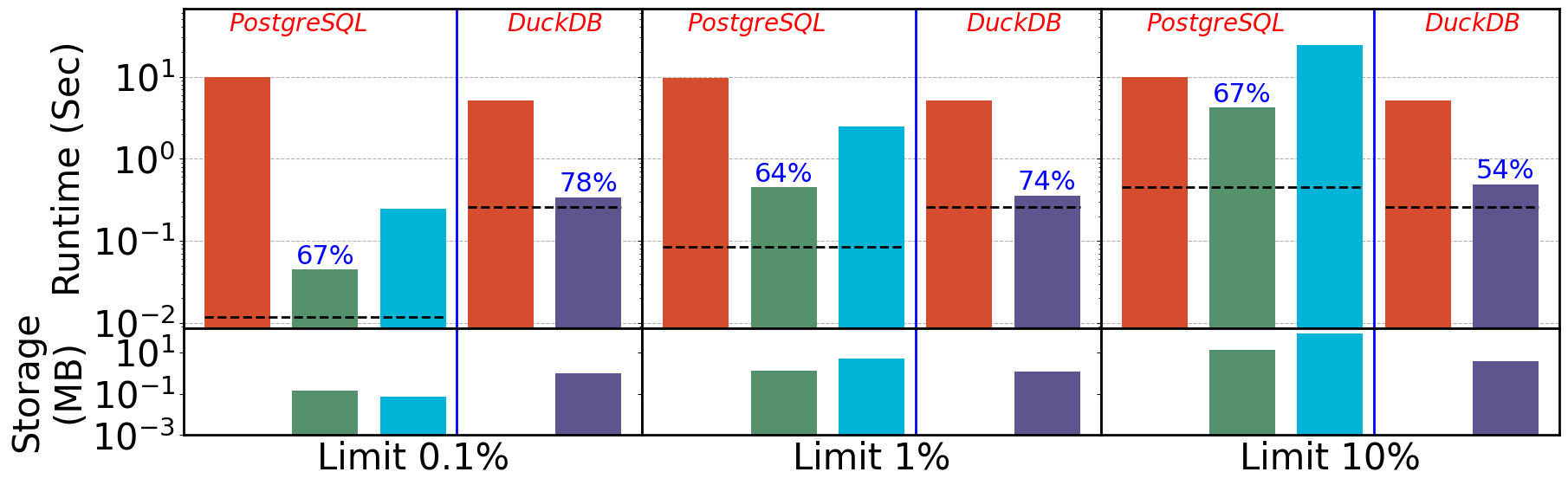}
      \vspace{-6mm}
      \caption{Limit Operators}
      \label{fig:appendix-qlimitop}
    \end{subfigure}
   \end{minipage}
  \begin{minipage}{1.0\linewidth}
    \begin{subfigure}{0.49\linewidth}
      \includegraphics[width=\linewidth]{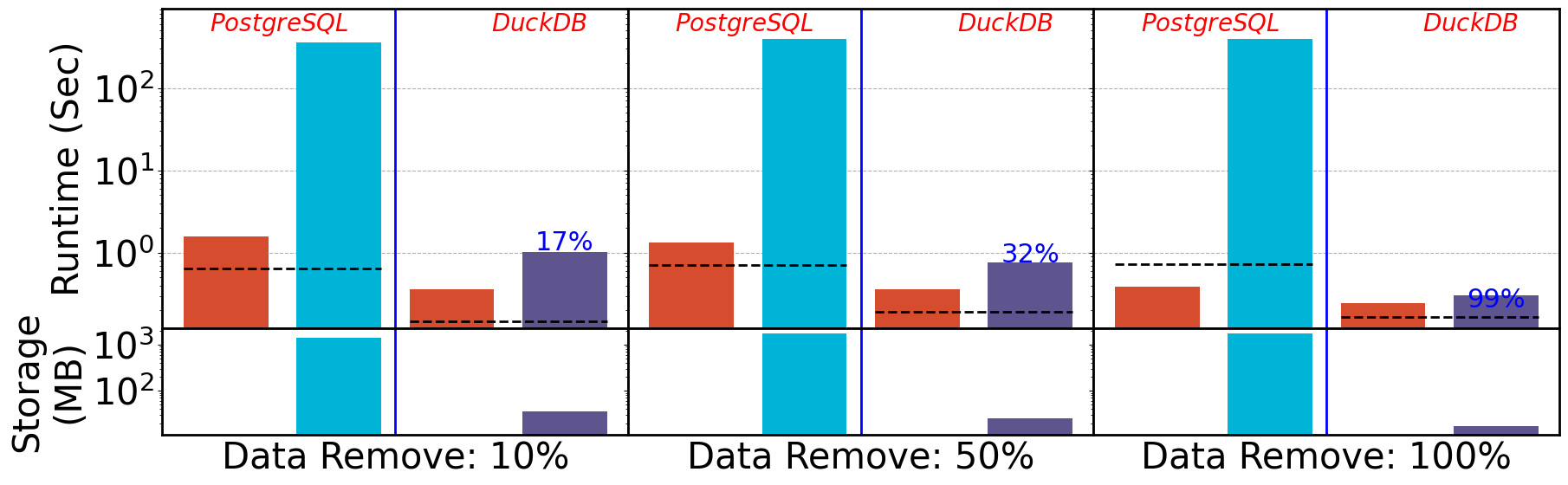}
      \vspace{-6mm}
      \caption{Set Operators}
      \label{fig:appendix-qsetop}
    \end{subfigure}
  \end{minipage}
  \caption{Query constructs \& structure: additional experiments}
  \label{fig:app-exp-query-structure}
\end{figure*}

\subsection{Query Constructs \& Structure}
\label{sec:query-constructs-}

\parttitle{\taskname{complexjoin}}
\label{sec:exp_complex_cond}
 \Cref{fig:appendix-complexJoin} shows the evaluation of system to capture
 provenance for the query $\qComplexJoin$. All systems show a trend of
 increasing runtime when the join condition blocks increase. Since the join
 predicates prevent the systems from applying query optimizations, they must
 evaluate a large number of join conditions during query execution. As a result,
 provenance capture becomes increasing expensive when the number of join
 predicates grows.

\parttitle{\taskname{multiagg}}
\Cref{fig:appendix-multlevelAgg} shows the experimental evaluation for
\qMLAgg. All systems show a trend of runtime increasing when there are more
groups inside the inner aggregation, as it increases the total provenance size
and the number of groups to be evaluated in the outer aggregation.


\parttitle{\taskname{argmin}}
\label{sec:exp_argmin}
\Cref{fig:appendix-qargmin} presents the experimental evaluation of provenance
capture for query $\qArgMin$. In this experiment, we fix the per result tuple
provenance size \sizePerResProv at $1 \text{K}$ and vary the number of
aggregation groups. Since the \qArgMin computes an aggregation first and then
joins the aggregation result with join another table, increasing the number of
groups directly increases the number of aggregation results, and thus, the
number of tuples participating in join, leading to the increasing of total
provenance size. \gls{gprom} performs the worst as it cannot exploit the
factorized provenance for queries.

\parttitle{\taskname{recquery}}
\label{sec:exp_recursive}
\Cref{fig:appendix-qrecursive} shows the provenance capturing performance for
\qRcr. The results show that the complexity of a path (i.e. the number of nodes in a
path) determines the cost of performance. As the depth increases, provenance
capture becomes more expensive because additional recursive iterations must be
evaluated, which increase the provenance size and capture runtime.

\parttitle{\taskname{windowfunc}}
\label{sec:exp_window}
\Cref{fig:appendix-qwindowop} presents the evaluation for \qWindow. The
results show that (1) introducing a \lstinline!PARTITION BY! clause increases
the provenance capture runtime, (2) the runtime further increases as the number
of partitions grows.

\parttitle{\taskname{limitop}}
\label{sec:exp_limitop}
\Cref{fig:appendix-qlimitop} shows the results of provenance capture for query
template $\qLMT$. \gls{provsql} and \gls{muller} benefit when the
\lstinline!LIMIT! predict is selective, while \gls{gprom} and \gls{smokedduck}
keep the performance stable when varying the number of tuples returned by
\lstinline!LIMIT!.

\parttitle{\taskname{setop}}
\label{sec:exp_setop}
~\Cref{fig:appendix-qsetop} present the result of evaluation system capture
provenance for set difference, \lstinline!EXCEPT!. \gls{smokedduck}  and
\gls{gprom} show a decreasing runtime trend as more data removed from left hand
side of the operator, because less data remains for provenance capture. While
the performance  of \gls{provsql} keeps relatively constant, since for negative
queries, it evaluates tuples that are potentially non-existence in the result
result -- a core mechanism designed to support incomplete databases.
\section{Join Selectivity}
\label{sec:join-selectivity}

We now discuss the selectivity of joins used in queries in the benchmark. Consider a star join query, where $R_0$ is the center of the star, i.e., $R_0$ joins with each $R_i$.
\begin{lstlisting}
SELECT ...
FROM $R_0$, $R_1$, ..., $R_n$
WHERE ...
\end{lstlisting}
We use an unified notation for join
query selectivity as \emph{selectivity profiles} that compactly describe the selectivity in a query with multiple joins.
The \emph{selectivity profile} of such an $n$-way join is of the form
  $\JRSelFmt{x}{1[y]-j_1-\cdots-j_{n}}$. Here, $x\%$ is the join result size relative to the size of the left-most table $R_0$, e.g., $x = 2.0$ would imply that the result of the join is twice the size of relation $R_0$. Parameter $y\%$ is the fraction of tuples from the left-most table $R_0$ that have join partners with the result of joining all remaining tables. Furthermore, $j_{i}$ is
  the average number of tuples from the $i+1^{th}$ table that can join with a tuple from $R_0$. 
  For example, $\JRSelFmt{100\%}{1[10\%]-10}$, is a query with one join whose output is the same size as $R_0$ due roughly 10\% of tuples from $R_0$ having join partners, but each such tuple on average has 10 join partners in $R_1$. As another example, consider
  $\JRSelFmt{500\%}{1[10\%]-10-5}$ which describes a three-way join query which returns $5 \cdot | R_0 |$ tuples, because on average every of the 10\% tuples from $R_0$ that have join partners in both $R_1$ and $R_2$ do join with 10 tuples in $R_1$ and $5$ tuples in $R_2$.




\end{document}